%% file: main.tex
\documentclass[10pt,letterpaper]{article}
\usepackage[T1]{fontenc}
\usepackage[utf8]{inputenc}
\usepackage{mathptmx}
\usepackage[scaled=.90]{helvet}
\usepackage{microtype}
\usepackage[letterpaper,textwidth=5.5in,textheight=9in,top=1in,left=1.5in]{geometry}
\usepackage{amsmath}
\usepackage{graphicx}
\usepackage[table]{xcolor}
\usepackage{tikz}
\usepackage{booktabs}
\usepackage{siunitx}
\usepackage{enumitem}
\usepackage{titlesec}
\usepackage[font=small,labelfont=bf,labelsep=period,singlelinecheck=false]{caption}
\usepackage{fancyhdr}
\usepackage{placeins}
\usepackage{float}
\usepackage[bottom]{footmisc}
\usepackage{url}
\usepackage[colorlinks=true,hyperfootnotes=false,linkcolor=blue!50!black,citecolor=blue!50!black,urlcolor=blue!50!black,pdftitle={Gender identity and mode-switching behavior: Evidence from the human voice},pdfauthor={Yosh Halberstam}]{hyperref}

\titleformat{\section}{\large\bfseries}{\thesection}{0.6em}{}
\titlespacing*{\section}{0pt}{1.6\baselineskip plus 2pt}{0.6\baselineskip}
\titleformat{\subsection}{\normalsize\bfseries}{\thesubsection}{0.6em}{}
\titlespacing*{\subsection}{0pt}{1.1\baselineskip plus 2pt}{0.4\baselineskip}

\AtBeginDocument{\let\oldaddcontentsline\addcontentsline\renewcommand{\addcontentsline}[3]{}}
\makeatletter
\renewcommand{\l@section}[2]{\addvspace{3pt}\@dottedtocline{1}{0em}{1.6em}{#1}{#2}}
\renewcommand{\l@subsection}[2]{\@dottedtocline{2}{1.5em}{2.4em}{#1}{#2}}
\makeatother
\fancypagestyle{first}{\fancyhf{}}

\newcommand{\bibentry}[2]{\par\noindent\hangindent=1.5em\hangafter=1 \hypertarget{#1}{#2}\par\vspace{1pt}}

\makeatletter
\renewcommand{\@maketitle}{\vbox{\hsize\textwidth\linewidth\hsize
  \vskip 0.1in
  {\hrule height 4pt width \hsize}\vskip 0.25in
  \centering
  {\LARGE\bfseries\boldmath \@title \par}
  \vskip 0.29in \hrule height 1pt width \hsize \vskip 0.3in
  {\large\bfseries \@author \par}
  \vskip 0.1in
  {\normalsize \@date \par}
  \vskip 0.3in}}
\renewcommand{\maketitle}{\par\begingroup
  \renewcommand{\thefootnote}{\fnsymbol{footnote}}
  \def\@makefnmark{\hbox{\@textsuperscript{\normalfont\@thefnmark}}}
  \long\def\@makefntext##1{\parindent 1em\noindent\hbox to1.8em{\hss\@textsuperscript{\normalfont\@thefnmark}}##1}
  \@maketitle \thispagestyle{first}\@thanks
  \endgroup
  \setcounter{footnote}{0}
  \global\let\thanks\relax\global\let\@maketitle\relax\global\let\@thanks\@empty
  \global\let\@author\@empty\global\let\@date\@empty\global\let\@title\@empty\global\let\maketitle\relax}
\renewenvironment{abstract}{\begin{center}{\large\bfseries Abstract}\end{center}\begin{quote}\vspace{-0.4em}\setlength{\parskip}{0pt}}{\end{quote}}
\renewcommand{\@fnsymbol}[1]{\ensuremath{\ifcase#1\or *\or \dagger\or \ddagger\else\@ctrerr\fi}}
\makeatother
\title{Gender identity and mode-switching behavior:\\[2pt] Evidence from the human voice\thanks{I thank numerous colleagues for very helpful suggestions as well as seminar and conference participants at Bar-Ilan University, the CFPB, Colgate University, Columbia University, the FDIC, the Institute for Defense Analyses (IDA), Queen’s University, York University, the University of Rochester, the University of Toronto, the NBER Summer Institute joint workshop in Labor and Personnel Economics, and the CIFAR IOG program.  Joyce Chen, Raheeb Dastagir, Katherine Lavrova, David Rhodes, Sida Shuai, Jingyuan Wang, Fangyu Yan, Jinguang Yang, Ruiqi Yu and Austin Zheng provided outstanding research assistance.  This work was partially supported by the Social Sciences and Humanities Research Council of Canada.  Email: \href{mailto:yosh.halberstam@gmail.com}{yosh.halberstam@gmail.com}.}}
\author{Yosh Halberstam}
\date{November 2026}
\begin{document}
\maketitle
\begin{abstract}
Studies of the human voice typically summarize a speaker by average pitch.  Using about 40,000 voicemail greetings of lawyers at top U.S. law firms, a male-dominated work environment, I show that about a third of women alternate between their primary pitch near 200 Hz and a secondary mode near 100 Hz, where men’s voices sit.  Men show no second mode, and the pattern is robust to the pitch-tracking settings tested.  Mode-switching is more common among junior women, and listeners perceive women who mode-switch as lower ranking.  Auxiliary data find the pattern in other workplace settings.  The pattern is consistent with workers moving between competing norms, often called code-switching, and shows what average-based measures of behavior can miss.
\end{abstract}
\section{Introduction}
Accounts of women under pressure to lower their voices at work are easy to find.\footnote{Growing attention in media (e.g., \url{www.npr.org/sections/codeswitch/}, \url{www.girlboss.com/identity/code-switching-at-work}, and \url{www.linkedin.com/news/story/the-cost-of-code-switching-5434538/}) and in arts (e.g., Boots Riley’s film “Sorry to Bother You”).}  In one NPR story, a New York litigator recalled that the only feedback a partner gave her on a presentation was that her voice was “very high,” so she set out to lower it (\hyperlink{m:starecheski:2014}{Starecheski, 2014)}.  She is not alone: voice coaches report that women in finance hire them to bring their pitch down so they are taken seriously (\hyperlink{m:peters:2022}{Peters, 2022)}.  The best-known recent case is Elizabeth Holmes, who spoke in a deep voice while running Theranos.  She later described it as part of a persona she created to be “taken seriously,” and she has since dropped it (\hyperlink{m:chozick:2023}{Chozick, 2023)}.\footnote{An earlier example is Margaret Thatcher, who is widely reported to have trained with a voice coach to lower her pitch on her way to becoming prime minister.}

Voice is one part of how people communicate at work, and employers value communication highly.  It ranked first on LinkedIn’s list of the most in-demand skills for 2024, ahead of every technical skill (\hyperlink{m:royle:2024}{Royle, 2024)}.\footnote{An OECD study finds that demand for social and language skills grew most in the occupations most exposed to AI (\hyperlink{m:green:2024}{Green, 2024}, using Canadian job postings).}  LinkedIn’s Ryan Roslansky and Aneesh Raman argue that skills like communication will matter more as AI takes over routine and technical work (\hyperlink{m:roslansky:2026}{Roslansky and Raman, 2026)}, and Nobel laureate Philippe Aghion has called for rewarding firms that build soft skills such as working with others (\hyperlink{m:aghion:2025}{Aghion, 2025)}.  Firms already sell AI tools that change how workers sound, converting their accents in real time (\hyperlink{m:wiggers:2025}{Wiggers, 2025}; \hyperlink{m:fisher:2026}{Fisher, 2026)}.

Yet how workers adjust the way they sound is hard to see.  Accounts of it are mostly anecdotal, and economic research has focused on hard skills that are easier to measure (\hyperlink{m:deming:2017}{Deming, 2017)}.  This raises a measurement question: how do workers adapt how they sound to fit expectations at work?

Conforming to workplace norms is costlier for some workers than others.  Because norms are often set by the in-group, the out-group has to change more to follow them.  Culture, norms and identity shape well-being, productivity and group dynamics at work, but theory has run ahead of evidence.  The reason is measurement.  Workplace communication is confidential and sensitive, and much of it is nonverbal and subtle, so outside of experiments it is rarely observed.

Studies of discrimination against the out-group typically focus on fixed attributes of workers, such as sex and race.  Yet, malleable worker characteristics, such as voice, may reflect, rather than determine, outcomes in the labor market.  Indeed, pressures to conform to market norms may influence identity choices (\hyperlink{m:akerlof:2000}{Akerlof and Kranton, 2000)}.  Accounts from workers, especially African American and female workers in the U.S., describe a behavioral response to these pressures that moves between in-group and out-group norms rather than adopting either one.

Voice is one place to look.  It shapes how people are judged (\hyperlink{m:grogger:2019}{Grogger, 2019)}, and people can change how they sound.  In a male-dominated workplace, there may be pressure to sound authoritative, like the men.  Full conformity would mean adopting a fixed mode at work, the way someone raised in a non-English-speaking country speaks their native language at home and English at work.  If a subgroup of women adopted a man’s pitch at work, as Holmes did, average pitch across women would show a separate low cluster.  It doesn’t: across women at elite U.S. law firms, average pitch forms a single bell curve near 200 Hz (Figure 8).

The average hides it.  In this large-scale study of the human voice, recordings of workers in a male-dominated work environment show that about one third of women subtly alternate between two distinct frequencies, about 100 Hz and 200 Hz, within a brief greeting (two-mode women; the rest are one-mode).  Mode-switching is more common among junior women, and auxiliary data I collected show it in other workplaces too.  Listeners rate one-mode women as more dominant and senior than two-mode women.  Men show no second mode, and the pattern is robust to the pitch-tracking settings tested.  The contribution is measurement: a behavior that averages hide, documented at scale.  Its causes and costs are the next questions.

Unlike other examples of nonverbal behavior, such as how individuals dress or present themselves at work, voice frequency can be measured precisely and at scale, and it is less directly tied to income than dress.  What has changed since this project began is how cheap such measurement has become: with AI tools, the same approach can now be applied to calls, meetings and other recordings of work.

\section{Background and Preliminary Findings}
Research on how the brain processes vocal cues has advanced substantially (\hyperlink{m:scott:2019}{Scott, 2019)}.  fMRI analysis has enabled significant scientific progress in understanding how the human brain distills meaning from sound (e.g., \hyperlink{m:mcgettigan:2012}{McGettigan and Scott, 2012}; \hyperlink{m:formisano:2008}{Formisano et al., 2008}; \hyperlink{m:mathias:2014}{Mathias and von Kriegstein, 2014}; \hyperlink{m:creel:2011}{Creel and Bregman, 2011}; \hyperlink{m:weston:2015}{Weston et al., 2015)}.  This research provides a framework for a large literature in the social sciences on snap judgements (\hyperlink{m:creel:2011}{Creel and Bregman, 2011}; \hyperlink{m:weston:2015}{Weston et al., 2015)}.  That literature links vocal cues to how listeners perceive a speaker’s attributes (\hyperlink{m:imhof:2010}{Imhof, 2010}; \hyperlink{m:baus:2019}{Baus et al., 2019}; \hyperlink{m:grogger:2011}{Grogger, 2011}; \hyperlink{m:chen:2016}{Chen et al., 2016}; \hyperlink{m:burgoon:1996}{Burgoon et al., 1996}; O’Hair and Cody, 1987).  Measurement of how people produce their voices has moved more slowly.

Until recently, studies of human voice used small samples (e.g., \hyperlink{m:leongomez:2017}{Leongómez et al., 2017}; \hyperlink{m:pisanski:2016}{Pisanski et al., 2016}; \hyperlink{m:smith:2005}{Smith and Patterson, 2005}; \hyperlink{m:banse:1996}{Banse and Scherer, 1996)}, which made distributional patterns in human speech hard to detect.  Large-scale measurement has since become common, helped by automated speech tools: recent studies measure pitch and vocal tone across tens of thousands of earnings calls and parliamentary speeches (\hyperlink{m:rittmann:2024}{Rittmann, 2024}; \hyperlink{m:baik:2025}{Baik et al., 2025}; \hyperlink{m:ewertz:2026}{Ewertz et al., 2026}; \hyperlink{m:rask:2026}{Rask and Hjorth, 2026)}.

Human anatomy enables one to manipulate the vocal cords finely and rapidly.  However, existing studies have largely focused on a person’s \emph{average} pitch (\hyperlink{m:klofstad:2012}{Klofstad et al., 2012}; \hyperlink{m:apple:1979}{Apple et al., 1979}; \hyperlink{m:tigue:2012}{Tigue et al., 2012}; \hyperlink{m:ekman:1976}{Ekman et al., 1976}; \hyperlink{m:mayew:2013}{Mayew et al., 2013)}, leaving the distribution of pitch within a speaker unexamined.  This study shows that the full distribution of pitch can reveal a richer set of vocal phenomena.  In the context of the male-dominated law industry on which I focus, a significant proportion of female lawyers alternate between a primary female mode at about 200 Hz and a secondary mode at about 100 Hz that is coextensive with the primary (and only) male voice frequency mode.

\begin{table}[!htbp]
\centering\footnotesize
\renewcommand{\arraystretch}{1.05}
{\captionsetup{labelformat=empty}\caption{\textbf{Table 1.  Firm descriptive statistics.}  This table shows summary statistics for the final 84 firms used in the main dataset.  The data were collected from several external sources.  Firm rank comes from Vault.com, where 76 firms were among the top 100 in 2017, and 8 firms were among the top 100 in adjacent years: 3 in 2018, 3 in 2016, and 2 firms appeared in both years (but not in 2017).  Productivity measures come from the 2018 Am Law 200, data on lawyer counts and gender composition come from the 2018 NLJ 500 and 2018 NLJ Female Scorecard.  Year established for merged firms is based on oldest firm at the time of merger.  Several firms do not disclose their data and do not rank among the top revenue generating law firms.}}
\begin{tabular}{lS[table-format=2]S[table-format=4.2]S[table-format=3.2]S[table-format=4.2]S[table-format=4.2]}
\toprule
Variable & \multicolumn{1}{c}{Obs.} & \multicolumn{1}{c}{Mean} & \multicolumn{1}{c}{Std. Dev.} & \multicolumn{1}{c}{Min} & \multicolumn{1}{c}{Max} \\
\midrule
Firm Rank & 84 & 54.67 & 30.40 & 3 & 100 \\
Share female & 77 & 0.36 & 0.03 & 0.25 & 0.44 \\
Share partners female & 77 & 0.21 & 0.03 & 0.13 & 0.28 \\
Total lawyers & 80 & 940.96 & 785.76 & 106 & 4719 \\
Lawyers per office & 80 & 62.98 & 41.64 & 21.33 & 331 \\
Revenue rank & 78 & 54.63 & 36.34 & 1 & 155 \\
Total revenue (billions US\$) & 78 & 0.92 & 0.68 & 0.18 & 3.16 \\
Profit per partner (millions US\$) & 78 & 1.30 & 0.98 & 0.20 & 4.55 \\
Year established & 84 & 1918.58 & 46.26 & 1792 & 2013 \\
\bottomrule
\end{tabular}
\end{table}
To begin, I collected a large sample of voicemail greetings of workers.  The main sample comes from lawyers at top private law firms in the United States.  The Vault 100 firms that I study accounted for about 25 percent of total revenues in the legal services industry at the time.\footnote{The Vault 100 is a ranking generated from survey responses of approximately 20 thousand associate lawyers each year and is highly correlated with firm revenues. Based on the Census NAICS (North American Industry Classification System) Code 5411 (“legal services”), total revenue in this industry is approximately 1/3 trillion dollars (2019 Quarterly Services Survey) generated by over 1.1 million employees across 175 thousand law offices in the US (2016 County Business Patterns).}  Firm-level descriptive statistics gathered from external sources of data about law firms are presented in Table 1.\footnote{Based on a pilot study, I dropped firms that either had a live receptionist 24/7 (3 firms) or firms that had less than 10 percent of voicemail greetings self-recorded by the lawyer.}  The average number of lawyers per firm is 941.  The average profit per partner is \$1.3 million.  The oldest firm in the dataset was established in 1792 and the youngest in 2013.  Although these firms vary along several dimensions, they are extremely homogeneous with respect to female representation.  On average, 36 percent of lawyers within a firm are female.  Among partners, 21 percent are female.  The standard deviation of each of these two measures is 3 percent.  This imbalance is typical of other high-skill professions and corporate roles in the U.S., where females are significantly underrepresented in top positions.

\begin{table}[!htbp]
\centering\footnotesize
\renewcommand{\arraystretch}{1.05}
{\captionsetup{labelformat=empty}\caption{\textbf{Table 2.  Lawyers by title and gender.}  This table presents the number of recordings in the main dataset of lawyer voicemail greetings by lawyer gender and job title.}}
\begin{tabular}{lrS[table-format=3.2]rS[table-format=3.2]rS[table-format=3.2]rS[table-format=3.2]}
\toprule
 & \multicolumn{2}{c}{Associate} & \multicolumn{2}{c}{Counsel/Other} & \multicolumn{2}{c}{Partner} & \multicolumn{2}{c}{All} \\
\cmidrule(lr){2-3}\cmidrule(lr){4-5}\cmidrule(lr){6-7}\cmidrule(lr){8-9}
Gender & \multicolumn{1}{c}{Freq.} & \multicolumn{1}{c}{\%} & \multicolumn{1}{c}{Freq.} & \multicolumn{1}{c}{\%} & \multicolumn{1}{c}{Freq.} & \multicolumn{1}{c}{\%} & \multicolumn{1}{c}{Freq.} & \multicolumn{1}{c}{\%} \\
\midrule
Female & 7,435 & 44.67 & 2,407 & 38.96 & 3,902 & 22.77 & 13,744 & 34.39 \\
Male & 9,209 & 55.33 & 3,771 & 61.04 & 13,238 & 77.23 & 26,218 & 65.61 \\
Total & 16,644 & 100 & 6,178 & 100 & 17,140 & 100 & 39,962 & 100 \\
\bottomrule
\end{tabular}
\par\medskip
{\captionsetup{labelformat=empty}\caption{\textbf{Table 3.  Likelihood that a voicemail greeting is self-recorded.}  This table summarizes the distribution of voicemail greetings in the main dataset by lawyer gender and the probability that the greeting was self-recorded by the lawyer. See Section C for details on the machine learning classification for the probability that a voicemail greeting was self-recorded by the lawyer.}}
\begin{tabular}{lrS[table-format=3.2]rS[table-format=3.2]rS[table-format=3.2]rS[table-format=3.2]}
\toprule
 & \multicolumn{2}{c}{Prob $>$ 0.95} & \multicolumn{2}{c}{Prob $>$ 0.50} & \multicolumn{2}{c}{Prob $<$ 0.05} & \multicolumn{2}{c}{All} \\
\cmidrule(lr){2-3}\cmidrule(lr){4-5}\cmidrule(lr){6-7}\cmidrule(lr){8-9}
Gender & \multicolumn{1}{c}{Freq.} & \multicolumn{1}{c}{\%} & \multicolumn{1}{c}{Freq.} & \multicolumn{1}{c}{\%} & \multicolumn{1}{c}{Freq.} & \multicolumn{1}{c}{\%} & \multicolumn{1}{c}{Freq.} & \multicolumn{1}{c}{\%} \\
\midrule
Female & 3,711 & 25.83 & 7,545 & 35.25 & 3,551 & 28.15 & 13,744 & 34.39 \\
Male & 10,654 & 74.17 & 13,858 & 64.75 & 9,065 & 71.85 & 26,218 & 65.61 \\
Total & 14,365 & 100 & 21,403 & 100 & 12,616 & 100 & 39,962 & 100 \\
\bottomrule
\end{tabular}
\end{table}
To build the dataset, I scraped the phone directories from each firm’s webpage, used call-management software to call each phone, and recorded the voicemail greeting once the call was connected.  Most calls were made in late December 2017 and early January 2018, after pilot calls starting in May 2017, primarily during weekend nights to maximize the chances of reaching the lawyers’ voicemails.  Each of the recordings I obtained was then trimmed to contain only the first 3 seconds.  This timeframe minimizes the likelihood of capturing silence or machine-generated audio, such as generic instructions for leaving a message.  My final sample comprises 39,962 lawyers across 690 offices employed by 84 law firms that were listed in the annual Vault 100 prestige rankings between 2016 and 2018 at least once.  For these lawyers, I merged demographic information obtained from the ALM Legal Compass database, a leading directory of lawyers, into the dataset by phone number and lawyer name.  Table 2 summarizes these data by title and gender.  The share of female lawyers in the data is consistent with the externally obtained firm-level data in Table 1 referenced above.  Most striking is the difference between female representation at the Associate level (45 percent) relative to the Partner level (23 percent).

Standard quality digital recordings provide one data point per 1/8 of a millisecond of playback time, each representing the approximate amplitude at that specific moment.  These samples comprise the raw digitized audio data.  To estimate the audio frequency at a given point in time, I use a 60-millisecond analysis window containing 480 amplitude data points split evenly on either side of the estimation point.  This window length corresponds to three cycles of a 50 Hz signal, the minimum detectable frequency I set for this analysis and well below the range of frequencies in the natural voice register.  To account for the local nature of estimating the frequency, amplitude data closer to the estimation point receive more weight than those farther out in the analysis window.  See Section B for technical details and robustness checks.

The frequency is defined as the inverse of the time (in seconds) it takes for a soundwave to repeat itself.  As is standard in studies of the human voice, the frequency used in this study is the fundamental frequency, which is the lowest frequency of a periodic waveform.  Mersenne’s law is often used to model the connection between the frequency and one’s vocal cord properties, tension ($T$), tissue mass per unit length ($\mu$) and length ($L$):

\begin{equation}
F_0 = \frac{1}{2L}\sqrt{\frac{T}{\mu}}
\tag{1}
\end{equation}
The basic approach finds the candidate frequencies at which the signal best matches a shifted copy of itself (the highest autocorrelation).  This mechanically favors lower frequencies: a signal that repeats every 5 milliseconds also repeats every 10, 15 and 20 milliseconds, so the method adjusts for it.

The first step is computing the autocorrelations of the analysis window for each 1/8 of a millisecond lag (the sampling rate) until a maximum lag of 20 milliseconds.  This corresponds to the range of 50 to 4000 Hz (the Nyquist frequency).  Areas where the autocorrelation values switch from increasing to decreasing are identified as local maxima, and the corresponding frequencies are used as frequency candidates.

Using 5-millisecond time steps, where the analysis window is shifted 5 milliseconds (or 40 data points) at a time, three seconds of playback translate into 589 frequency estimates, where the first and last estimates are given at points 0.03 and 2.97 seconds, respectively.  To select the most likely frequency estimate at each point in time, I impose a post-estimation ceiling of 400 Hz, which is well above the range of human voice frequencies produced by the natural voice register, and choose the candidate (if any) associated with the highest strength, subject to exceeding a minimal strength threshold.  Because the 3-second clips contain periods of silence and noise, the actual number of frequency estimates per clip is significantly lower than 589 and varies from clip to clip.

Finally, not all workers record their own voicemail greeting.  I combine machine learning techniques with biographical information about the lawyers as well as verbal and nonverbal characteristics of the greeting to separate self-recorded greetings from greetings in third person made by assistants or generic automated call management operators.  Each recording is assigned a number from 0 to 1 representing the likelihood that the voicemail greeting was personally recorded by the lawyer.  Table 3 summarizes the results of this classification by lawyer gender.  Approximately one-half of the voicemail greetings are classified as self-recorded with a probability greater than 0.5, whereas about one-third of the recordings are assigned a likelihood greater than 0.95.

There are several challenges to visualizing the frequency data.  First, there are millions of frequency estimates and plotting them all would result in an incomprehensible figure.  Second and more substantively, audio clips with minimal noise and periods of silence result in many frequency estimates but others result in a significantly smaller number of estimates.  Not accounting for these differences would overweight the former clips relative to the latter in the figure.  Further, as mentioned above, not all greetings are self-recorded.  To address these issues, for each of the 589 points in time, I scatter frequency estimates from 1,000 lawyers with the highest probability of self-recorded greetings.  Because periods of silence and noise vary from recording to recording, the clips from which the estimates come vary from point to point.

Figure 1 shows this subsample of frequency estimates for female and male lawyers separately.  The horizontal axis in the figure represents time elapsed from the beginning of the recording, whereby frequency estimates are given every 5 milliseconds of playback time.  As expected, most estimates for females are significantly higher than those for males.  However, a band of significantly lower estimates for females (approx. 100 Hz) is also apparent.  Figure S5 shows two individual greetings with the same average pitch, one of which moves into this band.  This is the key finding that motivates the analysis in the study.

\begin{figure}[!htbp]
\centering
\input{figures/tikz/fig01.tex}
{\captionsetup{labelformat=empty}\caption{\textbf{Figure 1.  Frequency estimates over time, female and male lawyers.}  For each 5-millisecond point in time running from 0.03 to 2.97 seconds, there are 1000 frequency estimates scattered for females (left) and males (right), respectively, from recordings assigned the highest likelihood of containing a self-recorded greeting.}}
\end{figure}
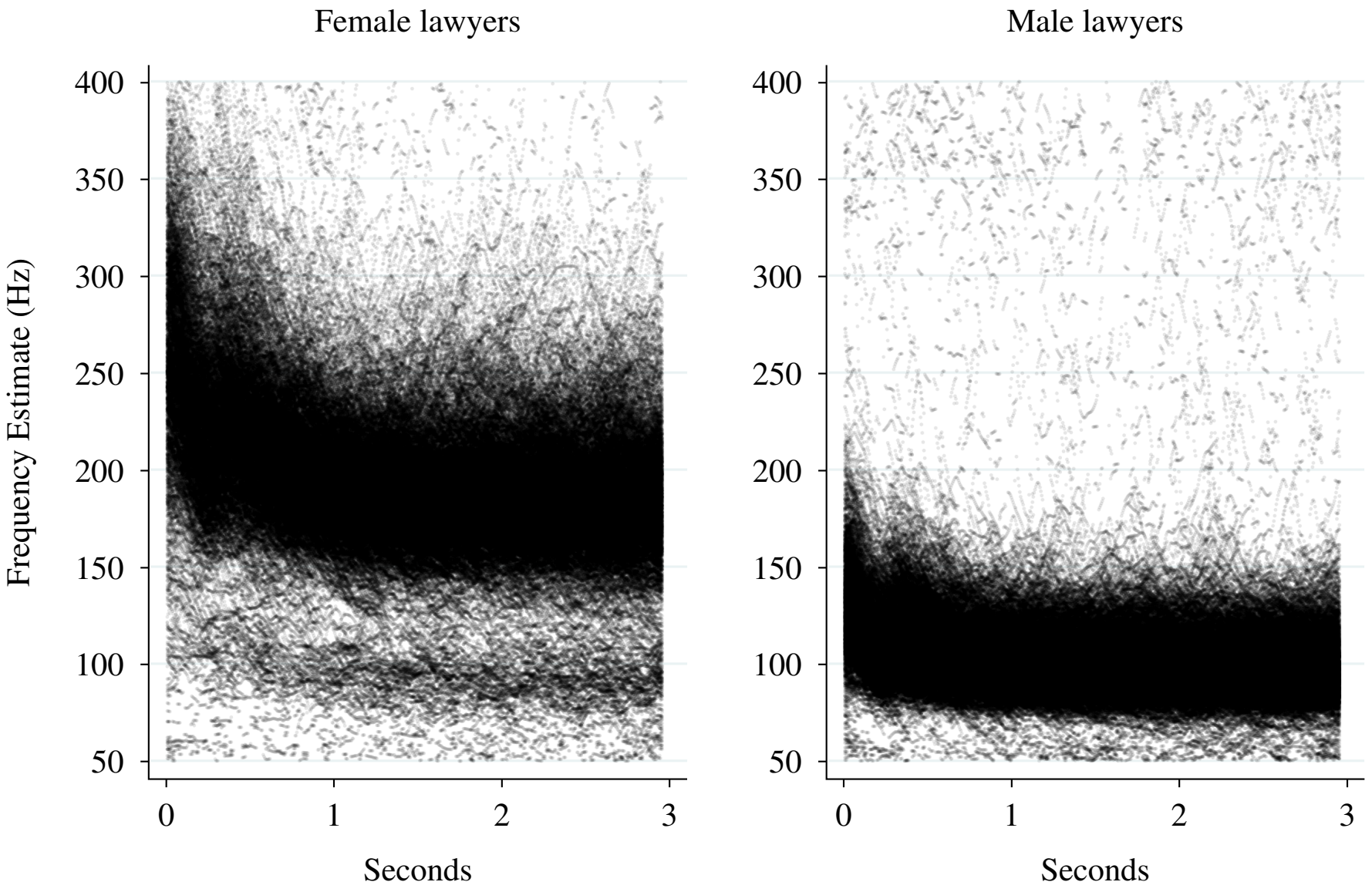
\section{Between- or Within-Person Bimodality?}
Does this secondary mode reflect a group of women who consistently speak like men, or individual women alternating between two modes (or both)?  I undertake the following steps to answer this question.  First, to address the variability in the total number of frequency estimates obtained from each recording, precisely 100 estimates are selected from each clip.  Specifically, each of the selected estimates corresponds to a percentile, thereby retaining acoustic information necessary to consistently represent the shape of each clip’s density.  In contrast, random sampling is unsuitable because it tends towards a unimodal or uniform density, thereby obscuring the true shape of each clip’s density.

Let $h_i(\,)$ be the empirical voice frequency density function for clip \emph{i.  }Then, for $p = 1, \ldots, 100$, each lawyer’s voice frequency percentile in Hz, $F_0^{i,p}$, is a number defined as the highest frequency estimate of clip \emph{i }such that:

\begin{equation}
\int^{F_0^{i,p}} h_i(\nu)\,\mathrm{d}\nu \le p/100
\tag{2}
\end{equation}
Second, the mean frequency estimate of each clip is subtracted from each of the individual percentile estimates ($F_0^{i,p}-\overline{F}_0^{i}$).  These demeaned estimates neutralize level differences in pitch between voicemail greetings.

Figure 2 presents results of kernel density estimations and histograms using these data.  To directly compare females to males, the density of each group is shifted by the group’s mean frequency estimate.  Using the probability assigned by the machine learning model, the subfigure on the right uses data from clips of 21,403 voicemail greetings that \emph{more likely than not} were recorded in first person by the lawyer, whereas the subfigure on the left uses data from a subset of these clips where this likelihood exceeds 95 percent (\emph{n }= 14,365).  The latter figure provides a more accurate representation of the density albeit at the cost of using a smaller sample.  In both subfigures, the female density has a secondary mode around 100 Hz, which is where the modal male voice frequency lies, a phenomenon I call \emph{mode-switching}.  In contrast, no such secondary modes are detected among the male densities.  These figures indicate that the secondary mode is not entirely driven by differences between voicemail greetings or by differences in the number of frequency estimates per greeting.

\begin{figure}[!htbp]
\centering
\input{figures/tikz/fig02.tex}
{\captionsetup{labelformat=empty}\caption{\textbf{Figure 2.  Demeaned frequency densities, female and male lawyers.}  To remove the influence of level differences between lawyers, \emph{recording-level} demeaned frequency estimates are used to estimate the density of the voice frequency.  Results are shifted rightward by the overall average frequency estimate of each gender group.  The left graph uses recordings with a high (95\%) threshold of the probability that the greeting was self-recorded by the lawyer, and the right graph uses recordings with a low (50\%) threshold.  Kernel densities (in solid lines) and histograms with 5 Hz bin widths (in gray bins) are indistinguishable.}}
\end{figure}
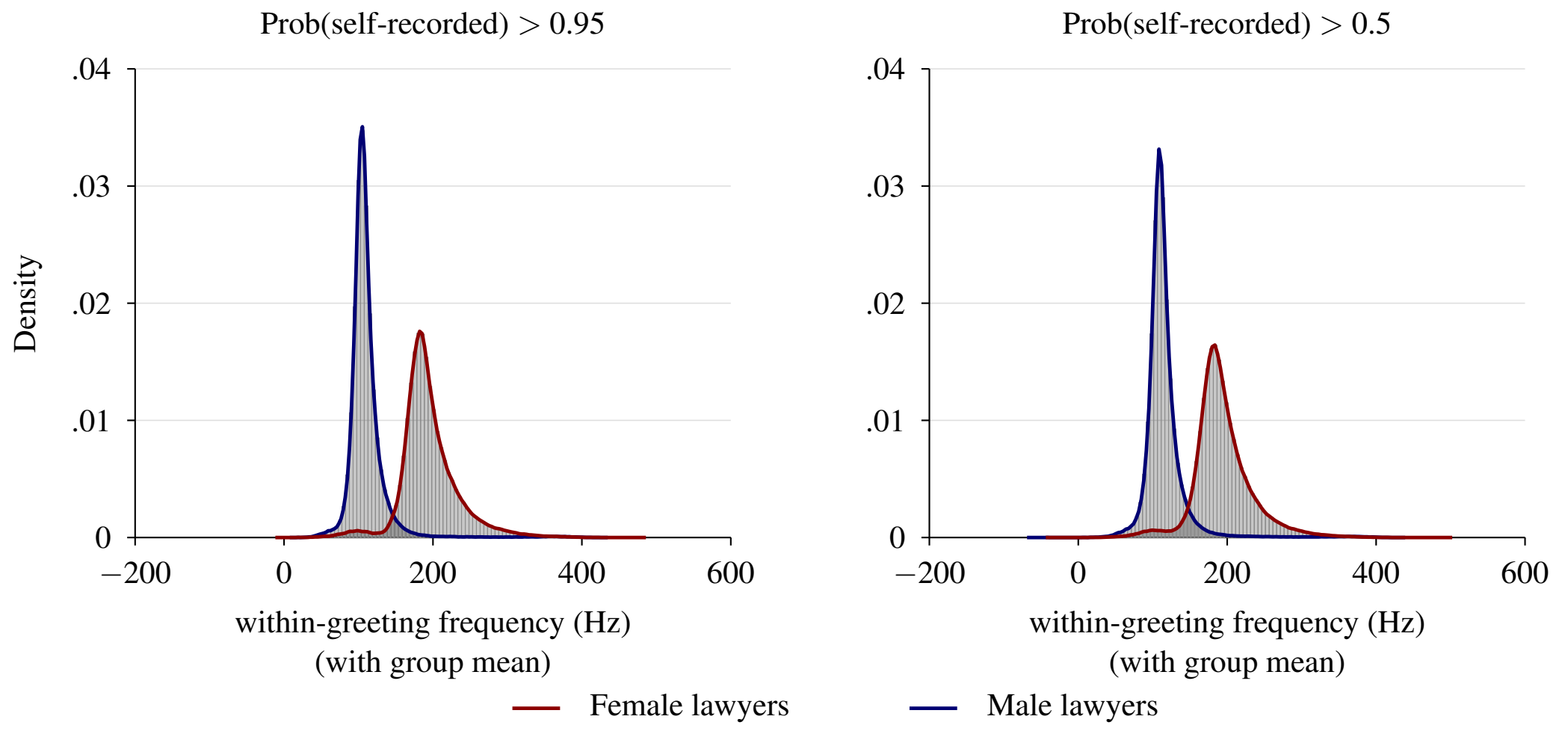
A common test for multimodality in the statistics literature draws from \hyperlink{m:silverman:1981}{Silverman (1981)}, who provides a theoretical framework to assess whether the true unobservable population density has a specific number of modes.  The basic idea builds on the property that when using a Gaussian kernel to estimate a density, the number of modes is a decreasing function of the bandwidth.  In plain terms, the more you smooth a histogram, the fewer peaks it shows.  The standard method entails (1) locating for every \emph{m} = 1, 2, ... the smallest bandwidth (‘critical bandwidth’) that can support \emph{m} modes or less, (2) generating smoothed bootstrapped samples from each critical density using a Gaussian kernel, and (3) estimating the density of each smoothed bootstrapped sample using the critical bandwidth.  The proportion of samples with greater than \emph{m} modes reflects the significance (i.e., \emph{p}-value) of the critical bandwidth.  A low \emph{p}-value is evidence against the null hypothesis that the underlying density has \emph{m} or fewer modes.  Put differently, if all the samples indicate \emph{m} or fewer modes, then the kernel density must be significantly oversmoothed to remove the appearance of mode \emph{m} + 1.  The test is seen as conservative since the bootstrapped samples are drawn from the critical density only and tends to underestimate the true number of modes.

Table 4 shows the results of the Silverman test against the null hypothesis that the underlying frequency density has \emph{m} or fewer modes.  For computational purposes, I used demeaned data from 1,000 randomly selected clips that were self-recorded by female lawyers.  For each additional mode, the test is performed by creating 50 perturbed samples of the 100,000 frequency percentiles using the critical bandwidth identified with precision of 0.01 Hz or lower.  The mode location refers to the distance from one’s mean frequency, estimated using 40 averaged shifted histograms (ASH-WARPing).  The results strongly reject the null hypothesis that the frequency density is unimodal (\emph{p} $<$ 0.02).\footnote{The test rejects a single mode but cannot reject two or more modes; however, modes 3 and above are more than 100 Hz from the mean and likely spurious rather than reflect robust features of the underlying density.}

\begin{table}[!htbp]
\centering\footnotesize
\renewcommand{\arraystretch}{1.05}
{\captionsetup{labelformat=empty}\caption{\textbf{Table 4.  Silverman test for the number of modes.}  The table shows the results of a Silverman test for the null hypothesis that the underlying frequency density has m or fewer modes.  This test used demeaned data from 1,000 randomly selected clips from the main dataset that were self-recorded by female lawyers.  For each additional mode, the test is performed by creating 50 perturbed samples of the 100,000 frequency percentiles using the critical bandwidth identified with precision of 0.01 Hz or lower.  The p-value is the proportion of samples that produced more modes than stated by the null.  The mode location refers to the distance from one’s mean frequency, estimated using 40 averaged shifted histograms (ASH-WARPing).}}
\begin{tabular}{lS[table-format=1.2]S[table-format=2]S[table-format=1.2]S[table-format=-3.2]}
\toprule
$H_0$ & \multicolumn{1}{c}{Critical Bandwidth (Hz)} & \multicolumn{1}{c}{Change (\%)} & \multicolumn{1}{c}{Silverman \emph{p}-value} & \multicolumn{1}{c}{Mode Location (Hz)} \\
\midrule
$m\le 1$ & 9.61 & {--} & 0 & -11.41 \\
$m\le 2$ & 3.6 & 63 & 0.98 & -86.15 \\
$m\le 3$ & 3.59 & 0 & 0.96 & 235.97 \\
$m\le 4$ & 3.58 & 0 & 0.62 & 169.33 \\
$m\le 5$ & 3.46 & 3 & 0.48 & -102.39 \\
\bottomrule
\end{tabular}
\end{table}
I next investigate how prevalent this phenomenon is among female lawyers in my sample.

\section{Is Mode-Switching Widespread?}
About a third of the women turn out to have bimodal pitch.  My empirical approach to finding them involves two steps: first, estimating the location of a low frequency mode in each individual clip.  Second, classifying clips into groups based on the estimates from step one.  In both steps, I use finite mixture models (FMM), a methodology extensively used to classify observations into groups (\hyperlink{m:deb:2012}{Deb, 2012}; \hyperlink{m:deb:1997}{Deb and Trivedi, 1997)}.

To estimate the frequency modes in each recording, an iterative procedure flexibly searches for the best fit between the 100 percentiles described above and a mixture of normal distributions.  Specifically, I approximate the density of each clip \emph{i }using the following model:

\begin{equation}
h_i = \sum_{k=1}^{g}\pi_{i,k}\,N\!\left(\mu_{i,k},\sigma_{i,k}^2\right)
\tag{3}
\end{equation}
In this model, $g$ is a predetermined number of components in the mixture, and $\mu_{i,k}$, $\sigma_{i,k}^2$ and $\pi_{i,k}$ are the component-specific mean, variance, and the share of component \emph{k }($\sum_k \pi_{i,k}=1$) respectively, to be estimated from the percentile data.

To increase precision, each clip was screened by (at least) one human listener.  I focus on the sample of recordings classified as self-recorded by female lawyers.  This process yielded 6,399 voicemail greetings.  The \emph{mean }voice frequency in this sample is 195 Hz.  Some experimentation indicated that five components ($g=5$) were optimal to fit the individual densities and detect the secondary mode.  Table 5 shows aggregate model fit for a variety of mixture models using the 100 demeaned percentiles of a random subsample of 1,000 clips from all 6,399 clips in the sample of verified self-recorded female lawyers.  In general, lower values of Akaike’s Information Criterion (AIC) and Bayesian Information Criterion (BIC) are better, but computational costs grow exponentially with $g$, the number of components in the mixture.  The rightmost column of the table shows that $g=5$ maximizes model fit according to BIC, and the marginal improvement from $g=5$ onwards is below 1\% according to AIC.

\begin{table}[!htbp]
\centering\footnotesize
\renewcommand{\arraystretch}{1.05}
{\captionsetup{labelformat=empty}\caption{\textbf{Table 5.  Fit of finite mixture models by number of components.}  This table shows aggregate model fit for a variety of mixture models using 100 demeaned percentiles of a random sample of 1,000 clips from all 6,399 clips in the sample of verified self-recorded female lawyers.  The results show that $g=5$ maximizes model fit according to Bayesian information criterion (BIC), and the marginal improvement from $g=5$ onwards is below 1\% according to Akaike’s information criterion (AIC).}}
\begin{tabular}{lrS[table-format=-6]S[table-format=2]S[table-format=7.1]S[table-format=1.4]S[table-format=7.1]S[table-format=-1.4]}
\toprule
Model & \multicolumn{1}{c}{Obs.} & \multicolumn{1}{c}{ll(model)} & \multicolumn{1}{c}{df} & \multicolumn{1}{c}{AIC} & \multicolumn{1}{c}{AIC (\% change)} & \multicolumn{1}{c}{BIC} & \multicolumn{1}{c}{BIC (\% change)} \\
\midrule
fmm1 & 100,000 & -509800 & 2 & 1019604 & {} & 1019623 & {} \\
fmm2 & 100,000 & -497941 & 5 & 995891.9 & 2.3256 & 995939.5 & 2.3228 \\
fmm3 & 100,000 & -496770 & 8 & 993556.3 & 0.2345 & 993632.4 & 0.2317 \\
fmm4 & 100,000 & -496509 & 11 & 993040 & 0.0520 & 993144.7 & 0.0491 \\
fmm5 & 100,000 & -496462 & 14 & 992952.6 & 0.0088 & 993085.8 & 0.0059 \\
fmm6 & 100,000 & -496445 & 17 & 992924.6 & 0.0028 & 993086.4 & -0.0001 \\
fmm7 & 100,000 & -496441 & 20 & 992922.5 & 0.0002 & 993112.8 & -0.0027 \\
\bottomrule
\end{tabular}
\end{table}
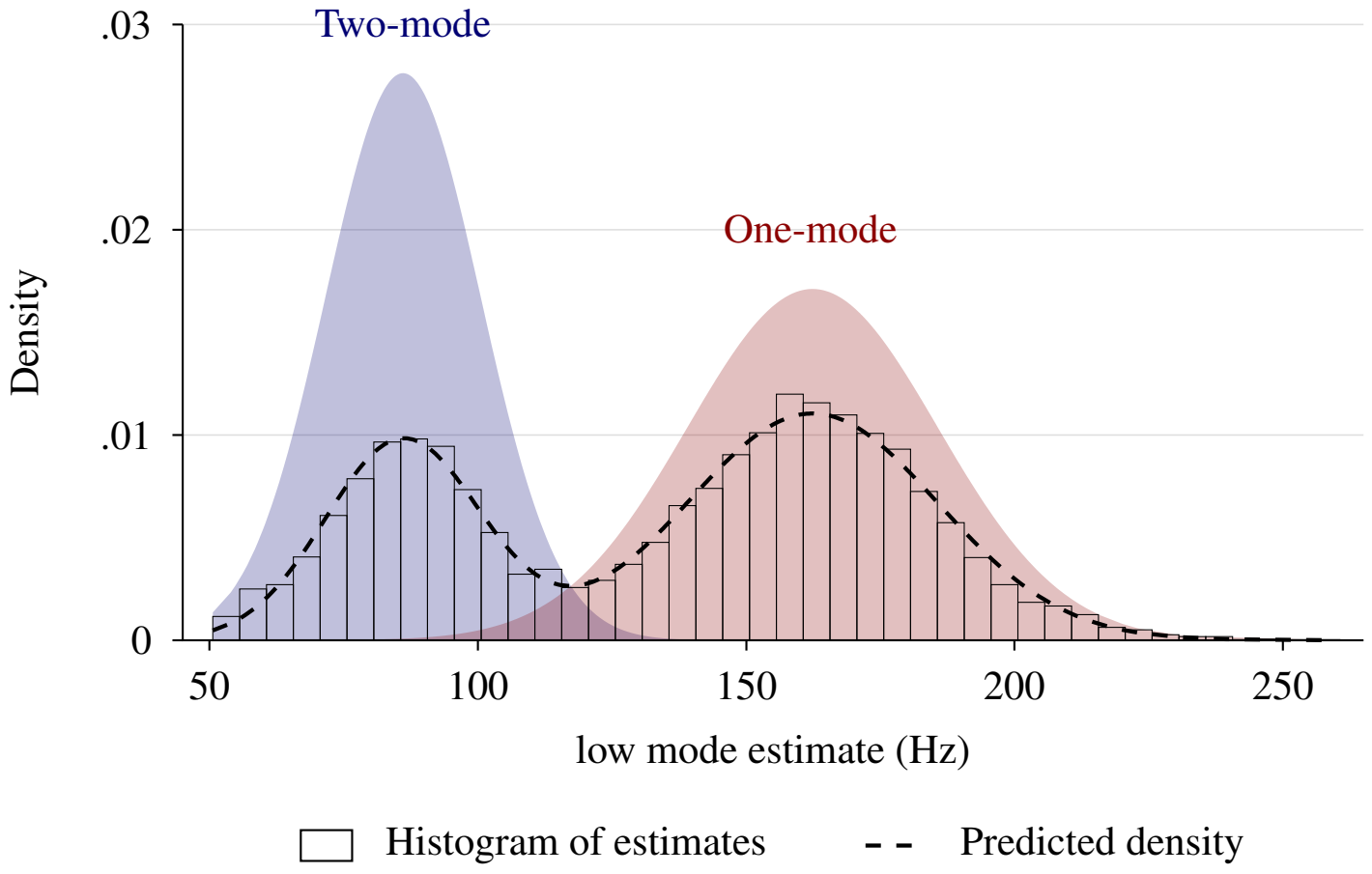
\begin{figure}[!htbp]
\centering
\input{figures/tikz/fig03.tex}
{\captionsetup{labelformat=empty}\caption{\textbf{Figure 3.  Estimated location of each greeting’s lowest mode, female lawyers.}  The location of a low mode is individually estimated for each of 6,399 verified self-recorded greetings of female lawyers. The estimation results indicate two clusters of estimates defining two groups, where the two-mode group comprises 36\% of the recordings. The smooth curves are the individual FMM components.}}
\end{figure}
In Figure 3, I present clip-level estimation results of the lowest frequency mode location (i.e., $\min_k \mu_{i,k}$).  The histogram shows two distinct clusters of estimates consistent with two types of frequency densities.  To group the estimates, I use a two-component mixture model ($g=2$).  The predicted density based on this model is depicted in the same figure with a dashed line along with the predicted individual normal distributions in the mixture.  The implied cut-off of 115 Hz between the two groups puts 36 percent of female lawyers in the two-mode group (delta method standard error 0.7).  Their low mode estimates sit more than 80 Hz below their \emph{average} frequency estimate.

For robustness, Table 6 shows how the estimated shares of two-mode (bimodal) and one-mode (unimodal) clips vary with alternative specifications for estimating frequency modes.  Rows 1-6 use a random subsample of 1,000 clips from these 6,399 clips, though the exact number of observations may vary slightly due to failure of FMM convergence.  Row 7 uses the full sample of 6,399 clips, and uses gamma instead of normal densities with a 5-component mixture.  The estimated share of bimodal clips stabilizes from Row 4 ($g$ = 5) onwards, supporting Table 5 in showing that $g$ = 5 maximizes the model fit.

One concern is a known quirk of pitch tracking.  A sound wave that repeats every 5 milliseconds (200 Hz) also repeats every 10 milliseconds, so an algorithm can report half the true pitch (100 Hz).  The algorithm used here guards against this by favoring the shorter period (the higher pitch) when the two fit about equally well.  Strengthening that preference, or changing the analysis window, leaves the share of two-mode women between 33 and 37 percent.  Switching off a second safeguard, Praat’s penalty on sharp changes in pitch, raises the share to about two-thirds (Table S2), which shows how much the estimate depends on this protection.  The low band also appears throughout the greeting and sits near 100 Hz, well above the roughly 50 Hz typical of vocal fry (\hyperlink{m:blomgren:1998}{Blomgren et al., 1998}; \hyperlink{m:wolk:2012}{Wolk et al., 2012}; Figure S6).

\begin{table}[!htbp]
\centering\footnotesize
\renewcommand{\arraystretch}{1.05}
{\captionsetup{labelformat=empty}\caption{\textbf{Table 6.  Robustness of bimodality to low mode measures.}  This table shows how the estimated shares of two-mode (bimodal) and one-mode (unimodal) clips vary with alternative specifications for estimating the clip-level frequency modes.  Results are from a 2-component FMM applied to the different individual low mode estimates.  The number of observations column refers to the clip-level FMM estimation of the random sample of 1,000 clips from the 6,399 verified self-recorded greetings by female lawyers.  Missing observations are due to clip-level convergence failures.  The bottom row presents results from the full sample of verified female lawyers, substituting normal with gamma densities in a 5-component mixture.  The results are similar for all but the 2 and 3 component models.  For these, the mode shares were significantly skewed toward the primary mode relative to the other results.}}
\begin{tabular}{lcc@{\hspace{0.5em}(}S[table-format=1.3]@{,\ }S[table-format=1.3]@{)\hspace{0.5em}(}S[table-format=2.3]@{,\ }S[table-format=2.3]@{)\hspace{0.8em}}c@{\hspace{0.5em}(}S[table-format=3.3]@{,\ }S[table-format=3.3]@{)\hspace{0.8em}}r}
\toprule
Row & \multicolumn{1}{c}{\shortstack[l]{Individual FMM\\Components}} & \multicolumn{1}{c}{Group} & \multicolumn{2}{c}{\shortstack{95\% C.I.\\(Share)}} & \multicolumn{2}{c}{\shortstack{95\% C.I.\\(Location)}} & \multicolumn{1}{c}{Group} & \multicolumn{2}{c}{\shortstack{95\% C.I.\\(Location)}} & \multicolumn{1}{c}{Obs.} \\
\midrule
1 & 2 & Two-mode & 0.085 & 0.124 & 84.306 & 90.325 & One-mode & 179.291 & 182.219 & 1,000 \\
2 & 3 & Two-mode & 0.275 & 0.335 & 84.854 & 88.660 & One-mode & 169.137 & 172.829 & 999 \\
3 & 4 & Two-mode & 0.324 & 0.389 & 84.979 & 88.612 & One-mode & 163.034 & 167.051 & 998 \\
4 & 5 & Two-mode & 0.348 & 0.416 & 84.535 & 88.411 & One-mode & 160.970 & 165.396 & 1,000 \\
5 & 6 & Two-mode & 0.371 & 0.439 & 84.177 & 87.852 & One-mode & 159.477 & 163.799 & 990 \\
6 & 7 & Two-mode & 0.365 & 0.436 & 84.496 & 88.500 & One-mode & 157.795 & 162.334 & 989 \\
7 & 5 (Gamma) & Two-mode & 0.371 & 0.398 & 87.362 & 89.116 & One-mode & 163.494 & 165.054 & 6,399 \\
\bottomrule
\end{tabular}
\end{table}
\begin{figure}[!htbp]
\centering
\input{figures/tikz/fig04.tex}
{\captionsetup{labelformat=empty}\caption{\textbf{Figure 4.  Demeaned frequency histograms by mode group, female lawyers.}  Based on the two-mode and one-mode classification in Figure 3, histograms of the demeaned frequency estimates are shown for each group of female lawyers.  The results show a unimodal density for the one-mode group and a bimodal density for the two-mode group with a low secondary mode accounting for 8.5\% (standard error 0.20 percentage points) of the density.}}
\end{figure}
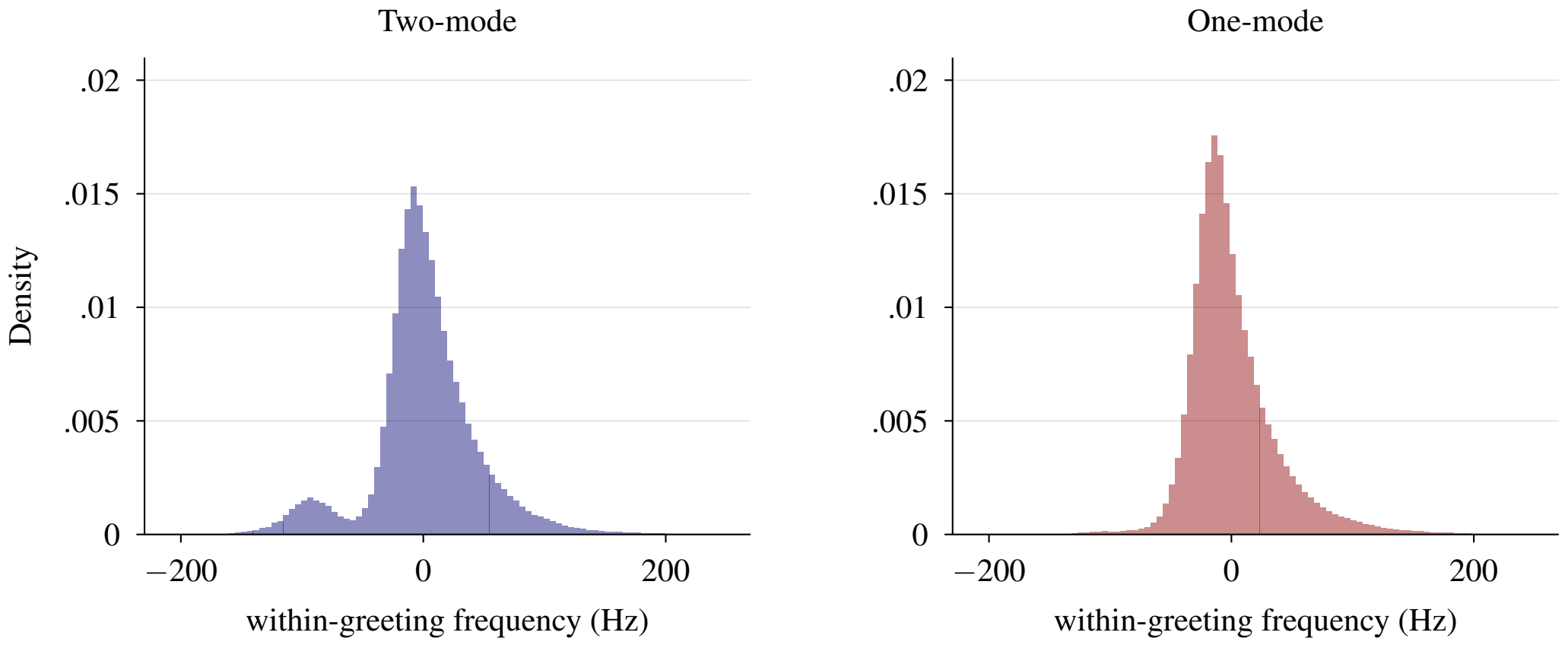
Using the demeaned percentiles described above, I plot the histograms of each group of female lawyers in Figure 4.  The histogram of female lawyers associated with the high values of low mode estimates (one-mode group) shows no sign of bimodality, whereas the histogram of the two-mode group clearly displays a bimodal density.  For this group, the primary mode is located at 197 Hz and the secondary mode is located at 96 Hz, where the latter accounts for 8.5 percent (delta method standard error 0.2 percentage points, adjusted for clip-level clustering) of the 5-component mixture density.

\section{Is Mode-Switching Context-Specific?}
Does the pattern vary?  It is more common among junior women, and data from several other sources show it in other workplace settings too.  Using the same mixture model methodology described earlier, I summarize the estimation results in Figures 5 and 6.  In these figures, I show the estimated fraction of females with bimodal speech including 95 percent confidence intervals.  In each row, the total number of recordings used to estimate the mixture model is reported in Table S4.

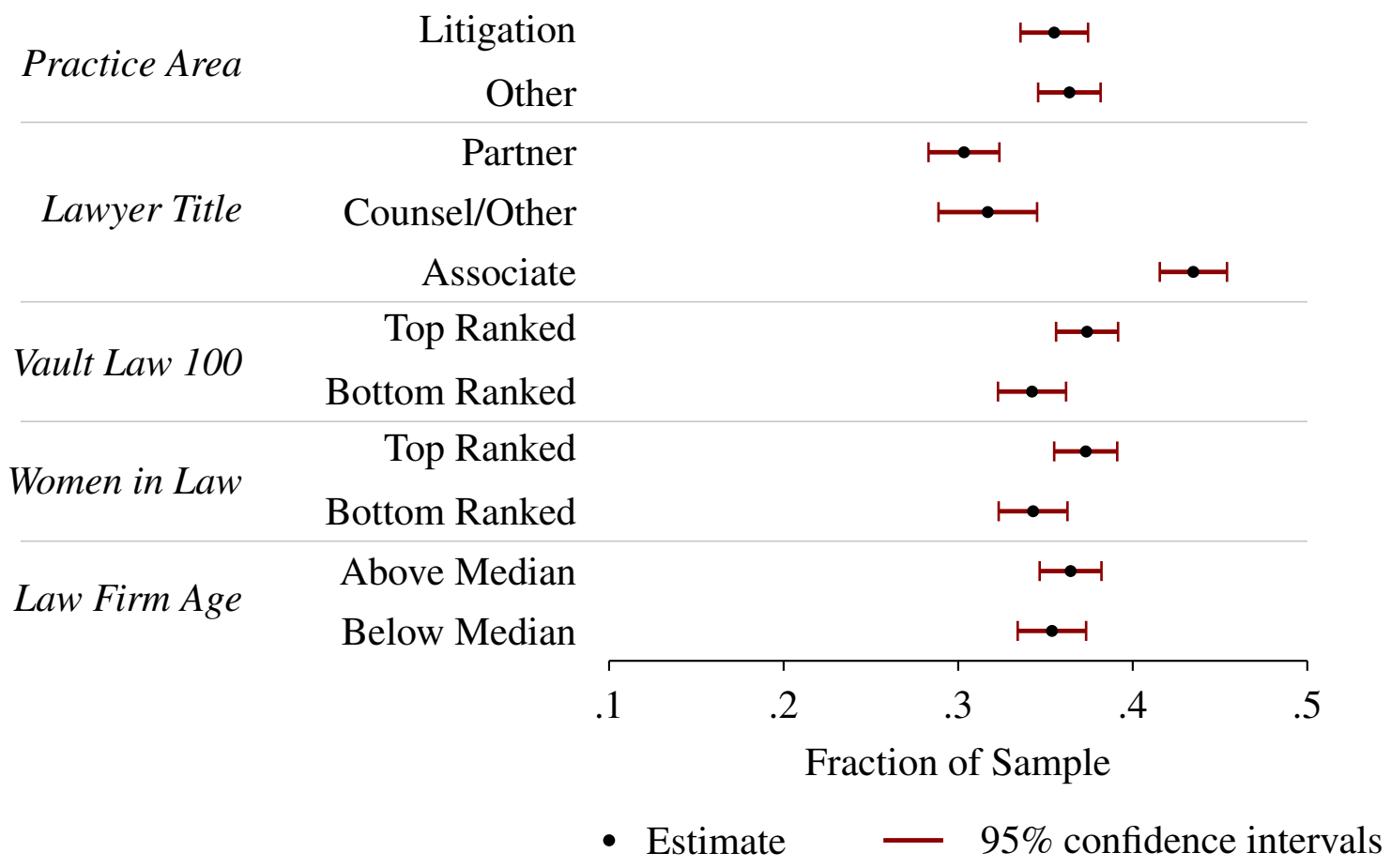
\begin{figure}[!htbp]
\centering
\input{figures/tikz/fig05.tex}
{\captionsetup{labelformat=empty}\caption{\textbf{Figure 5.  Share of bimodal recordings by lawyer characteristics, main sample.}  This figure displays the estimated share (with associated 95\% confidence intervals) of recordings in each sample that contain bimodal frequency densities.  The estimation procedure is based on a finite mixture model (FMM) methodology further explained in the text.  Using the sample of 6,399 self-recorded voicemail greetings of female lawyers, the number of clips in each subsample is reported in Table S4.  Six unranked firms were omitted from the Women in Law comparison.  Vault Law 100 and Women in Law are firm rankings.  See text for description of subsamples.}}
\end{figure}
In Figure 5, I present results using the main sample of 6,399 female lawyers.  Starting at the top of the figure, I show estimation results for lawyers who include litigation as one of their practice areas versus those who do not.  I hypothesize that litigators may interact differently with clients and judges relative to non-litigators; however, I find no difference between the two groups.  In contrast, the incidence of bimodal voice patterns does significantly vary by seniority.  Voice frequency densities of 31 percent of senior lawyers, including Partners and Counsels, are classified as bimodal, yet 43 percent of all Associates mode-switch.  Many factors could drive this difference.  Observable characteristics explain little of the pattern itself: removing graduation-year, firm, title and litigator effects barely changes the low-mode estimates (correlation 0.985), and classifying the residuals yields a two-mode share of about 36 percent, the same as at baseline (Table S2).

The subsequent categories in the figure focus on differences between firms.  In general, I find no evidence for variation in the incidence of mode-switching based on firm prestige, age or female representation.  One reason for this could be that the firms that I study represent a very homogeneous sector.  For example, based on 2018 ALM data (NLJ 500 and NLJ Female Scorecard), the average share of females in these firms was 0.36 with a standard deviation of 0.03 indicating limited between-firm variation (Table 1).  Likewise, also with a standard deviation of 0.03, the average share of female partners was 0.21.  This homogeneity may be reflected in the distribution of behaviors in these firms, including speech patterns.

I next turn to estimation results using auxiliary data.  These samples are significantly smaller in size than the main sample of female lawyers as reflected in the wider confidence intervals in Figure 6 relative to Figure 5.  Nonetheless, these data are meant to address three related questions: First, is the relatively lower incidence of mode-switching among senior lawyers reflected prior to or only after a promotion?  Second, does the tendency to mode-switch persist after switching jobs or beyond the first few seconds of an introductory sentence?  And third, do similar findings emerge in other professions, specifically female-dominated ones?

To answer the first question, it would be ideal to compare the voicemail greetings of workers before to after they get promoted.  However, it is rare for a worker to change their voicemail greeting immediately following a promotion (and in general).  Instead, I analyze the set of Associates from the main sample that were promoted within about two years.  The estimates indicate that approximately 40 percent of this subsample mode-switch, which is not significantly different from the estimated 43 percent of all Associates.  This suggests that the lower incidence of mode-switching among female senior lawyers is not explained solely by selection (i.e., mode-switching prior to promotion), and is consistent with a change in behavior after promotion, though the data cannot show this directly.

\begin{figure}[!htbp]
\centering
\input{figures/tikz/fig06.tex}
{\captionsetup{labelformat=empty}\caption{\textbf{Figure 6.  Share of bimodal recordings, auxiliary samples of females.}  This figure uses supplemental data.  The number of clips in each subsample is reported in Table S4.  The samples are promoted associates, lawyers who switched firms, Supreme Court oral arguments, law firm assistants and real estate agents.  See text and Section A for more details about these samples.}}
\end{figure}
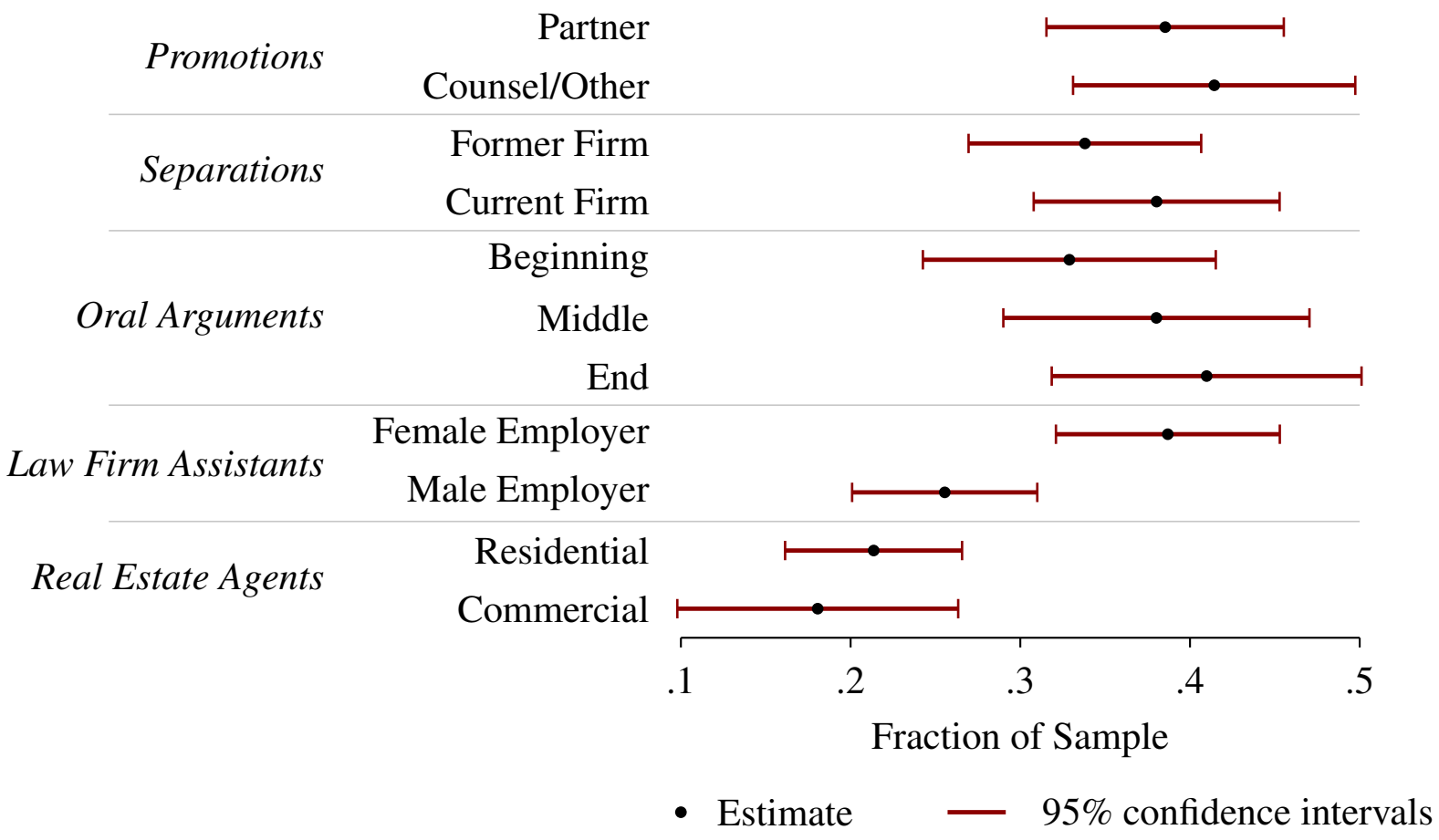
One context that forces a worker to change their voicemail greeting is switching jobs.  About two years after the initial data collection, I recruited MTurk workers to check the lawyers’ webpages and follow up on broken links.  I was able to analyze the voicemail greetings of 198 female lawyers at their new place of work.  Overall, before and after the move alike, slightly more than one third of the greetings are bimodal (two-mode).\footnote{More details about this sample are available in Section A.4.  At the individual level, 48 percent of lawyers classified as two-mode at their first firm were also two-mode at their new firm.  The sample is too small for firm conclusions.}

To investigate persistence in mode-switching over the duration of a speech, I use data from oral arguments at the U.S. Supreme Court.  In these arguments, the opening sentence of each lawyer is: “Mr. Chief Justice, may it please the Court” and the time allocated to each lawyer is 30 minutes.  Although the set of lawyers who argue in the Court is highly specialized, this context allows me to examine lawyers outside their firm as well as whether my findings extend beyond introductory sentences in an equally male-dominated environment (\hyperlink{m:biskupic:2014}{Biskupic et al., 2014)}.  Data from 129 oral arguments made by female advocates between 1985 and 2005 suggest that they do.

Recordings of these arguments are publicly available.  I collected three voice samples from every recording, each trimmed to 3 seconds.  The samples are from the opening sentence, closing sentence, and one sentence taken from the middle of the argument (approximately minute 15).  Using the opening sentence data, I find similar results to those of senior lawyers in the main sample: 33 percent of the advocates were classified as bimodal.  Beyond the first 3 seconds, the estimates suggest that 38 percent of the middle-of-argument sample and 41 percent of the end-of-argument sample have a secondary mode; the differences are statistically insignificant.  Overall, the findings identify mode-switching as a phenomenon outside the office and beyond the introductory sentence.

The next set of results comes from two female-dominated professions: executive assistants, and real estate agents.  Beginning with the former, I analyzed voicemail greetings recorded by female executive assistants on behalf of a lawyer.  Given the salience of gender identity in this article, I estimate the mixture model for assistants employed by male and female lawyers, separately.  I find that assistants employed by female lawyers mode-switch at a rate of 39 percent.  However, assistants employed by male lawyers are significantly less likely to mode-switch: only 26 percent are classified as bimodal.

Finally, I analyze data from RE/MAX, a large American real estate franchise.  Like lawyers, real estate agents must be licensed to practice.  Females comprise a large majority of the sector (58.9 percent of 1.1 million workers based on the 2019 Current Population Survey).  Overall, I find the lowest incidence of mode-switching among this group of female workers.  Bimodal vocalization is detected in voicemail greetings of only 21 percent of residential agents and 18 percent of commercial agents.

In sum, the pattern appears beyond lawyers and beyond the first few seconds of speech.  It also varies with seniority and occupation, which a pitch-tracking artifact would be unlikely to do.

\section{Perceptions from Bimodal Vocalization}
The findings above indicate that a significant proportion of female workers mode-switch.  Do listeners notice?  Previous studies using fMRI show how the human brain distinguishes between high and low frequency signals and uses this information to discriminate between males and females.  Specifically, high frequencies consistently evoke a greater degree of cortex activation (e.g., \hyperlink{m:weston:2015}{Weston et al., 2015)}.  Although humans may detect subtle acoustic differences between unimodal and bimodal clips, this does not imply that these differences provide meaningful labor market-related cues.

In a separate survey, I recruited 100 female and 100 male workers on Amazon’s Mechanical Turk (MTurk).  The recruitment was based on first-come-first-served and was limited to U.S. residents who completed at least 10,000 tasks on the platform with an approval rating of 99 percent or more.  Raters were paid a flat fee.  The workers ranged from age 18 through 74 with the median age being 36.

I paired 200 clips of female lawyers from the two-mode group with 200 clips of female lawyers from the one-mode group, where each pair had nearly identical mean frequency (within 1 Hz of each other).  The selection of the pairs, including the order in which they appeared both within and across pairs, was randomized across workers.  Each participant received a random set of 10 paired clips to rate on a 7-point Likert scale.

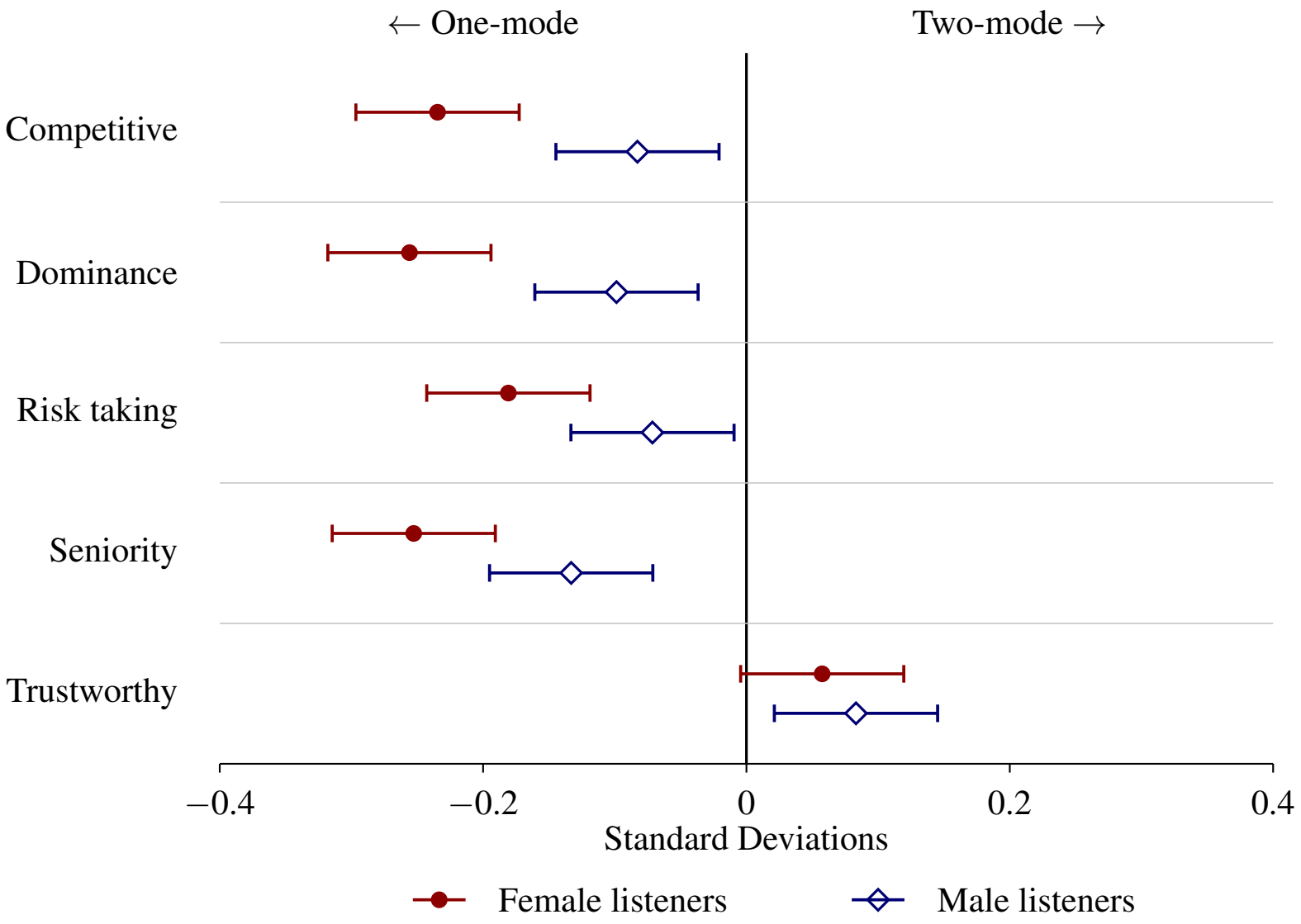
\begin{figure}[!htbp]
\centering
\input{figures/tikz/fig07.tex}
{\captionsetup{labelformat=empty}\caption{\textbf{Figure 7.  Listener ratings of two-mode relative to one-mode voices.}  100 female and 100 male U.S. survey participants were recruited on Amazon’s Mechanical Turk (MTurk).  Each worker received 10 paired clips ( $<$ 1 Hz difference in frequency means) to rate on a relative 7-point Likert scale.  The distance between each point and the vertical line is the perceived difference between the two-mode and one-mode groups in terms of standard deviations of each attribute’s ratings.  Points to the left of the zero line mean that the one-mode voice was rated higher.  Survey results suggest that humans, especially females, perceive unimodal vocalization significantly more dominant and high ranking than bimodal vocalization.}}
\end{figure}
In the survey, each pair of clips was played and participants were asked to provide their relative impression of the lawyers on five attributes: competitiveness, dominance, risk-taking, seniority, and trustworthiness.  Results from this survey are presented in Figure 7.  Each point in this figure represents the mean deviation from a neutral rating (i.e., point 4 on the scale), scaled by the standard deviation of the attribute ratings.  A point to the left of the vertical line means that workers perceived the attribute to resonate more strongly with lawyers from the one-mode group than the two-mode group.  The results suggest a similar pattern for both male and female listeners: female lawyers with unimodal densities are perceived as more competitive, dominant, risk-taking and senior (but slightly less trustworthy) than female lawyers with bimodal densities.  The differences perceived by females are significantly larger than by males.  Female listeners rate unimodal vocalization about one quarter of a standard deviation more dominant and senior than bimodal vocalization.  For male listeners, the perceived difference is about half that size.\footnote{Pairs were matched on mean pitch, so a two-mode speaker’s main voice sits slightly higher than her partner’s.  That difference does not drive the ratings.  Holding fixed the share of time the two-mode speaker spends in the low mode, the gap between the two main voices has no detectable effect, while each additional 10 percentage points of low-mode time lowers ratings of dominance, seniority and competitiveness by about 0.2 to 0.3 standard deviations (the one-mode clip’s main mode is proxied by its mean).  The pattern holds for women and men listeners alike.}

In sum, results from this survey suggest that humans use the acoustic signal to inform their perceptions of the speaker.\footnote{Listeners rate the two groups differently even though they can hardly tell them apart when asked to pick the two-mode clip.  In a separate test, listeners heard two-mode and one-mode clips with nearly identical mean pitch, played in reverse, and were asked which was two-mode.  They were right 52.5 percent of the time, close to chance (Section E).}  One-mode lawyers are perceived as significantly more dominant and senior than two-mode lawyers.\footnote{For robustness, I explore the role of verbal content but do not find meaningful differences in the choice of words by both groups.  See Table S3 for this comparison.}

\section{Mean Voice Frequency and Deep Voice Premium}
Does a deeper voice pay off for women at these firms?  To check, I describe the cross-sectional variation among female lawyers in the law firms that I study.  For this exercise, I use the mean voice frequency estimate ($\overline{F}_0^{i}$) in each voicemail greeting.

As mentioned, a large literature studies the relationship between a person’s mean voice frequency and other attributes of the speaker.  Numerous studies have found that listeners tend to judge speakers with deeper voices more favorably.  For example, speakers with deeper voices are perceived as more attractive, dominant, mature, and honest (\hyperlink{m:imhof:2010}{Imhof, 2010}; O’Hair and Cody, 1987).  Other studies have found that they are perceived as more truthful and empathic, and to possess greater leadership capacity (\hyperlink{m:klofstad:2012}{Klofstad et al., 2012}; \hyperlink{m:apple:1979}{Apple et al., 1979)}.  One study by \hyperlink{m:mayew:2013}{Mayew et al. (2013)} uses data from quarterly conference call recordings of public companies listed in the S\&P 1500 to find that CEOs (albeit all male) with deeper voices manage larger companies.  Likewise, several lab experiments document volitional voice frequency modulation by speakers.  For example, in a simulated interview, \hyperlink{m:leongomez:2017}{Leongómez et al. (2017)} show that interviewees speak in a higher voice when randomly assigned to a higher status interviewer (e.g., by varying title).  Relatedly, voice frequency has been shown to change concurrently with superficial exaggeration or reduction of body size by a speaker (\hyperlink{m:pisanski:2016}{Pisanski et al., 2016)}.

\begin{figure}[!htbp]
\centering
\input{figures/tikz/fig08.tex}
{\captionsetup{labelformat=empty}\caption{\textbf{Figure 8.  Distribution of mean voice frequency.}  This figure shows the histogram of mean frequencies for the 6,399 verified self-recorded female lawyer clips from the main dataset. The histogram shows a bell-shaped distribution around approximately 200 Hz, the primary female vocal mode.}}
\end{figure}
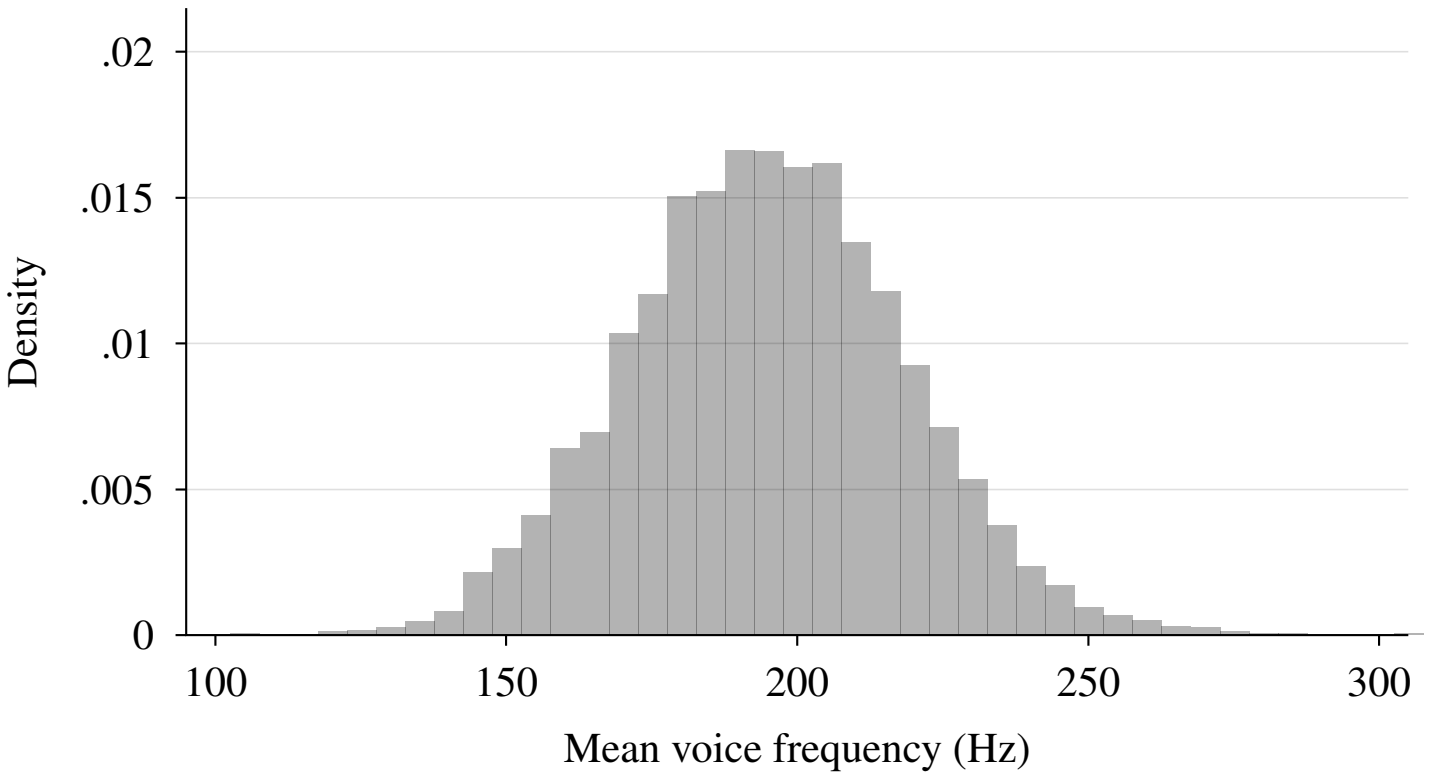
As a result, workers may choose to lower their voice to exploit these perceptual biases (\hyperlink{m:smith:2005}{Smith and Patterson, 2005)}.  Particularly in the context of the male-dominated work environment that I study, females may wish to permanently adopt a “male” voice frequency.  Figure 8 shows the histogram of the mean voice frequency for all 6,399 female lawyers in the main sample.  As seen, the distribution is bell-shaped and centered around 200 Hz, the female vocal mode, with no sign of a group of women whose average pitch sits in the male range.  This figure underscores how the use of the mean can be misleading, where the econometrician may conclude that the data generating process is unimodal.

Finally, I do not find strong evidence for a “deep voice premium” among female lawyers.\footnote{Relatedly, there is a body of research that specifically assesses a beauty premium in the market for lawyers.  Using longitudinal data on graduates from one U.S. law school, \hyperlink{m:biddle:1998}{Biddle and Hamermesh (1998)} document a beauty premium with respect to lawyer earnings.  They show that lawyers who meet normative beauty standards earn more than others.  However, for the average worker, the returns to investing time or money to increase beauty have been found not to outweigh the costs (\hyperlink{m:lee:2012}{Lee and Ryu, 2012}; \hyperlink{m:das:2011}{Das and DeLoach, 2011)}, and an empirical challenge to exploring beauty-based code-switching is the difficulty of measuring beauty in an objective manner across time and space.}  Although the mean voice frequency is strongly positively correlated with being an Associate (Figure 9, middle panel) relative to a Partner, the relationship becomes insignificant when controlling for years of experience (Figure 9, right panel), which is also a close proxy for age.

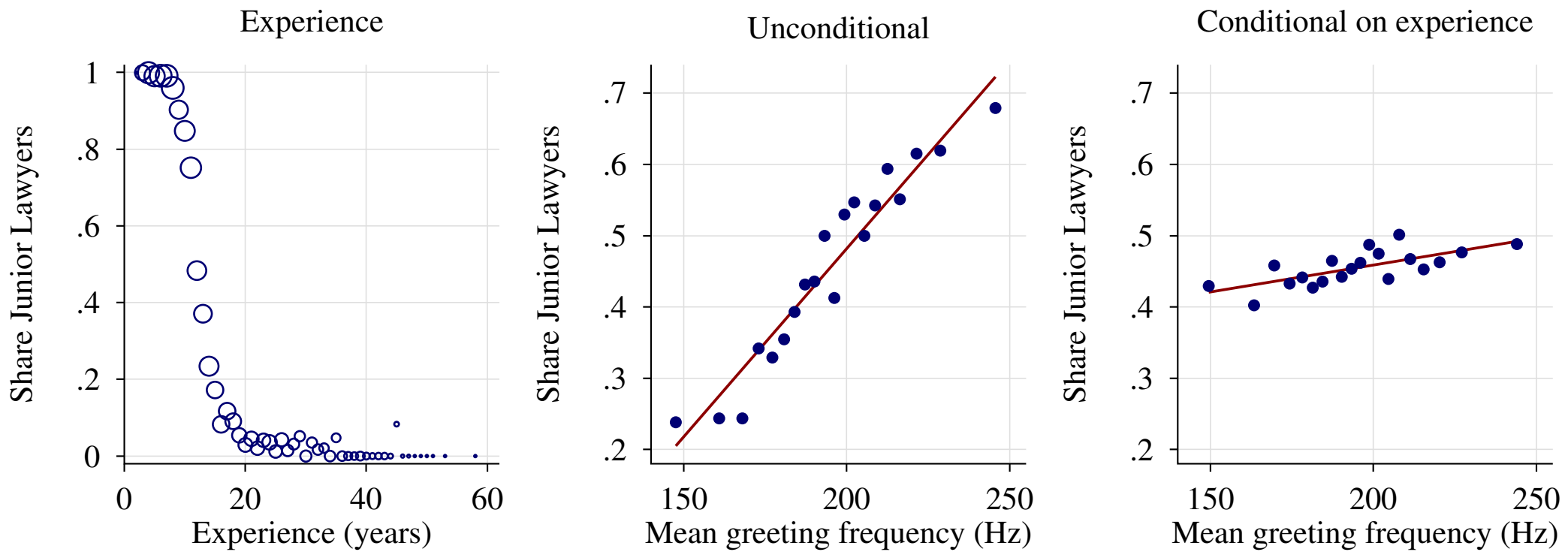
\begin{figure}[!htbp]
\centering
\input{figures/tikz/fig09.tex}
{\captionsetup{labelformat=empty}\caption{\textbf{Figure 9.  Experience, mean voice frequency and seniority among female lawyers.}  \emph{Left panel.}  This scatterplot shows the relationship between the share of Associates and experience (years from J.D.) among 4,682 female lawyers from the main dataset with experience data.  The size of each circle is proportional to the number of female lawyers at each experience-year level.  \emph{Middle and right panels.}  This figure shows binned scatterplots of an indicator for “Associate” and the mean frequency of 4,682 female lawyers from the main dataset with experience data.  The middle panel shows a strong positive correlation between the mean frequency and the likelihood of being junior; however, as seen in the right panel, the relationship becomes significantly weaker when controlling for experience.}}
\end{figure}
\FloatBarrier
\section{Conclusion}
Workplace norms are often set by the in-group, so conforming to them asks more of the out-group (\hyperlink{m:akerlof:2000}{Akerlof and Kranton, 2000)}.  In a male-dominated workplace, women may face more pressure than men to change how they behave and to “fit in,” and their responses can be subtle.

Just as language can reflect identity (\hyperlink{m:auer:1998}{Auer, 1998}; \hyperlink{m:myers-scotton:1995}{Myers-Scotton, 1995)}, so can nonverbal vocalization (\hyperlink{m:argyle:1972}{Argyle, 1972)}.  The mode-switching documented here suggests a parallel with code-switching, a concept that originated in linguistics (\hyperlink{m:gardner-chloros:2009}{Gardner-Chloros, 2009}; \hyperlink{m:heller:1992}{Heller, 1992)} and has been extended to brief forms of out-group expression (e.g., \hyperlink{m:jeffries:2015}{Jeffries et al., 2015)}.  Unlike other accommodative behaviors (\hyperlink{m:giles:1997}{Giles and Powesland, 1997)}, code-switching preserves the integrity of each underlying norm (\hyperlink{m:heller:1988}{Heller, 1988)}: a bilingual speaker who switches languages also switches accents.  The women I study likewise move between two intact modes rather than blending them.  Research links code-switching to psychological costs (\hyperlink{m:mccluney:2019}{McCluney et al., 2019)}.

In economic models of identity, a worker typically conforms to the norms of one group or the other (\hyperlink{m:austen-smith:2005}{Austen-Smith and Fryer, 2005)}, and market norms may reflect short-lived fashions (\hyperlink{m:pesendorfer:1995}{Pesendorfer, 1995)} or persistent social customs (\hyperlink{m:akerlof:1980}{Akerlof, 1980)}.  Social influence also shapes the choices of out-group members in schooling (\hyperlink{m:fryer:2010}{Fryer and Torelli, 2010)} and professional identity (\hyperlink{m:bursztyn:2017}{Bursztyn et al., 2017)}, and making a social identity salient shifts people’s patience and risk-taking (Benjamin et al., 2010).  \hyperlink{m:bloch:2025}{Bloch and Kranton (2025)} show that when people cannot tell whom they are dealing with, minority members tend to adopt the majority’s behavior, a “tyranny of the majority.”  A voicemail greeting is a natural case of that uncertainty, since it is recorded for callers the speaker cannot know in advance.  Moving between both modes may be one response to that uncertainty.

Communication across groups has long been seen as a source of labor market frictions (\hyperlink{m:lang:1986}{Lang, 1986)}.  Recent evidence suggests these frictions shape who ends up in social-skill-intensive jobs (\hyperlink{m:noray:2026}{Noray and Noray, 2026)}, and informal interaction with managers accounts for a large share of the gender gap in promotion (\hyperlink{m:cullen:2023}{Cullen and Perez-Truglia, 2023)}.  Communication skills, verbal and nonverbal, have always mattered at work, but economic research has mostly studied hard skills, which are easier to measure.  Social skills have grown in value (\hyperlink{m:deming:2017}{Deming, 2017}; \hyperlink{m:green:2024}{Green, 2024)}, and as \hyperlink{m:roslansky:2026}{Roslansky and Raman (2026)} argue, soft skills like communication may matter more still as AI takes on routine and technical work.  If AI substitutes more readily for technical work than for interaction, the human edge shifts toward communication.  I conjecture that this raises the stakes of conforming: as communication gains value, out-group workers may face more pressure to adopt the in-group’s style, and behavior like mode-switching may become more common and more consequential.  That makes it worth measuring.

In a male-dominated work environment, I find robust evidence of mode-switching among women, especially junior women.  Why they do it, whether it is a choice, and what it costs or gains them are the next questions, and they can now be studied at scale.  Until recently, firms that wanted to understand how people interact had little beyond surveys and focus groups.  Speech is already treated as a measurable signal elsewhere: medical researchers use fine-grained features such as pitch and pauses to flag genetic risk for Alzheimer’s (\hyperlink{m:belluck:2026}{Belluck, 2026}; \hyperlink{m:tavakoli:2026}{Tavakoli et al., 2026)}.  Workplace data remain confidential, but organizations need far fewer outside experts and smaller budgets to study themselves, though new measures still need checking in each setting: AI tools make it cheap to collect and analyze calls, meetings and other unstructured records of work, and to measure subtle behavior directly.\footnote{Building the dataset for this paper took years of writing code to link phone directories, call-management software and pitch tracking, and then of cleaning and analyzing the recordings.  Today’s AI tools can streamline much of that work and cut its cost.}  Used with care, such analysis can show how teams interact and how identity shapes those interactions, and help match workers to tasks and teams in ways that raise both productivity and well-being.

\begingroup\small\raggedright
\section*{References}
\addcontentsline{toc}{section}{References}
\bibentry{m:aghion:2025}{Aghion, Philippe. “We should enhance manual jobs and soft skills.” Interview, \emph{Nobel Prize Outreach}, 2025.}
\bibentry{m:akerlof:1980}{Akerlof, George A. “A theory of social custom, of which unemployment may be one consequence.” \emph{Quarterly Journal of Economics} 94(4), (1980): 749–775.}
\bibentry{m:akerlof:2000}{Akerlof, George A., and Rachel E. Kranton. “Economics and identity.” \emph{The Quarterly Journal of Economics} 115, no. 3 (2000): 715–753.}
\bibentry{m:apple:1979}{Apple, William, Lynn A. Streeter, and Robert M. Krauss. “Effects of pitch and speech rate on personal attributions.” \emph{Journal of Personality and Social Psychology} 37, no. 5 (1979): 715–727.}
\bibentry{m:argyle:1972}{Argyle, Michael. “Non-verbal communication in human social interaction.” In \emph{Non-verbal communication}, edited by Robert A. Hinde, 243–270. London: Cambridge University Press, 1972.}
\bibentry{m:auer:1998}{Auer, Peter, ed. \emph{Code-switching in conversation: Language, interaction and identity}. London: Routledge, 1998.}
\bibentry{m:austen-smith:2005}{Austen-Smith, David, and Roland G. Fryer Jr. “An economic analysis of ‘acting white’.” \emph{Quarterly Journal of Economics} 120, no. 2 (2005): 551-583.}
\bibentry{m:baik:2025}{Baik, Bok, Alex G. Kim, David S. Kim, and Sangwon Yoon. “Vocal delivery quality in earnings conference calls.” \emph{Journal of Accounting and Economics} 80(1), (2025): 101763.}
\bibentry{m:banse:1996}{Banse, Rainer, and Klaus R. Scherer. “Acoustic profiles in vocal emotion expression.” \emph{Journal of Personality and Social Psychology} 70, no. 3 (1996): 614–636.}
\bibentry{m:baus:2019}{Baus, Cristina, Phil McAleer, Katherine Marcoux, Pascal Belin, and Albert Costa. “Forming social impressions from voices in native and foreign languages.” \emph{Scientific Reports} 9, no. 1 (2019): 1–14.}
\bibentry{m:belluck:2026}{Belluck, Pam. “Subtle changes in speech may help predict dementia risk.” \emph{New York Times}, November 11, 2026.}
\bibentry{m:benjamin:1928}{Benjamin, Daniel J., James J. Choi, and A. Joshua Strickland. “Social identity and preferences.” \emph{American Economic Review} 100(4), (2010): 1913–1928.}
\bibentry{m:biddle:1998}{Biddle, Jeff E., and Daniel S. Hamermesh. “Beauty, productivity, and discrimination: Lawyers’ looks and lucre.” \emph{Journal of Labor Economics} 16(1), (1998): 172–201.}
\bibentry{m:biskupic:2014}{Biskupic, Joan, Janet Roberts, and John Shiffman. “Echo chamber: A small group of lawyers and its outsized influence at the US Supreme Court.” \emph{Reuters }(2014).\emph{ https://www.reuters.com/investigates/special-report/scotus}.}
\bibentry{m:bloch:2025}{Bloch, Francis, and Rachel Kranton. “True colors: Authenticity in social and economic interactions.” Working paper, Duke University, December 2025.}
\bibentry{m:blomgren:1998}{Blomgren, Michael, Yang Chen, Manwa L. Ng, and Harvey R. Gilbert. “Acoustic, aerodynamic, physiologic, and perceptual properties of modal and vocal fry registers.” \emph{Journal of the Acoustical Society of America} 103(5), (1998): 2649–2658.}
\bibentry{m:burgoon:1996}{Burgoon, Judee K., David B. Buller, and William G. Woodall. \emph{Nonverbal Communication: The Unspoken Dialogue}. 2\textsuperscript{nd} ed. New York: McGraw-Hill, 1996.}
\bibentry{m:bursztyn:2017}{Bursztyn, Leonardo, Thomas Fujiwara, and Amanda Pallais. “‘Acting Wife’: Marriage Market Incentives and Labor Market Investments.” \emph{American Economic Review} 107, no. 11 (2017): 3288-3319.}
\bibentry{m:chen:2016}{Chen, Daniel, Yosh Halberstam, and Alan C.L. Yu. “Perceived masculinity predicts US Supreme Court outcomes.” \emph{PLoS One} 11, no. 10 (2016): e0164324.}
\bibentry{m:chozick:2023}{Chozick, Amy. “Liz Holmes wants you to forget about Elizabeth.” \emph{New York Times}, May 7, 2023.}
\bibentry{m:creel:2011}{Creel, Sarah C., and Micah R. Bregman. “How talker identity relates to language processing.” \emph{Language and Linguistics Compass} 5, no. 5 (2011): 190–204.}
\bibentry{m:cullen:2023}{Cullen, Zoë B., and Ricardo Perez-Truglia. “The old boys’ club: Schmoozing and the gender gap.” \emph{American Economic Review} 113(7), (2023): 1703–1740.}
\bibentry{m:das:2011}{Das, Jayoti, and Stephen B. DeLoach. “Mirror, mirror on the wall: The effect of time spent grooming on earnings.” \emph{Journal of Socio-Economics 40(1)}, (2011): 26–34.}
\bibentry{m:deb:1997}{Deb, Partha, and Pravin K. Trivedi. “Demand for medical care by the elderly: A finite mixture approach.” \emph{Journal of Applied Econometrics} 12, no. 3 (1997): 313–336.}
\bibentry{m:deb:2012}{Deb, Partha. “fmm: Stata Module to Estimate Finite Mixture Models.” Boston College Department of Economics, Statistical Software Components s456895 (2012).}
\bibentry{m:deming:2017}{Deming, David J. “The growing importance of social skills in the labor market.” \emph{Quarterly Journal of Economics} 132(4), (2017): 1593–1640.}
\bibentry{m:ekman:1976}{Ekman, Paul, Wallach V. Friesen, and Klaus R. Scherer. “Body movement and voice pitch in deceptive interaction.” \emph{Semiotica} 16, no. 1 (1976): 23–27.}
\bibentry{m:ewertz:2026}{Ewertz, Jonas, Charlotte Knickrehm, Martin Nienhaus, and Doron Reichmann. “Listen closely: Measuring vocal tone in corporate disclosures.” \emph{Journal of Accounting Research} 64(1), (2026): 229–277.}
\bibentry{m:fisher:2026}{Fisher, Rhys. “Krisp launches customer accent conversion for global contact centers.” \emph{CX Today}, March 11, 2026.}
\bibentry{m:formisano:2008}{Formisano, Elia, Federico De Martino, Milene Bonte, and Rainer Goebel. “‘Who’ is saying ‘what’? Brain-based decoding of human voice and speech.” \emph{Science} 322, no. 5903 (2008): 970–973.}
\bibentry{m:fryer:2010}{Fryer Jr, Roland G., and Paul Torelli. “An empirical analysis of ‘acting white’.” \emph{Journal of Public Economics} 94, no. 5-6 (2010): 380-396.}
\bibentry{m:gardner-chloros:2009}{Gardner-Chloros, Penelope. \emph{Code-switching}. London: Cambridge University Press, 2009.}
\bibentry{m:giles:1997}{Giles, Howard, and Peter Powesland. “Accommodation theory.” In \emph{Sociolinguistics: A reader}, edited by Nikolas Coupland and Adam Jaworski, 232–239. Palgrave, London, 1997.}
\bibentry{m:green:2024}{Green, Andrew. “Artificial intelligence and the changing demand for skills in Canada: The increasing importance of social skills.” OECD Artificial Intelligence Papers No. 17. Paris: OECD Publishing, 2024.}
\bibentry{m:grogger:2011}{Grogger, Jeffrey. “Speech patterns and racial wage inequality.” \emph{Journal of Human Resources} 46, no. 1 (2011): 1–25.}
\bibentry{m:grogger:2019}{Grogger, Jeffrey. “Speech and wages.” \emph{Journal of Human Resources} 54(4), (2019): 926–952.}
\bibentry{m:heller:1988}{Heller, Monica, ed. \emph{Codeswitching: Anthropological and sociolinguistic perspectives}. Vol. 48. Berlin: Walter de Gruyter, 1988.}
\bibentry{m:heller:1992}{Heller, Monica. “The politics of codeswitching and language choice.” \emph{Journal of Multilingual \& Multicultural Development} 13, no. 1-2 (1992): 123–142.}
\bibentry{m:imhof:2010}{Imhof, Margarete. “Listening to voices and judging people.” \emph{The International Journal of Listening} 24, no. 1 (2010): 19–33.}
\bibentry{m:jeffries:2015}{Jeffries, Michael P., Travis L. Gosa, and Erik Nielson. “The king’s english: Obama, Jay Z, and the science of code switching.” In \emph{The Hip Hop \& Obama Reader}, edited by Travis L. Gosa and Erik Nielson, 243–261. New York: Oxford University Press, 2015.}
\bibentry{m:klofstad:2012}{Klofstad, Casey A., Rindy C. Anderson, and Susan Peters. “Sounds like a winner: Voice pitch influences perception of leadership capacity in both men and women.” \emph{Proceedings of the Royal Society B: Biological Sciences} 279, no. 1738 (2012): 2698–2704.}
\bibentry{m:lang:1986}{Lang, Kevin. “A language theory of discrimination.” \emph{Quarterly Journal of Economics} 101(2), (1986): 363–382.}
\bibentry{m:lee:2012}{Lee, Soohyung, and Keunkwan Ryu. “Plastic surgery: Investment in human capital or consumption?” \emph{Journal of Human Capital }6(3), (2012): 224–250.}
\bibentry{m:leongomez:2017}{Leongómez, Juan David, Viktoria R. Mileva, Anthony C. Little, and S. Craig Roberts. “Perceived differences in social status between speaker and listener affect the speaker’s vocal characteristics.” \emph{PLoS One} 12, no. 6 (2017): e0179407.}
\bibentry{m:mathias:2014}{Mathias, Samuel R., and Katharina von Kriegstein. “How do we recognise who is speaking?” \emph{Frontiers in Bioscience }6 (2014): 92–109.}
\bibentry{m:mayew:2013}{Mayew, William J., Christopher A. Parsons, and Mohan Venkatachalam. “Voice pitch and the labor market success of male chief executive officers.” \emph{Evolution and Human Behavior} 34, no. 4 (2013): 243–248.}
\bibentry{m:mccluney:2019}{McCluney, Courtney L., Kathrina Robotham, Serenity Lee, Richard Smith, and Myles Durkee. “The costs of code-switching.” \emph{Harvard Business Review} (2019).}
\bibentry{m:mcgettigan:2012}{McGettigan, Carolyn, and Sophie K. Scott. “Cortical asymmetries in speech perception: What's wrong, what's right and what's left?” \emph{Trends in Cognitive Sciences} 16, no. 5 (2012): 269–276.}
\bibentry{m:myers-scotton:1995}{Myers-Scotton, Carol. \emph{Social motivations for codeswitching: Evidence from Africa}. New York: Oxford University Press, 1995.}
\bibentry{m:noray:2026}{Noray, Kadeem, and Savannah Noray. “Workplace communication as systemic disadvantage.” Harvard Business School Working Paper 26-059, 2026.}
\bibentry{m:o'hair:1987}{O'Hair, Dan, and Michael J. Cody. “Machiavellian beliefs and social influence.” \emph{Western Journal of Communication} 51, no. 3 (1987): 279–303.}
\bibentry{m:pesendorfer:1995}{Pesendorfer, Wolfgang. “Design innovation and fashion cycles.” \emph{American Economic Review} 85(4), (1995): 771–792.}
\bibentry{m:peters:2022}{Peters, Alex. “Unspoken phenomenon: why women are deepening their voices in the workplace.” \emph{Dazed Digital}, March 10, 2022.}
\bibentry{m:pisanski:2016}{Pisanski, Katarzyna, Emanuel C. Mora, Annette Pisanski, David Reby, Piotr Sorokowski, Tomasz Frackowiak, and David R. Feinberg. “Volitional exaggeration of body size through fundamental and formant frequency modulation in humans.” \emph{Scientific Reports} 6, no. 1 (2016): 1–8.}
\bibentry{m:rask:2026}{Rask, Mathias, and Frederik Hjorth. “Partisan conflict in nonverbal communication.” \emph{Political Science Research and Methods} 14(3), (2026): 771–788.}
\bibentry{m:rittmann:2024}{Rittmann, Oliver. “Legislators’ emotional engagement with women’s issues: Gendered patterns of vocal pitch in the German Bundestag.” \emph{British Journal of Political Science} 54(3), (2024): 937–945.}
\bibentry{m:roslansky:2026}{Roslansky, Ryan, and Aneesh Raman. \emph{Open to Work: How to Get Ahead in the Age of AI}. New York: Harper Business, 2026.}
\bibentry{m:royle:2024}{Royle, Orianna Rosa. “Bad News, Graduates: LinkedIn Says the Most In-Demand Skills of 2024 Can’t Be Learned in a Textbook.” \emph{Fortune}, February 8, 2024.  \url{https://fortune.com/2024/02/08/linkedin-most-in-demand-skills-of-2024/}}
\bibentry{m:scott:2019}{Scott, Sophie K. “From speech and talkers to the social world: The neural processing of human spoken language.” \emph{Science} 366, no. 6461 (2019): 58–62.}
\bibentry{m:silverman:1981}{Silverman, Bernard W. “Using kernel density estimates to investigate multimodality.” \emph{Journal of the Royal Statistical Society: Series B (Methodological)} 43, no. 1 (1981): 97–99.}
\bibentry{m:smith:2005}{Smith, David RR, and Roy D. Patterson. “The interaction of glottal-pulse rate and vocal-tract length in judgements of speaker size, sex, and age.” \emph{The Journal of the Acoustical Society of America} 118, no. 5 (2005): 3177–3186.}
\bibentry{m:starecheski:2014}{Starecheski, Laura. “Can changing how you sound help you find your voice?” \emph{All Things Considered}, NPR, October 14, 2014.}
\bibentry{m:tavakoli:2026}{Tavakoli, Maryam, Mehrdad Dadgostar, Jordan R. Green, David H. Salat, Steven E. Arnold, Kathryn P. Connaghan, Brian Richburg, Nelson V. Barnett, Mariam Tkeshelashvili, and Marziye Eshghi. “Remote identification of APOE-\ensuremath{\varepsilon}4 carrier status in cognitively normal adults via speech acoustics: Cross-sectional observational study.” \emph{JMIR Formative Research} 10 (2026): e89830.}
\bibentry{m:tigue:2012}{Tigue, Cara C., Diana J. Borak, Jillian J.M. O'Connor, Charles Schandl, and David R. Feinberg. “Voice pitch influences voting behavior.” \emph{Evolution and Human Behavior} 33, no. 3 (2012): 210–216.}
\bibentry{m:weston:2015}{Weston, Philip S.J., Michael D. Hunter, Dilraj S. Sokhi, Iain D. Wilkinson, and Peter W.R. Woodruff. “Discrimination of voice gender in the human auditory cortex.” \emph{NeuroImage} 105 (2015): 208–214.}
\bibentry{m:wiggers:2025}{Wiggers, Kyle. “Sanas taps AI to change call center workers’ accents in real time.” \emph{TechCrunch}, February 19, 2025.}
\bibentry{m:wolk:2012}{Wolk, Lesley, Nassima B. Abdelli-Beruh, and Dianne Slavin. “Habitual use of vocal fry in young adult female speakers.” \emph{Journal of Voice} 26(3), (2012): e111–e116.}
\endgroup

\FloatBarrier\clearpage
\let\addcontentsline\oldaddcontentsline
\appendix
\setcounter{figure}{0}\setcounter{table}{0}
\renewcommand{\thefigure}{S\arabic{figure}}
\renewcommand{\thetable}{S\arabic{table}}
\section*{A\quad Data Collection Process for Worker Samples}
\addcontentsline{toc}{section}{A\quad Data Collection Process for Worker Samples}
\subsection*{A.1\quad Main Dataset: Lawyers from Vault 100 Law Firms}
\addcontentsline{toc}{subsection}{A.1\quad Main Dataset: Lawyers from Vault 100 Law Firms}
The Vault 100 is an annual ranking of the most prestigious law firms in the U.S.  I consider law firms that were listed in the Vault 100 rankings at least once between 2016 and 2018.  Based on information from a pilot sample, I dropped firms that had a live receptionist 24/7 and firms where less than 10 percent of voicemail greetings were self-recorded by lawyers. This left me with 84 law firms. Table S1 provides a list of these law firms.

\begin{table}[!b]
\setcounter{table}{0}\caption{\textbf{List of law firms.}}
\addcontentsline{toc}{section}{Table S1.\ List of law firms}
\centering\footnotesize
\begin{tabular}{p{0.47\textwidth}p{0.47\textwidth}}
\toprule
Akin Gump Strauss Hauer \& Feld LLP & Keker, Van Nest \& Peters LLP \\
Allen \& Overy LLP & Kilpatrick Townsend \& Stockton LLP \\
Alston \& Bird LLP & King \& Spalding LLP \\
Arent Fox LLP & Kirkland \& Ellis \\
Arnold \& Porter Kaye Scholer LLP & Kramer Levin Naftalis \& Frankel LLP \\
BakerHostetler & Latham \& Watkins LLP \\
Baker McKenzie & Locke Lord LLP \\
Ballard Spahr LLP & Manatt, Phelps \& Phillips, LLP \\
Blank Rome LLP & Mayer Brown LLP \\
Boies Schiller Flexner LLP & McDermott Will \& Emery \\
Bracewell LLP & Milbank LLP \\
Bryan Cave Leighton Paisner LLP & Morgan, Lewis \& Bockius LLP \\
Cadwalader, Wickersham \& Taft LLP & Morrison \& Foerster LLP \\
Cahill Gordon \& Reindel LLP & Nixon Peabody LLP \\
Cleary Gottlieb Steen \& Hamilton LLP & Norton Rose Fulbright LLP \\
Clifford Chance US LLP & O'Melveny \& Myers LLP \\
Covington \& Burling LLP & Patterson Belknap Webb \& Tyler LLP \\
Crowell \& Moring LLP & Paul Hastings LLP \\
DLA Piper & Paul, Weiss, Rifkind, Wharton \& Garrison LLP \\
Davis Polk \& Wardwell LLP & Pepper Hamilton LLP \\
Davis Wright Tremaine LLP & Perkins Coie LLP \\
Debevoise \& Plimpton LLP & Pillsbury Winthrop Shaw Pittman LLP \\
Dechert LLP & Proskauer Rose LLP \\
Dentons & Ropes \& Gray LLP \\
Dorsey \& Whitney LLP & Schulte Roth \& Zabel LLP \\
Faegre Drinker Biddle \& Reath LLP & Seyfarth Shaw LLP \\
Fenwick \& West LLP & Shearman \& Sterling \\
Finnegan, Henderson, Farabow, Garrett \& Dunner, LLP & Sheppard Mullin \\
Fish \& Richardson P.C. & Sidley Austin LLP \\
Foley \& Lardner LLP & Simpson Thacher \& Bartlett LLP \\
Fox Rothschild LLP & Skadden, Arps, Slate, Meagher \& Flom LLP and Affiliates \\
Gibson, Dunn \& Crutcher LLP & Squire Patton Boggs \\
Goodwin Procter LLP & Steptoe \& Johnson LLP \\
Haynes and Boone, LLP & Susman Godfrey LLP \\
Holland \& Knight LLP & Troutman Sanders LLP \\
Hunton \& Williams LLP & Venable LLP \\
Irell \& Manella LLP & Vinson \& Elkins LLP \\
Jenner \& Block LLP & Weil, Gotshal \& Manges LLP \\
Jones Day & White \& Case LLP \\
K\&L Gates LLP & Williams \& Connolly LLP \\
Kasowitz Benson Torres LLP & Wilson Sonsini Goodrich \& Rosati \\
Katten Muchin Rosenman LLP & Winston \& Strawn LLP \\
\bottomrule
\end{tabular}
\end{table}
From this list of 84 top private law firms, I used web scraping to collect the directory of lawyers’ names and phone numbers.  Starting with pilot calls in May 2017, and mostly in late December 2017 and early January 2018, I collected 57,064 distinct phone numbers and used Voicent, an automated phone-calling software, to call each number during non-working hours (typically 2-5 AM EST), and to record each call that was successfully connected.  I recorded the first 10 seconds of each successful call and extracted the first 3 seconds of each recording to minimize the likelihood of capturing silence or machine-generated audio, such as generic instructions for leaving a message.

To detect poor quality clips, I decomposed each 3-second clip into 225 subintervals. Specifically, each clip is represented as a time interval [0, 3] in seconds, and each subinterval in that clip is defined as $\left[\frac{3k}{225},\ \frac{3(k+1)}{225}\right]$ for $k\in\{0,\ldots,224\}$.  I used Praat’s “To Intensity” function on the upper bound of each subinterval.  This function, which estimates the amplitude at a given point, returns the value -300 dB if the clip is silent.  For each clip, if more than 30\% of the 225 sample points had an intensity of -300 dB, I eliminated the clip from my sample.  A substantial number of clips were of poor quality, for example, due to unnatural acceleration or fragmentation of sounds in the clip.  These issues often resulted in a high proportion of silence in the clip.

After eliminating unsuccessful recordings and poor quality clips, I extracted 39,962 lawyers’ voicemail recordings from the 57,064 phone numbers.  These comprise the main dataset of lawyers.

\subsection*{A.2\quad Verified Female Lawyers from the Main Dataset}
\addcontentsline{toc}{subsection}{A.2\quad Verified Female Lawyers from the Main Dataset}
To determine which clips from the main dataset were self-recorded by a female lawyer, I listened to all clips from lawyers who were classified as female by ALM.  If a clip was entirely recorded in first person by a human speaker, I classified the clip as self-recorded.  This is in contrast to (1) assistant-recorded clips, which are in third-person, (2) ambiguous clips, which are human-recorded but do not contain first-person or third-person pronouns, (3) machine-recorded clips, which are clearly distinct from human voices, and (4) combinations of human-recorded and machine-recorded clips.  I further eliminated poor-quality clips, for instance, clips that contained static, live answers, dialing noises, or unnatural acceleration of sounds.  Through this process, I identified 6,618 self-recorded clips; however, 210 of them sounded male, and further information from their webpages, such as profile pictures and gender pronouns, confirmed this for 209 of them.  I was unable to find gender information on one lawyer and omitted the clip from analysis.

Given these verification procedures, I decided to use the sample of 6,408 clips. The finite mixture models failed to converge on a solution for 9 of these clips, leaving me with a final sample of 6,399 clips that were verified as self-recorded by a female lawyer.

\subsection*{A.3\quad Auxiliary Dataset: Law Firm Assistants}
\addcontentsline{toc}{subsection}{A.3\quad Auxiliary Dataset: Law Firm Assistants}
To find recordings of executive assistants of female lawyers, I listened to all clips from lawyers who were classified as female by ALM.  To maximize the chances of finding recordings of female assistants of male lawyers, I listened to all clips which fulfilled all the following criteria:

\begin{enumerate}[leftmargin=2em,itemsep=2pt,topsep=2pt]
\item The lawyers associated with these clips were classified as male by ALM.
\item The clips had a mean frequency above 150 Hz, well above the unitary male frequency mode of 100 Hz.
\item The clips had a probability of being self-recorded of at least 0.25, as determined by my machine learning classification (see Section C for details on the machine learning classification process).
\end{enumerate}
I classified a clip as assistant-recorded if the clip contained third-person pronouns and was recorded by a human.  I eliminated clips that were recorded by non-executive assistants (i.e., the assistants who spoke generally on behalf of the firm rather than for a specific lawyer), clips that were fully or partially machine-recorded, and poor-quality clips.  Through this process, I found 237 clips that were fully recorded by female executive assistants on behalf of female lawyers, and 412 clips that were fully recorded by female executive assistants on behalf of male lawyers.

\subsection*{A.4\quad Auxiliary Dataset: Lawyers Who Switched Firms}
\addcontentsline{toc}{subsection}{A.4\quad Auxiliary Dataset: Lawyers Who Switched Firms}
I define “switchers” as lawyers who had switched firms since the initial collection of their voicemail greeting.  As noted in Section A.1, the period of initial collection was from May 2017 (pilot calls) to January 2018, with most calls in late December 2017 and early January 2018.  To find the switchers, about two years after the period of initial collection, I recruited MTurk workers to check the webpages of lawyers whose voicemails had a probability of being self-recorded of at least 0.5, as determined by my machine learning classification (see Section C for details on the machine learning classification process).  The MTurk workers were selected on a first-come-first-served basis from a pool of US-based MTurk workers who had a HIT approval rate of 99\% or more and who had over 10,000 approved HITs.

I determined whether a lawyer had switched firms by clicking on their original profile page URL.  If the URL linked to the lawyer’s profile page, I determined that the lawyer had not switched firms.  If the URL did not link to the lawyer’s profile page, for instance by redirecting to a general directory or an error page, I determined that the lawyer had switched firms.  See Figure S1 for the survey format.

\begin{figure}[!htbp]
\centering
\includegraphics[width=0.8\textwidth,keepaspectratio]{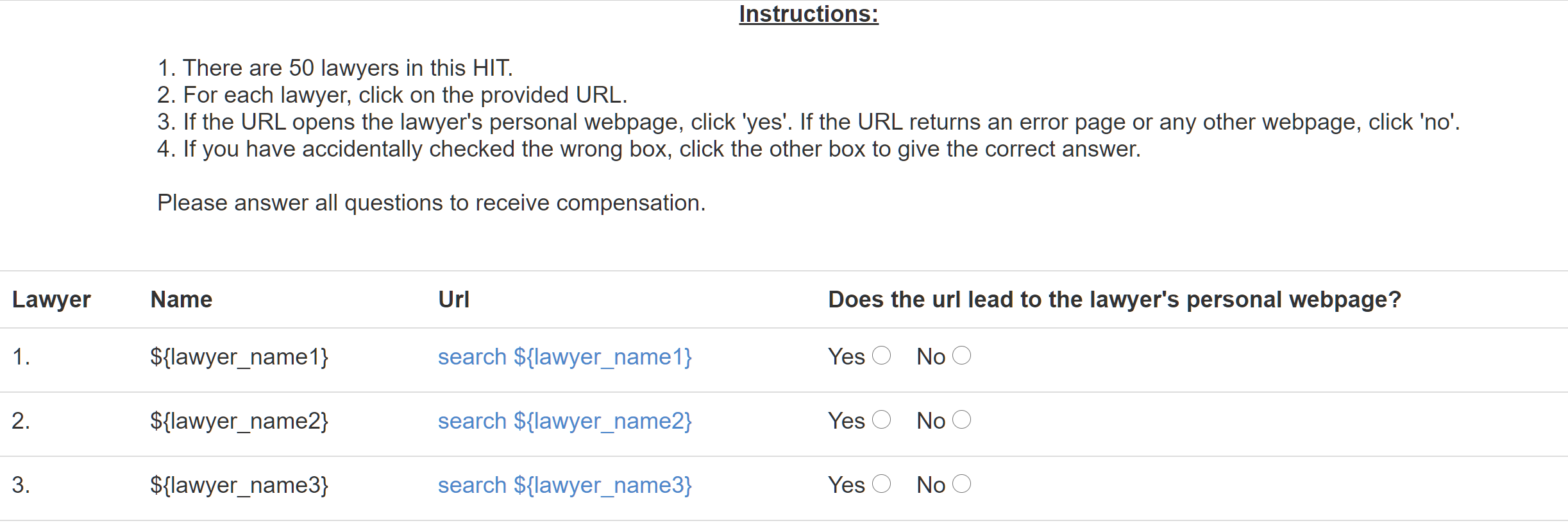}\par\medskip
\caption{\textbf{MTurk HIT for finding lawyers who switched firms.}}
\addcontentsline{toc}{section}{Figure S1.\ MTurk HIT for finding lawyers who switched firms}
\end{figure}
I then recruited MTurk workers to find the switchers’ new firms, profile page URLs, and personal office phone numbers.  I provided MTurk workers with the switchers’ names and old firms, and instructed respondents not to use sites other than Google, LinkedIn, and the lawyer’s new firm website when providing information to avoid third-party websites of unknown reliability.  See Figure S2 for details on the survey format and instructions.

\begin{figure}[!htbp]
\centering
\includegraphics[width=0.8\textwidth,keepaspectratio]{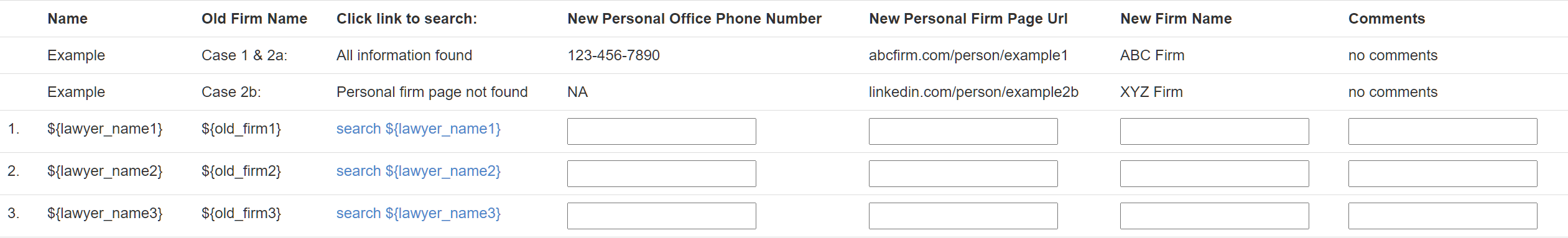}\par\medskip
\caption{\textbf{MTurk HIT for finding new office numbers.}}
\addcontentsline{toc}{section}{Figure S2.\ MTurk HIT for finding new office numbers}
\end{figure}
As in Section A.1, I used Voicent to collect voicemails from the new phone numbers.  For each lawyer, I checked if both the old and new recordings were self-recorded by the same lawyer following the procedure in Section A.2.  In total, I found 627 lawyers with self-recorded voicemails at both their old and new firms.  Of these 627 lawyers, 198 lawyers were female, as further verified using the procedure described above.

\subsection*{A.5\quad Auxiliary Dataset: Promoted Lawyers}
\addcontentsline{toc}{subsection}{A.5\quad Auxiliary Dataset: Promoted Lawyers}
About two years after the period of initial data collection, I recruited MTurk respondents to check the job title of a subsample of lawyers from the lawyers’ webpages.  The workers were selected on a first-come-first-served basis from a pool of US-based MTurk workers who had a HIT approval rate of 99\% or more and who had over 10,000 approved HITs.  I selected lawyers who fulfilled all the following criteria:

\begin{enumerate}[leftmargin=2em,itemsep=2pt,topsep=2pt]
\item Confirmed to have stayed at their original firm.
\item Associates as of May 2017 – January 2018.
\item Had voicemails with a probability of being self-recorded of at least 0.5 (see Section C for details on the machine learning classification process).
\end{enumerate}
I provided MTurk workers with the lawyers’ website URLs, and instructed them to classify the lawyers’ job title based on their personal webpage profiles.  See Figure S3 for the survey format.  This process elicited promotions data for 1,925 female lawyers whose clips were verified as self-recorded by a female lawyer using the procedure described earlier, and who were Associates as of May 2017 – January 2018.  Of these 1,925 lawyers, 196 were promoted to Partner and 137 were promoted to Counsel/Other within the same firm as of January 2020.

\begin{figure}[!htbp]
\centering
\includegraphics[width=0.8\textwidth,keepaspectratio]{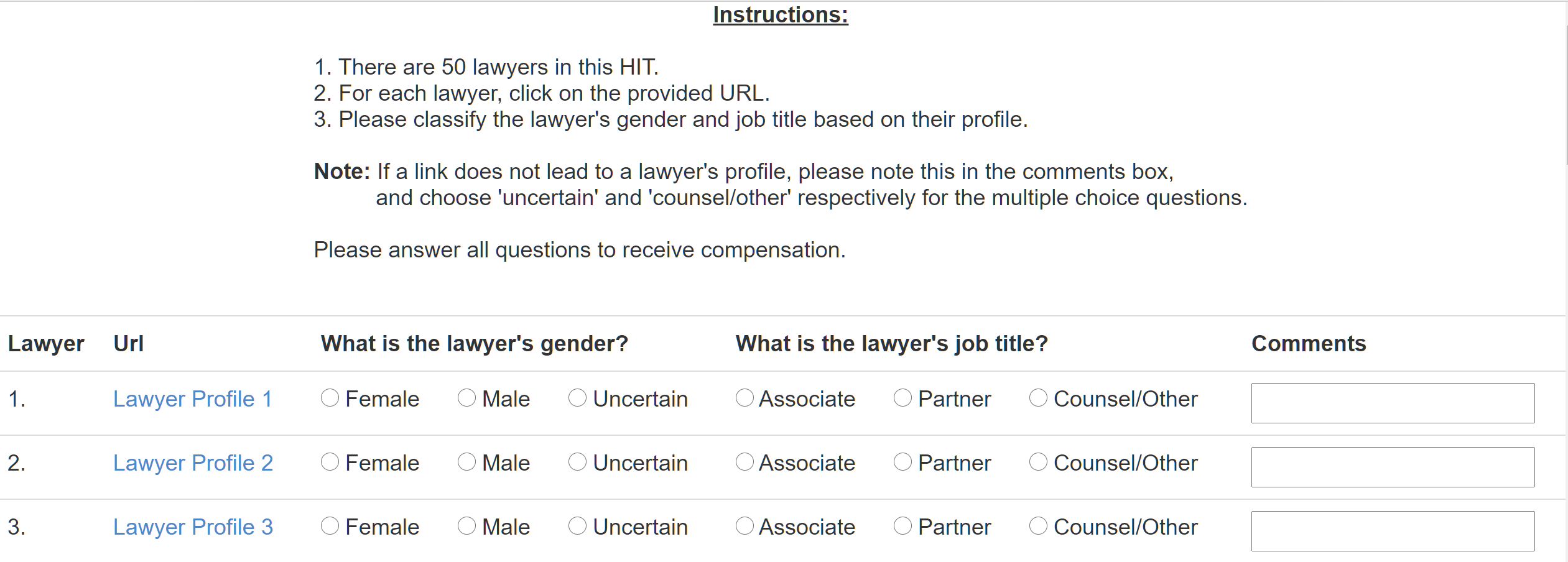}\par\medskip
\caption{\textbf{MTurk HIT for finding promoted lawyers.}}
\addcontentsline{toc}{section}{Figure S3.\ MTurk HIT for finding promoted lawyers}
\end{figure}
\subsection*{A.6\quad Auxiliary Dataset: Supreme Court Lawyers}
\addcontentsline{toc}{subsection}{A.6\quad Auxiliary Dataset: Supreme Court Lawyers}
From \url{www.oyez.org}, I collected data from 129 oral arguments made by female advocates at the U.S. Supreme Court between 1985 and 2005.  From the recording of each argument, I took three voice samples and extracted the first 3 seconds of each sample.  The samples are from the opening sentence, closing sentence, and one sentence taken from the middle of the argument (approximately minute 15).

\subsection*{A.7\quad Auxiliary Dataset: RE/MAX Real Estate Agents}
\addcontentsline{toc}{subsection}{A.7\quad Auxiliary Dataset: RE/MAX Real Estate Agents}
I collected the name, franchise, directory URL, and office number of 1,694 RE/MAX residential real estate agents through web scraping.  These agents constituted all agents in Chicago, Dallas, Houston, and Phoenix in the fields of first-time buyers, luxury properties, condominiums, residential acreages, and rentals that were listed on \url{www.remax.com}.  I also collected the name, franchise, directory URL, and office number of 2,013 RE/MAX commercial real estate agents listed on \url{http://www.remaxcommercial.com/Roster/Agents} through web scraping.

I used Voicent to collect voicemails from these phone numbers, and manually classified these clips as self-recorded by the agent by listening to them.  I successfully collected 539 self-recorded voicemails from the residential real estate agents, and 527 self-recorded voicemails from the commercial real estate agents.

I then recruited MTurk respondents to check the gender of agents who had self-recorded voicemails.  They were selected on a first-come-first-served basis from a pool of US-based MTurk workers who had a HIT approval rate of 99\% or more and who had over 10,000 approved HITs.  I provided MTurk respondents with the agents’ names and directory URLs, and instructed them to classify the agents’ gender based on their profile pictures.  See Figure S4 for the survey format.  Of the 539 residential real estate agents, 337 were classified as female.  Of the 527 commercial real estate agents, 159 were classified as female.

\begin{figure}[!htbp]
\centering
\includegraphics[width=0.8\textwidth,keepaspectratio]{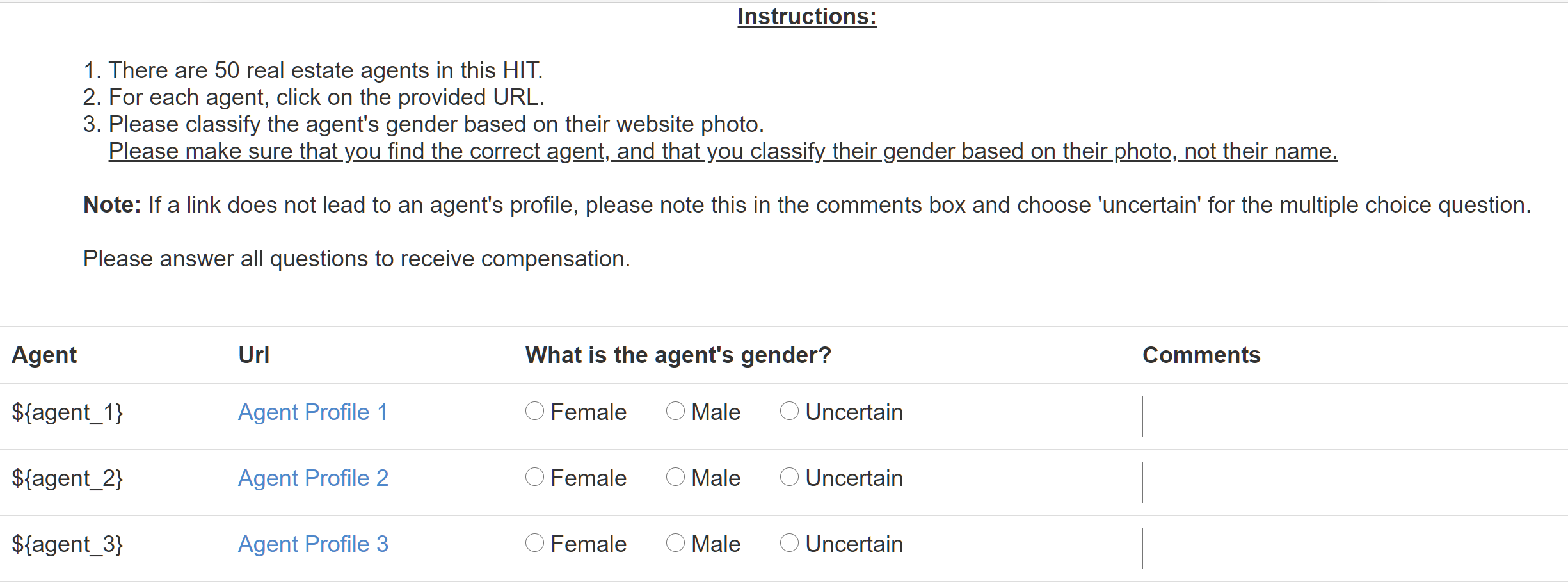}\par\medskip
\caption{\textbf{MTurk HIT for real estate agents.}}
\addcontentsline{toc}{section}{Figure S4.\ MTurk HIT for real estate agents}
\end{figure}
\section*{B\quad Estimating Frequencies from Audio Data}
\addcontentsline{toc}{section}{B\quad Estimating Frequencies from Audio Data}
I used Praat, an open-source program to extract frequency data from each clip (\hyperlink{a:boersma:1993}{Boersma, 1993)}.  Praat chooses the frequency candidate associated with the highest \emph{local }strength subject to various thresholds and the global path finder, a system that penalizes frequency variation across adjacent frames.  This way, background noise and nonhuman sounds are less likely to confound estimates.

Specifically, to extract frequency data from each clip, I used the following baseline parameters for the function “To Pitch (ac)”:

\begin{flushleft}
\emph{Pitch Floor}: 50 Hz;\\
\emph{Pitch Ceiling}: 400 Hz;\\
\emph{Time Step}: 5 milliseconds;\\
\emph{Window}: Hanning;\\
\emph{Silence Threshold}: 0.03;\\
\emph{Voicing Threshold}: 0.45;\\
\emph{Octave Cost}: 0.01;\\
\emph{Octave-Jump Cost}: 0.35;\\
\emph{Voiced/Unvoiced Cost}: 0.14.\\
\end{flushleft}
\vspace{-0.5\baselineskip}
These parameters are defined by Praat as follows (\hyperlink{a:boersma:1993}{Boersma, 1993}; \hyperlink{a:boersma:2001}{Boersma, 2001)}:

\begin{itemize}[leftmargin=2em,itemsep=2pt,topsep=2pt]
\item \emph{Pitch Floor: }The minimum frequency that will be considered for estimation. A pitch floor of 50 Hz is well below the range of human voice frequencies produced by the natural voice register.  The pitch floor also determines the length of the analysis window, which is 3/\emph{Pitch Floor }seconds long. With a pitch floor of 50 Hz, the analysis window is 0.06 seconds long.
\item \emph{Pitch Ceiling}: The maximum frequency that will be considered for estimation.  A pitch ceiling of 400 Hz is well above the range of human voice frequencies produced by the natural voice register.
\item \emph{Time Step}: The interval between frequency estimates.  The points in the clip where the first and the last frequency estimates are taken depend on the length of the analysis window, which in turn depends on the pitch floor.  For a clip represented as a time interval [0, 3] in seconds, a pitch floor of 50 Hz and time step of 5 milliseconds mean that Praat produces one frequency estimate per 5 milliseconds in the subinterval [0.03, 2.97], for a total of 589 frequency estimates including the endpoints of the subinterval.
\end{itemize}
I used the default Praat settings for the following:

\begin{itemize}[leftmargin=2em,itemsep=2pt,topsep=2pt]
\item \emph{Window}: I use the default Hanning window.
\item \emph{Silence Threshold}: For each frame, if the local absolute amplitude peak is less than approximately Silence Threshold times the global absolute amplitude peak, the frame will be classified as “voiceless” (the frequency estimate will be a missing value).  I use the default 0.03 as the silence threshold.
\item \emph{Voicing Threshold}: For each frame, if the strengths of all frequency candidates in the frame are below Voicing Threshold, the frame will be classified as “voiceless” (the frequency estimate will be a missing value).  I use the default 0.45 as the voicing threshold.
\item \emph{Octave Cost}: This parameter determines how much higher-frequency candidates are favored relative to lower-frequency candidates.  It is necessary to force Praat to choose a frequency candidate in the case of a perfectly periodic signal, where all autocorrelation peaks have equal values.  I use the default 0.01 per octave as the octave cost.
\item \emph{Octave-Jump Cost}: This parameter determines the extent to which rapid pitch changes between adjacent frames are disfavored.  In conjunction with Voiced/Unvoiced Cost, this is a global path finder parameter that affects estimates across rather than only within frames.  I use the default 0.35 as the octave-jump cost.
\item \emph{Voiced/Unvoiced Cost}: This parameter determines the extent to which rapid transitions between voiced and voiceless frames are disfavored.  In conjunction with Octave-Jump Cost, this is a global path finder parameter that affects estimates across rather than only within frames.  I use the default 0.14 as the voiced/unvoiced cost.
\end{itemize}
With these parameters, each clip comprises 589 frames. For each frame, the best frequency candidates were determined using the function “Get value in frame”.  Through this process, I obtained 589 frequency estimates for each clip, though many of these estimates are voiceless (i.e. missing values), and the number of such missing values differs across clips.  See Table S2 for robustness checks on the values of the parameters used.  Figure S5 shows these estimates over time for two greetings with the same average pitch.  Figure S6 repeats the estimation on a pilot sample with the pitch floor lowered to 25 Hz, to check whether the low band reflects vocal fry.

\begin{figure}[!htbp]
\centering
\input{figures/tikz/figS5.tex}\par\medskip
\caption{\textbf{Same average pitch, different patterns.}}
\addcontentsline{toc}{section}{Figure S5.\ Same average pitch, different patterns}
{\small\raggedright Notes: Frequency estimates every 5 milliseconds for two voicemail greetings with similar averages, drawn at random from the random sample of 1,000 clips of verified self-recorded greetings by female lawyers (Table 5), and shown as an illustration.  Estimates use the baseline parameters in Section B.  The dashed line marks each greeting’s average; both average 196 Hz.  Greeting A stays in one band around its average.  Greeting B moves between a band near 200 Hz and a band near 100 Hz.\par}
\end{figure}
\begin{figure}[!htbp]
\centering
\includegraphics[width=0.62\textwidth,keepaspectratio]{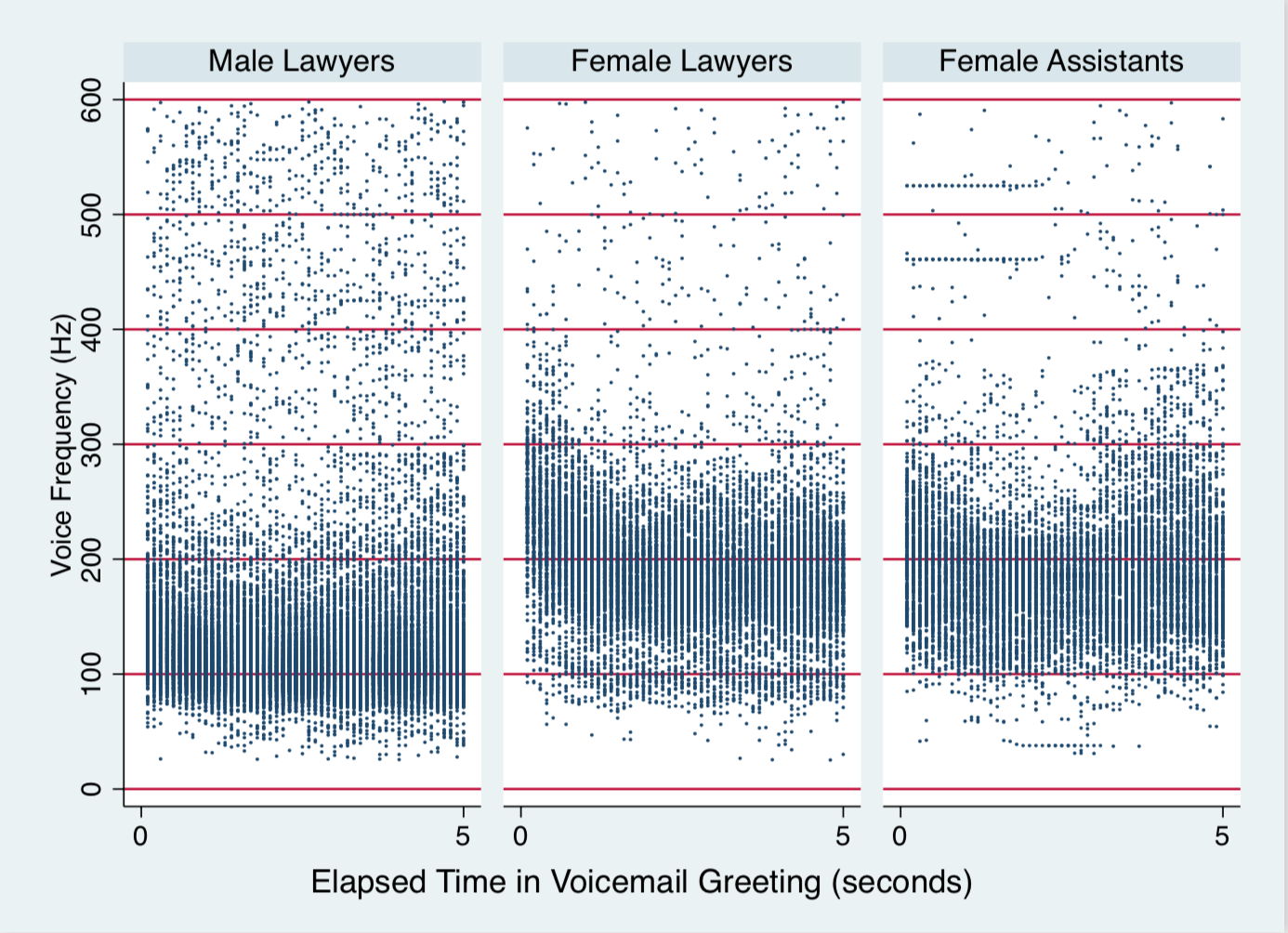}\par\medskip
\caption{\textbf{Vocal fry check: voice frequency over time with a 25 Hz floor.}}
\addcontentsline{toc}{section}{Figure S6.\ Vocal fry check: voice frequency over time with a 25 Hz floor}
{\small\raggedright Notes: Voice frequencies from a pilot sample of voicemail greetings recorded by male lawyers (n = 813), female lawyers (n = 364) and female assistants (n = 388).  The data are 50 frequency samples per greeting, taken at 0.1-second intervals over the first five seconds; each dot is a speaker’s mean frequency in an interval.  The pitch floor is lowered from the baseline 50 Hz to 25 Hz (ceiling 600 Hz), so that vocal fry, which averages about 50 Hz and typically comes at the end of a sentence (\hyperlink{a:blomgren:1998}{Blomgren et al., 1998}; \hyperlink{a:wolk:2012}{Wolk et al., 2012)}, would appear if present.  For female lawyers, the low band sits near 100 Hz, not 50 Hz, and appears throughout the greeting, not only at its end.\par}
\end{figure}
\begin{table}[!htbp]
\setcounter{table}{1}\caption{\textbf{Frequency estimation robustness checks.}}
\addcontentsline{toc}{section}{Table S2.\ Frequency estimation robustness checks}
\centering\footnotesize
\setlength{\tabcolsep}{1.8pt}
\begin{tabular}{lcc@{\hspace{0.5em}(}S[table-format=1.2]@{,\ }S[table-format=1.2]@{)\hspace{0.5em}(}S[table-format=-2.2]@{,\ }S[table-format=-2.2]@{)\hspace{0.8em}}c@{\hspace{0.5em}(}S[table-format=1.2]@{,\ }S[table-format=1.2]@{)\hspace{0.5em}(}S[table-format=3.2]@{,\ }S[table-format=3.2]@{)\hspace{0.8em}}r}
\toprule
Row & \multicolumn{1}{c}{\textbf{Frequency Estimates}} & \multicolumn{1}{c}{\textbf{Group}} & \multicolumn{2}{c}{\shortstack{\textbf{95\% C.I.}\\\textbf{(Share)}}} & \multicolumn{2}{c}{\shortstack{\textbf{95\% C.I.}\\\textbf{(Location)}}} & \multicolumn{1}{c}{\textbf{Group}} & \multicolumn{2}{c}{\shortstack{\textbf{95\% C.I.}\\\textbf{(Share)}}} & \multicolumn{2}{c}{\shortstack{\textbf{95\% C.I.}\\\textbf{(Location)}}} & \multicolumn{1}{c}{\textbf{Obs.}} \\
\midrule
1 & Residualized Baseline & Two-mode & 0.35 & 0.38 & -48.24 & -46.33 & One-mode & 0.62 & 0.65 & 25.94 & 28.04 & 4,682 \\
2 & No Pathfinder & Two-mode & 0.61 & 0.67 & 80.94 & 83.02 & One-mode & 0.33 & 0.39 & 158.86 & 164.57 & 999 \\
3 & Stronger Pathfinder & Two-mode & 0.31 & 0.38 & 83.36 & 87.65 & One-mode & 0.62 & 0.69 & 160.38 & 164.32 & 998 \\
4 & Double OctaveCost & Two-mode & 0.31 & 0.37 & 83.71 & 87.76 & One-mode & 0.63 & 0.69 & 160.62 & 164.60 & 997 \\
5 & Gaussian Window & Two-mode & 0.33 & 0.40 & 84.47 & 88.31 & One-mode & 0.60 & 0.67 & 160.95 & 164.89 & 998 \\
6 & 60 Hz Floor & Two-mode & 0.34 & 0.41 & 84.67 & 87.71 & One-mode & 0.59 & 0.66 & 157.86 & 162.42 & 997 \\
7 & 40 Hz Floor & Two-mode & 0.30 & 0.36 & 84.19 & 88.39 & One-mode & 0.64 & 0.70 & 161.03 & 164.88 & 988 \\
\bottomrule
\end{tabular}\par\medskip
{\small\raggedright \emph{Notes}: The first row shows results using the residuals from regressing the location of the low mode (estimates from baseline 5-comp. FMM) on years of experience, firm, title, and litigator fixed effects. All subsequent rows use the baseline FMM.  Rows 2-7 use the same random subset of 1,000 recordings used in Tables 5 and 6.  The second row switches off the pathfinder feature in Praat, which penalizes sharp changes in frequency. The location estimates are similar, but the distribution of groups is significantly different. The third row uses pathfinder parameters with increased values, which is the opposite of switching off the pathfinder. The fourth row uses double the \emph{OctaveCost }as the baseline specification, thereby favoring higher-frequency candidates. The fifth row uses a Gaussian window to smooth the data rather than the default Hanning window. The sixth row uses a higher pitch floor, which implies a narrower analysis window of 50 milliseconds, and the seventh row uses a lower pitch floor, which implies a wider analysis window of 75 milliseconds.\par}
\end{table}
\section*{C\quad Machine Learning Classification Process}
\addcontentsline{toc}{section}{C\quad Machine Learning Classification Process}
I define a self-recorded clip as a clip which contains only a lawyer’s voice, as opposed to an automated voice, an assistant’s voice, or a combination of voices.  Due to the large number of clips in the main dataset of 39,962 lawyers, I used machine learning to predict the probability that a clip is self-recorded for the main dataset.  I used text information, acoustic information, and demographic information as predictors.

I obtained text information for each clip by transcribing the clips with IBM Watson Speech Recognition API.  I decomposed the transcribed text into individual words, and selected the 50 most frequent words and the number of words per clip as predictors.  I further manually selected 12 frequently occurring phrase patterns as predictors.

I obtained acoustic information for each clip using Praat and selected eight acoustic variables as predictors.  I also obtained the demographic information of each lawyer from their websites.  This information included: job title, practice area, law school, undergraduate school, any graduate degrees, graduation year for each degree earned, academic honors earned, and gender.  Gender was assessed by scrutinizing lawyers’ first names, subjectively classifying photos, searching for gendered pronouns in the lawyers’ biographical descriptions, and cross-referencing the recorded greeting.  Generally, these gender indicators perfectly corroborated one another.

I set aside about 10\% of the sample (the “ML sample”) for training, testing, and validation.  I manually classified all clips in the ML sample as self-recorded or otherwise following the procedure above.  I randomly selected 80\% of the ML sample for training and validation (the “training and validation sample”) and the remaining 20\% for testing (“the testing sample”).  To address any possible overfitting issues, I used 5-fold cross validation to tune the model with the objective of minimizing logarithmic loss.  I applied this procedure to four machine learning models: random forest, support vector machine, \emph{k}-nearest neighbors, and XGBoost.  XGBoost significantly outperformed the other three models with a predictive accuracy of 93.52\%.  With a probability threshold of 0.95, the XGBoost model had a predictive accuracy of 99.12\%.  I thus used XGBoost as my final machine learning model.

The most important non-acoustic variable was the number of words spoken by the lawyer in the greeting (coming in at sixth place).  Gender was the most important, and indeed the only, demographic variable identified in the top-fifteen most predictive characteristics (coming in at eighth place).

\section*{D\quad Survey Design for Relative Perceptions}
\addcontentsline{toc}{section}{D\quad Survey Design for Relative Perceptions}
To check if bimodality is correlated with perceptions of lawyers’ characteristics, I surveyed 200 MTurk workers and asked them to listen to pairs drawn from the same set of 200 matched pairs (each rater heard a random 10).  After listening to each pair, workers were asked to rate the speakers on a relative scale on competitiveness, dominance, risk-taking attitude, seniority, and trustworthiness on a seven-point Likert scale.  The survey instructions and format are shown in Figure S7.

\begin{figure}[!htbp]
\centering
\includegraphics[width=0.85\textwidth,keepaspectratio]{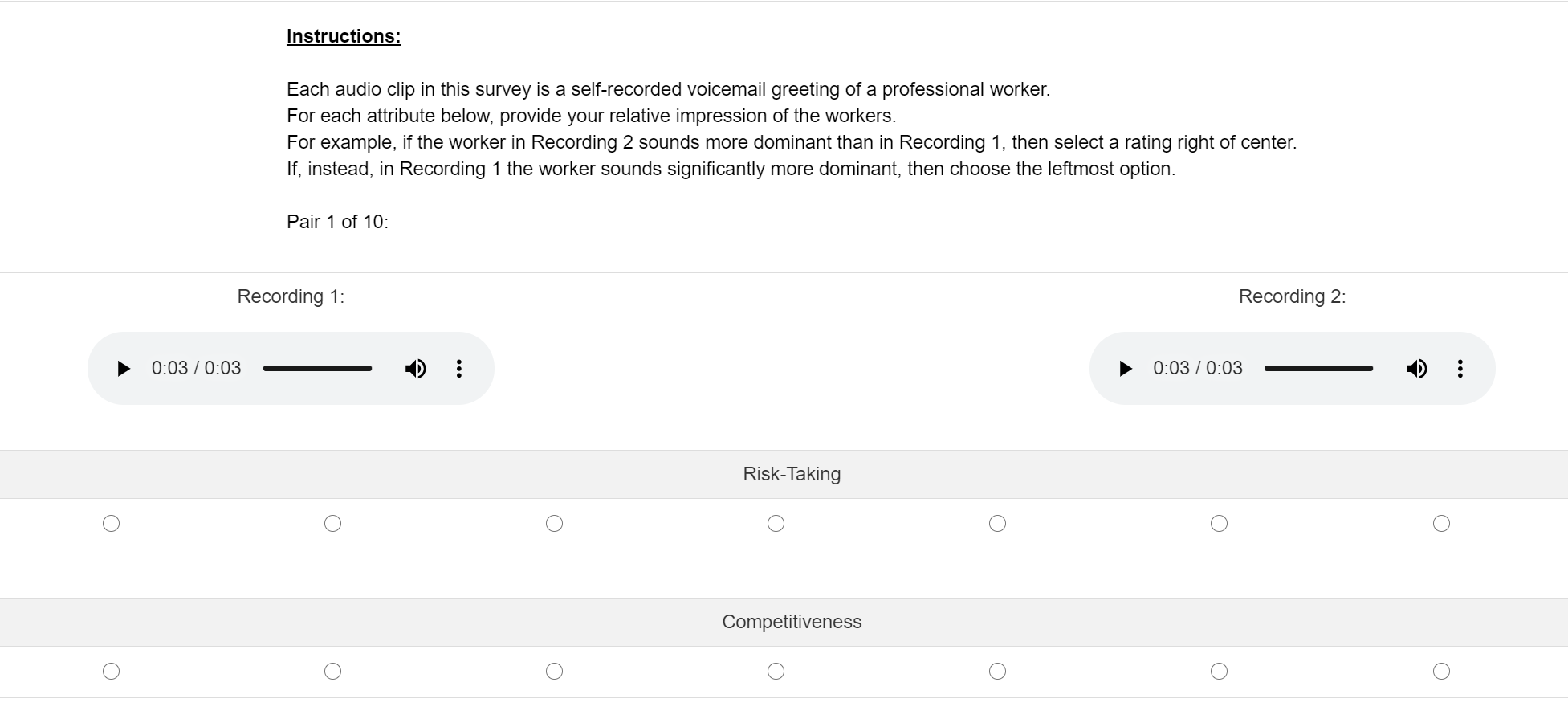}\par\medskip
\includegraphics[width=0.85\textwidth,keepaspectratio]{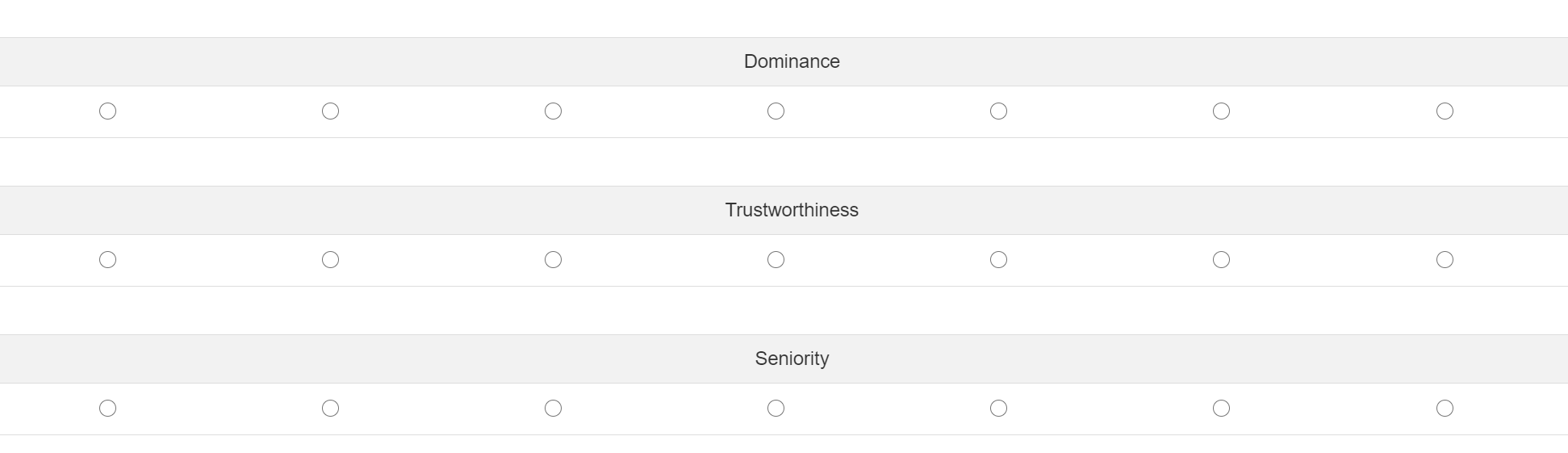}\par\medskip
\caption{\textbf{MTurk HIT for relative attribute ratings.}}
\addcontentsline{toc}{section}{Figure S7.\ MTurk HIT for relative attribute ratings}
\end{figure}
For each question, the position of the bimodal clip was randomized as either Recording 1 or Recording 2, and across questions for each HIT, the bimodal clip appeared 5 times as Recording 1 and 5 times as Recording 2.  The order of characteristics on the Likert scale was also randomized for each question.  These specifications, as well as any information about bimodality, were not made known to the workers.

Respondents were selected on a first-come-first-served basis from a pool of US-based MTurk workers who had a HIT approval rate of 99\% or more and who had over 10,000 approved HITs.  Only one HIT per respondent was considered; if the respondent completed more than one HIT, all additional HITs were rejected.  I created male-only and female-only versions of the survey to achieve balance in respondent sex.  In all, I had 100 male respondents and 100 female respondents across 200 HITs, with respondents self-reporting their sex.

\section*{E\quad Human Detection of Two-Mode Voices}
\addcontentsline{toc}{section}{E\quad Human Detection of Two-Mode Voices}
Can listeners consciously tell two-mode and one-mode voices apart?  The brain responds to brief and subtle differences in sound, but that does not mean people can hear them consciously.  To test this, I recruited 100 female and 100 male workers on Amazon’s Mechanical Turk (MTurk).  Recruitment was first-come, first-served and limited to U.S. residents who had completed at least 10,000 tasks on the platform with an approval rating of 99 percent or more.  Workers ranged in age from 18 to 74, with a median of 36.

I paired 250 two-mode clips with 250 one-mode clips, so that the two clips in each pair had nearly identical mean pitch (within 1 Hz).  Each worker was assigned 50 pairs and asked to identify the two-mode clip in each.  The selection of pairs, their order, and the order of the clips within each pair were randomized across workers.  To remove any influence of what was said, the clips were played in reverse, which keeps pitch and voice quality while removing the words.  Workers practiced on three pairs first, received immediate feedback after each answer along with their running success rate, and earned a bonus for classifying more than half of the pairs correctly.  Guessing, or giving the same answer throughout, yields a success rate of 0.5.

Listeners did only slightly better than chance, with a mean success rate of 0.525 (top panel of Figure S8).  Men and women performed alike, as did workers above and below the median age.  Workers who spent more than the median of 33 minutes on the task did about 1 percentage point better, a difference that is not statistically significant.  Performance varied widely across workers: average success rates by quartile were 0.62, 0.55, 0.50 and 0.43, nearly identical for men and women.

\begin{figure}[!htbp]
\centering
\input{figures/tikz/figS8.tex}\par\medskip
\caption{\textbf{Human detection of two-mode voices.}}
\addcontentsline{toc}{section}{Figure S8.\ Human detection of two-mode voices}
{\small\raggedright Notes: 100 female and 100 male U.S. participants recruited on MTurk each classified 50 pairs of clips, one two-mode and one one-mode, with mean pitch within 1 Hz, played in reverse to remove verbal content.  Top panel: mean success rate and 95 percent confidence interval by listener gender, age (below or above the median) and completion time (below or above the median).  A success rate above 0.5 means listeners did better than chance.  Bottom panel: cumulative share of correct answers by question for each quartile of listeners, ranked by performance in the first survey.  Questions 51 to 80 are the follow-up survey for the top (quartile 1) and bottom (quartile 4) quartiles.\par}
\end{figure}
To see whether listeners can learn to detect the difference, and whether early success holds up, I invited workers in the top and bottom quartiles to a shorter follow-up survey of 30 pairs in the same format.  Of these 100 workers, 84 took part (39 women and 45 men).  The bottom quartile improved and finished above 0.5, the top quartile partly reverted toward the mean, and all groups did better than chance (bottom panel of Figure S8).  Among women, the quartiles separated only about halfway through the first survey; among men, they separated within the first few questions.

In sum, the difference between two-mode and one-mode voices is hard to hear consciously, though some listeners can learn to detect it.  Yet in the relative ratings described in Section D, listeners rate the two groups differently.

\begin{table}[!htbp]
\setcounter{table}{2}\caption{\textbf{Verbal content comparison.}}
\addcontentsline{toc}{section}{Table S3.\ Verbal content comparison}
\centering\footnotesize
\setlength{\tabcolsep}{1.8pt}
\begin{tabular}{lcS[table-format=2.3]S[table-format=1.3]cS[table-format=2.3]S[table-format=1.3]}
\toprule
 & \multicolumn{1}{c}{\textbf{Group}} & \multicolumn{1}{c}{\textbf{Mean}} & \multicolumn{1}{c}{\shortstack{Standard\\Deviation}} & \multicolumn{1}{c}{\textbf{Group}} & \multicolumn{1}{c}{\textbf{Mean}} & \multicolumn{1}{c}{\shortstack{Standard\\Deviation}} \\
\midrule
Total words & Two-mode & 10.563 & 1.902 & One-mode & 10.410 & 2.075 \\
First word \emph{hi} or \emph{hello} & Two-mode & 0.505 & 0.501 & One-mode & 0.510 & 0.500 \\
Includes \emph{reached} & Two-mode & 0.063 & 0.244 & One-mode & 0.062 & 0.241 \\
Includes \emph{at} & Two-mode & 0.042 & 0.201 & One-mode & 0.038 & 0.192 \\
Includes \emph{you’ve} & Two-mode & 0.042 & 0.201 & One-mode & 0.044 & 0.204 \\
Includes \emph{hi} & Two-mode & 0.035 & 0.184 & One-mode & 0.036 & 0.186 \\
Includes \emph{I’m} & Two-mode & 0.029 & 0.168 & One-mode & 0.032 & 0.175 \\
Unique words within group & Two-mode & 0.248 & 0.432 & One-mode & 0.216 & 0.411 \\
\bottomrule
\end{tabular}\par\medskip
{\small\raggedright \emph{Notes}: The table uses a random sample of 1,000 clips from the main sample of verified self-recorded greetings by female lawyers (6,399 clips).  Among these 3-second clips, 380 are classified as two-mode and 620 as one-mode.  The verbal content from each clip was extracted using an automated transcription program.  Each row, except for the last, represents summary statistics for each group of clips.  \emph{Hi }or \emph{hello }are the most frequently used first word in the greetings of each group.  The subsequent five words, \emph{reached}, \emph{at}, \emph{you’ve}, \emph{hi}, and \emph{I’m}, are the most commonly used words in the greetings of each group.  Unique words refers to the share of words that appear only once within a group.\par}
\end{table}
\begin{table}[!htbp]
\setcounter{table}{3}\caption{\textbf{Number of recordings in each subsample of Figures 5 and 6.}}
\addcontentsline{toc}{section}{Table S4.\ Number of recordings in each subsample of Figures 5 and 6}
\centering\footnotesize
\setlength{\tabcolsep}{4pt}
\begin{tabular}{llr@{\hspace{1.6em}}llr}
\toprule
\multicolumn{3}{c}{Figure 5: main sample} & \multicolumn{3}{c}{Figure 6: auxiliary samples} \\
\cmidrule(r){1-3}\cmidrule(l){4-6}
Group & Subsample & Recordings & Group & Subsample & Recordings \\
\midrule
Practice Area & Litigation & 2,924 & Promotions & Partner & 196 \\
 & Other & 3,475 &  & Counsel/Other & 137 \\
Lawyer Title & Partner & 2,281 & Separations & Former Firm & 198 \\
 & Counsel/Other & 1,231 &  & Current Firm & 198 \\
 & Associate & 2,887 & Oral Arguments & Beginning & 129 \\
Vault Law 100 & Top Ranked & 3,580 &  & Middle & 129 \\
 & Bottom Ranked & 2,819 &  & End & 129 \\
Women in Law & Top Ranked & 3,351 & Law Firm Assistants & Female Employer & 237 \\
 & Bottom Ranked & 2,911 &  & Male Employer & 412 \\
Law Firm Age & Above Median & 3,555 & Real Estate Agents & Residential & 337 \\
 & Below Median & 2,844 &  & Commercial & 159 \\
\bottomrule
\end{tabular}\par\medskip
{\small\raggedright Notes: The counts are numbers of recordings.  The groups are those shown in Figures 5 and 6.\par}
\end{table}
\FloatBarrier
\begingroup\small\raggedright
\section*{References}
\addcontentsline{toc}{section}{References}
\bibentry{a:blomgren:1998}{Blomgren, Michael, Yang Chen, Manwa L. Ng, and Harvey R. Gilbert. “Acoustic, aerodynamic, physiologic, and perceptual properties of modal and vocal fry registers.” \emph{Journal of the Acoustical Society of America} 103(5), (1998): 2649–2658.}
\bibentry{a:boersma:1993}{Boersma, Paul. “Accurate short-term analysis of the fundamental frequency and the harmonics-to-noise ratio of a sampled sound.” \emph{Proceedings of The Institute of Phonetic Sciences 17 (1993)}: 97–110.}
\bibentry{a:boersma:2001}{Boersma, Paul. “Praat, a system for doing phonetics by computer.” \emph{Glot International} 5, no. 9 (2001): 341–345.}
\bibentry{a:wolk:2012}{Wolk, Lesley, Nassima B. Abdelli-Beruh, and Dianne Slavin. “Habitual use of vocal fry in young adult female speakers.” \emph{Journal of Voice} 26(3), (2012): e111–e116.}
\endgroup
\clearpage

\end{document}

%% file: figures/tikz/fig01.tex
\begin{tikzpicture}[x=1pt,y=1pt,font=\fontsize{8}{9}\selectfont, line cap=butt]
\node[anchor=south west,inner sep=0] at (0.0,0) {\includegraphics[width=131.4pt,height=174.3pt]{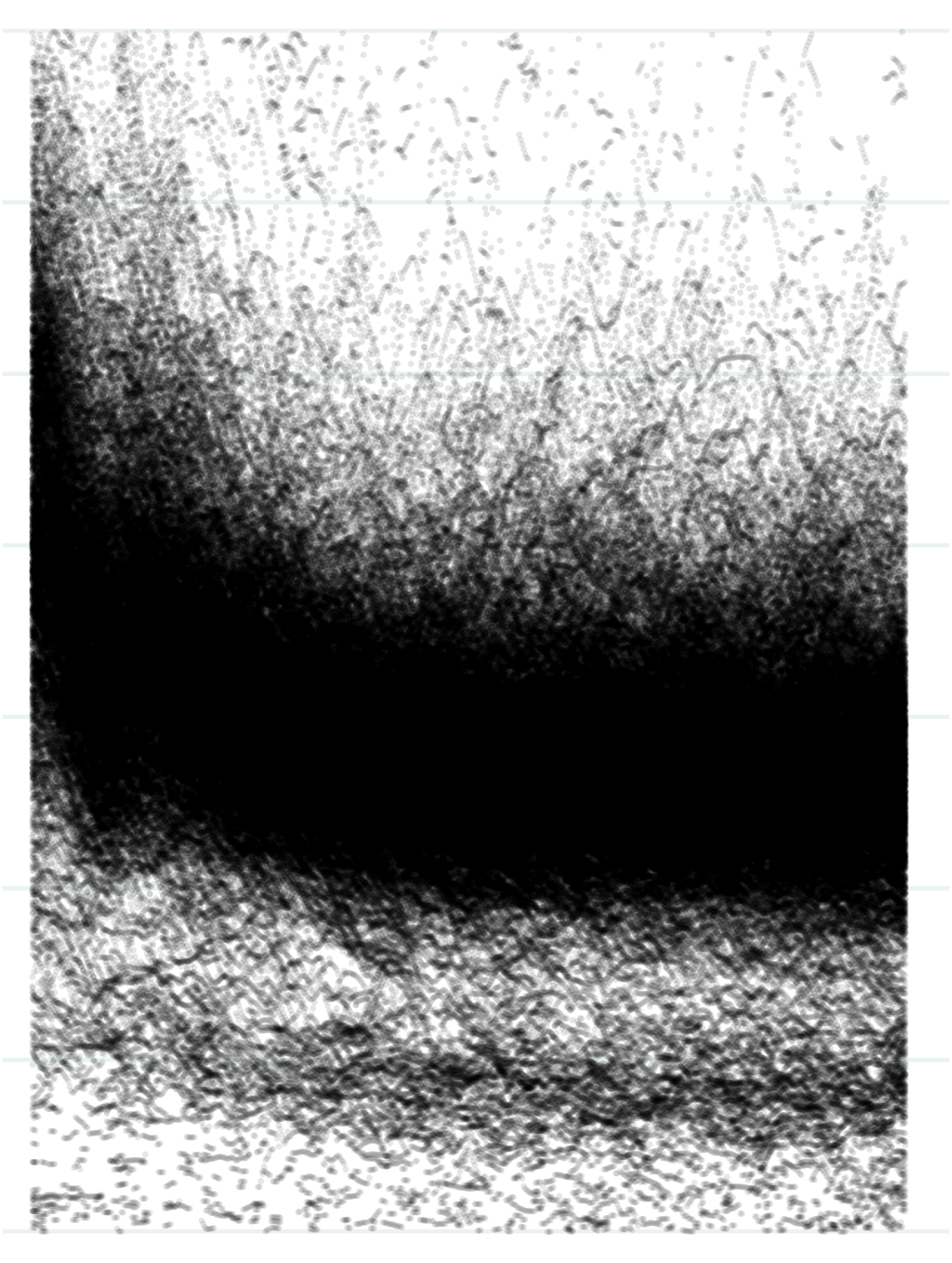}};
\draw[line width=0.4pt] (0.0,174.3)--(0.0,0)--(131.4,0);
\draw[line width=0.4pt] (0.0,4.3)--(-2.0,4.3) node[left=0.5pt]{50};
\draw[line width=0.4pt] (0.0,28.0)--(-2.0,28.0) node[left=0.5pt]{100};
\draw[line width=0.4pt] (0.0,51.6)--(-2.0,51.6) node[left=0.5pt]{150};
\draw[line width=0.4pt] (0.0,75.3)--(-2.0,75.3) node[left=0.5pt]{200};
\draw[line width=0.4pt] (0.0,99.0)--(-2.0,99.0) node[left=0.5pt]{250};
\draw[line width=0.4pt] (0.0,122.7)--(-2.0,122.7) node[left=0.5pt]{300};
\draw[line width=0.4pt] (0.0,146.4)--(-2.0,146.4) node[left=0.5pt]{350};
\draw[line width=0.4pt] (0.0,170.0)--(-2.0,170.0) node[left=0.5pt]{400};
\draw[line width=0.4pt] (4.3,0)--(4.3,-2) node[below=0.5pt]{0};
\draw[line width=0.4pt] (45.2,0)--(45.2,-2) node[below=0.5pt]{1};
\draw[line width=0.4pt] (86.2,0)--(86.2,-2) node[below=0.5pt]{2};
\draw[line width=0.4pt] (127.1,0)--(127.1,-2) node[below=0.5pt]{3};
\node at (65.7,-22) {Seconds};
\node[anchor=south] at (65.7,177.3) {Female lawyers};
\node[anchor=south west,inner sep=0] at (165.4,0) {\includegraphics[width=131.4pt,height=174.3pt]{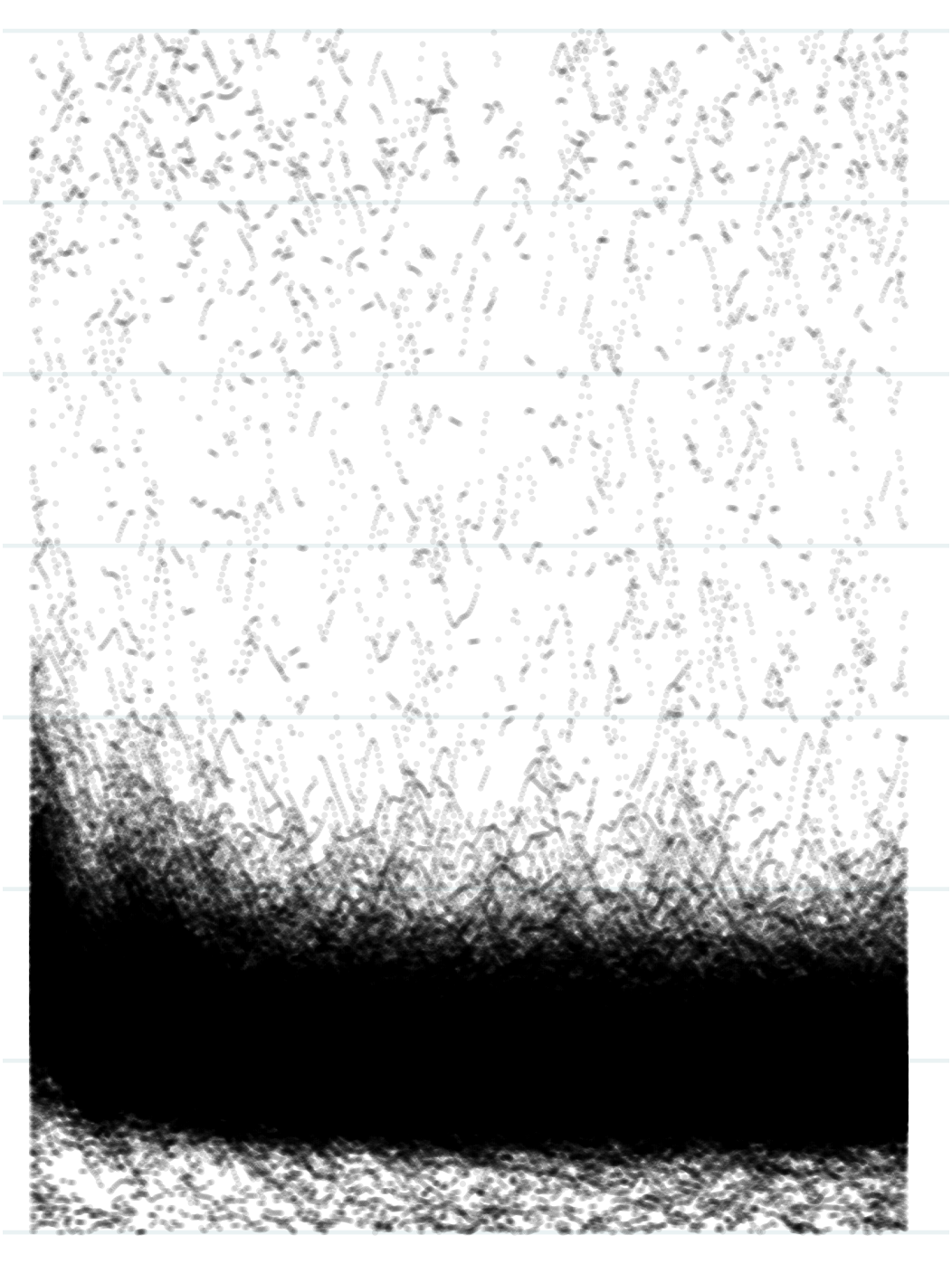}};
\draw[line width=0.4pt] (165.4,174.3)--(165.4,0)--(296.7,0);
\draw[line width=0.4pt] (165.4,4.3)--(163.4,4.3) node[left=0.5pt]{50};
\draw[line width=0.4pt] (165.4,28.0)--(163.4,28.0) node[left=0.5pt]{100};
\draw[line width=0.4pt] (165.4,51.6)--(163.4,51.6) node[left=0.5pt]{150};
\draw[line width=0.4pt] (165.4,75.3)--(163.4,75.3) node[left=0.5pt]{200};
\draw[line width=0.4pt] (165.4,99.0)--(163.4,99.0) node[left=0.5pt]{250};
\draw[line width=0.4pt] (165.4,122.7)--(163.4,122.7) node[left=0.5pt]{300};
\draw[line width=0.4pt] (165.4,146.4)--(163.4,146.4) node[left=0.5pt]{350};
\draw[line width=0.4pt] (165.4,170.0)--(163.4,170.0) node[left=0.5pt]{400};
\draw[line width=0.4pt] (169.6,0)--(169.6,-2) node[below=0.5pt]{0};
\draw[line width=0.4pt] (210.6,0)--(210.6,-2) node[below=0.5pt]{1};
\draw[line width=0.4pt] (251.5,0)--(251.5,-2) node[below=0.5pt]{2};
\draw[line width=0.4pt] (292.5,0)--(292.5,-2) node[below=0.5pt]{3};
\node at (231.0,-22) {Seconds};
\node[anchor=south] at (231.0,177.3) {Male lawyers};
\node[rotate=90] at (-31,87.1) {Frequency Estimate (Hz)};
\end{tikzpicture}

%% file: figures/tikz/fig02.tex
\begin{tikzpicture}[x=1pt,y=1pt,font=\fontsize{8}{9}\selectfont, line cap=butt]
\node[anchor=south] at (75.0,122.0) {Prob(self-recorded) $>$ 0.95};
\draw[gray!25,line width=0.3pt] (0.0,0.0)--(150.0,0.0);
\draw[gray!25,line width=0.3pt] (0.0,29.5)--(150.0,29.5);
\draw[gray!25,line width=0.3pt] (0.0,59.0)--(150.0,59.0);
\draw[gray!25,line width=0.3pt] (0.0,88.5)--(150.0,88.5);
\draw[gray!25,line width=0.3pt] (0.0,118.0)--(150.0,118.0);
\draw[line width=0.4pt] (0.0,118.0)--(0.0,0)--(150.0,0);
\draw[line width=0.4pt] (0.0,0.0)--(-2.0,0.0) node[left=0.5pt]{0};
\draw[line width=0.4pt] (0.0,29.5)--(-2.0,29.5) node[left=0.5pt]{.01};
\draw[line width=0.4pt] (0.0,59.0)--(-2.0,59.0) node[left=0.5pt]{.02};
\draw[line width=0.4pt] (0.0,88.5)--(-2.0,88.5) node[left=0.5pt]{.03};
\draw[line width=0.4pt] (0.0,118.0)--(-2.0,118.0) node[left=0.5pt]{.04};
\draw[line width=0.4pt] (0.0,0)--(0.0,-2) node[below=0.5pt]{$-$200};
\draw[line width=0.4pt] (37.5,0)--(37.5,-2) node[below=0.5pt]{0};
\draw[line width=0.4pt] (75.0,0)--(75.0,-2) node[below=0.5pt]{200};
\draw[line width=0.4pt] (112.5,0)--(112.5,-2) node[below=0.5pt]{400};
\draw[line width=0.4pt] (150.0,0)--(150.0,-2) node[below=0.5pt]{600};
\filldraw[fill=black,fill opacity=0.22,draw=black!45,line width=0.2pt] (50.32,0) rectangle (51.25,0.77);
\filldraw[fill=black,fill opacity=0.22,draw=black!45,line width=0.2pt] (51.25,0) rectangle (52.19,0.86);
\filldraw[fill=black,fill opacity=0.22,draw=black!45,line width=0.2pt] (52.19,0) rectangle (53.13,1.06);
\filldraw[fill=black,fill opacity=0.22,draw=black!45,line width=0.2pt] (53.13,0) rectangle (54.07,1.42);
\filldraw[fill=black,fill opacity=0.22,draw=black!45,line width=0.2pt] (54.07,0) rectangle (55.00,1.56);
\filldraw[fill=black,fill opacity=0.22,draw=black!45,line width=0.2pt] (55.00,0) rectangle (55.94,1.68);
\filldraw[fill=black,fill opacity=0.22,draw=black!45,line width=0.2pt] (55.94,0) rectangle (56.88,1.68);
\filldraw[fill=black,fill opacity=0.22,draw=black!45,line width=0.2pt] (56.88,0) rectangle (57.82,1.48);
\filldraw[fill=black,fill opacity=0.22,draw=black!45,line width=0.2pt] (57.82,0) rectangle (58.75,1.50);
\filldraw[fill=black,fill opacity=0.22,draw=black!45,line width=0.2pt] (58.75,0) rectangle (59.69,1.21);
\filldraw[fill=black,fill opacity=0.22,draw=black!45,line width=0.2pt] (59.69,0) rectangle (60.63,1.03);
\filldraw[fill=black,fill opacity=0.22,draw=black!45,line width=0.2pt] (60.63,0) rectangle (61.56,1.12);
\filldraw[fill=black,fill opacity=0.22,draw=black!45,line width=0.2pt] (61.56,0) rectangle (62.50,1.21);
\filldraw[fill=black,fill opacity=0.22,draw=black!45,line width=0.2pt] (62.50,0) rectangle (63.44,1.74);
\filldraw[fill=black,fill opacity=0.22,draw=black!45,line width=0.2pt] (63.44,0) rectangle (64.38,3.19);
\filldraw[fill=black,fill opacity=0.22,draw=black!45,line width=0.2pt] (64.38,0) rectangle (65.32,5.40);
\filldraw[fill=black,fill opacity=0.22,draw=black!45,line width=0.2pt] (65.32,0) rectangle (66.25,8.08);
\filldraw[fill=black,fill opacity=0.22,draw=black!45,line width=0.2pt] (66.25,0) rectangle (67.19,13.13);
\filldraw[fill=black,fill opacity=0.22,draw=black!45,line width=0.2pt] (67.19,0) rectangle (68.13,20.50);
\filldraw[fill=black,fill opacity=0.22,draw=black!45,line width=0.2pt] (68.13,0) rectangle (69.07,29.94);
\filldraw[fill=black,fill opacity=0.22,draw=black!45,line width=0.2pt] (69.07,0) rectangle (70.00,38.91);
\filldraw[fill=black,fill opacity=0.22,draw=black!45,line width=0.2pt] (70.00,0) rectangle (70.94,46.76);
\filldraw[fill=black,fill opacity=0.22,draw=black!45,line width=0.2pt] (70.94,0) rectangle (71.88,51.45);
\filldraw[fill=black,fill opacity=0.22,draw=black!45,line width=0.2pt] (71.88,0) rectangle (72.82,51.21);
\filldraw[fill=black,fill opacity=0.22,draw=black!45,line width=0.2pt] (72.82,0) rectangle (73.76,45.40);
\filldraw[fill=black,fill opacity=0.22,draw=black!45,line width=0.2pt] (73.76,0) rectangle (74.69,38.05);
\filldraw[fill=black,fill opacity=0.22,draw=black!45,line width=0.2pt] (74.69,0) rectangle (75.63,32.18);
\filldraw[fill=black,fill opacity=0.22,draw=black!45,line width=0.2pt] (75.63,0) rectangle (76.57,26.67);
\filldraw[fill=black,fill opacity=0.22,draw=black!45,line width=0.2pt] (76.57,0) rectangle (77.51,22.63);
\filldraw[fill=black,fill opacity=0.22,draw=black!45,line width=0.2pt] (77.51,0) rectangle (78.44,19.41);
\filldraw[fill=black,fill opacity=0.22,draw=black!45,line width=0.2pt] (78.44,0) rectangle (79.38,16.31);
\filldraw[fill=black,fill opacity=0.22,draw=black!45,line width=0.2pt] (79.38,0) rectangle (80.32,14.31);
\filldraw[fill=black,fill opacity=0.22,draw=black!45,line width=0.2pt] (80.32,0) rectangle (81.26,12.07);
\filldraw[fill=black,fill opacity=0.22,draw=black!45,line width=0.2pt] (81.26,0) rectangle (82.19,10.32);
\filldraw[fill=black,fill opacity=0.22,draw=black!45,line width=0.2pt] (82.19,0) rectangle (83.13,8.85);
\filldraw[fill=black,fill opacity=0.22,draw=black!45,line width=0.2pt] (83.13,0) rectangle (84.07,7.46);
\filldraw[fill=black,fill opacity=0.22,draw=black!45,line width=0.2pt] (84.07,0) rectangle (85.00,6.25);
\filldraw[fill=black,fill opacity=0.22,draw=black!45,line width=0.2pt] (85.00,0) rectangle (85.94,5.37);
\filldraw[fill=black,fill opacity=0.22,draw=black!45,line width=0.2pt] (85.94,0) rectangle (86.88,4.69);
\filldraw[fill=black,fill opacity=0.22,draw=black!45,line width=0.2pt] (86.88,0) rectangle (87.82,4.04);
\filldraw[fill=black,fill opacity=0.22,draw=black!45,line width=0.2pt] (87.82,0) rectangle (88.75,3.54);
\filldraw[fill=black,fill opacity=0.22,draw=black!45,line width=0.2pt] (88.75,0) rectangle (89.69,2.92);
\filldraw[fill=black,fill opacity=0.22,draw=black!45,line width=0.2pt] (89.69,0) rectangle (90.63,2.63);
\filldraw[fill=black,fill opacity=0.22,draw=black!45,line width=0.2pt] (90.63,0) rectangle (91.57,2.27);
\filldraw[fill=black,fill opacity=0.22,draw=black!45,line width=0.2pt] (91.57,0) rectangle (92.50,2.12);
\filldraw[fill=black,fill opacity=0.22,draw=black!45,line width=0.2pt] (92.50,0) rectangle (93.44,1.83);
\filldraw[fill=black,fill opacity=0.22,draw=black!45,line width=0.2pt] (93.44,0) rectangle (94.38,1.62);
\filldraw[fill=black,fill opacity=0.22,draw=black!45,line width=0.2pt] (94.38,0) rectangle (95.32,1.36);
\filldraw[fill=black,fill opacity=0.22,draw=black!45,line width=0.2pt] (95.32,0) rectangle (96.25,1.21);
\filldraw[fill=black,fill opacity=0.22,draw=black!45,line width=0.2pt] (96.25,0) rectangle (97.19,0.97);
\filldraw[fill=black,fill opacity=0.22,draw=black!45,line width=0.2pt] (97.19,0) rectangle (98.13,0.86);
\filldraw[fill=black,fill opacity=0.22,draw=black!45,line width=0.2pt] (98.13,0) rectangle (99.07,0.80);
\filldraw[fill=black,fill opacity=0.22,draw=black!45,line width=0.2pt] (99.07,0) rectangle (100.00,0.68);
\filldraw[fill=black,fill opacity=0.22,draw=black!45,line width=0.2pt] (45.51,0) rectangle (46.45,0.65);
\filldraw[fill=black,fill opacity=0.22,draw=black!45,line width=0.2pt] (46.45,0) rectangle (47.39,0.94);
\filldraw[fill=black,fill opacity=0.22,draw=black!45,line width=0.2pt] (47.39,0) rectangle (48.32,1.27);
\filldraw[fill=black,fill opacity=0.22,draw=black!45,line width=0.2pt] (48.32,0) rectangle (49.26,1.74);
\filldraw[fill=black,fill opacity=0.22,draw=black!45,line width=0.2pt] (49.26,0) rectangle (50.20,1.98);
\filldraw[fill=black,fill opacity=0.22,draw=black!45,line width=0.2pt] (50.20,0) rectangle (51.14,2.63);
\filldraw[fill=black,fill opacity=0.22,draw=black!45,line width=0.2pt] (51.14,0) rectangle (52.07,4.13);
\filldraw[fill=black,fill opacity=0.22,draw=black!45,line width=0.2pt] (52.07,0) rectangle (53.01,7.79);
\filldraw[fill=black,fill opacity=0.22,draw=black!45,line width=0.2pt] (53.01,0) rectangle (53.95,15.75);
\filldraw[fill=black,fill opacity=0.22,draw=black!45,line width=0.2pt] (53.95,0) rectangle (54.89,31.42);
\filldraw[fill=black,fill opacity=0.22,draw=black!45,line width=0.2pt] (54.89,0) rectangle (55.83,58.09);
\filldraw[fill=black,fill opacity=0.22,draw=black!45,line width=0.2pt] (55.83,0) rectangle (56.76,89.89);
\filldraw[fill=black,fill opacity=0.22,draw=black!45,line width=0.2pt] (56.76,0) rectangle (57.70,102.45);
\filldraw[fill=black,fill opacity=0.22,draw=black!45,line width=0.2pt] (57.70,0) rectangle (58.64,83.48);
\filldraw[fill=black,fill opacity=0.22,draw=black!45,line width=0.2pt] (58.64,0) rectangle (59.58,56.34);
\filldraw[fill=black,fill opacity=0.22,draw=black!45,line width=0.2pt] (59.58,0) rectangle (60.51,37.14);
\filldraw[fill=black,fill opacity=0.22,draw=black!45,line width=0.2pt] (60.51,0) rectangle (61.45,25.08);
\filldraw[fill=black,fill opacity=0.22,draw=black!45,line width=0.2pt] (61.45,0) rectangle (62.39,17.05);
\filldraw[fill=black,fill opacity=0.22,draw=black!45,line width=0.2pt] (62.39,0) rectangle (63.33,12.01);
\filldraw[fill=black,fill opacity=0.22,draw=black!45,line width=0.2pt] (63.33,0) rectangle (64.27,8.67);
\filldraw[fill=black,fill opacity=0.22,draw=black!45,line width=0.2pt] (64.27,0) rectangle (65.20,6.19);
\filldraw[fill=black,fill opacity=0.22,draw=black!45,line width=0.2pt] (65.20,0) rectangle (66.14,4.45);
\filldraw[fill=black,fill opacity=0.22,draw=black!45,line width=0.2pt] (66.14,0) rectangle (67.08,3.33);
\filldraw[fill=black,fill opacity=0.22,draw=black!45,line width=0.2pt] (67.08,0) rectangle (68.02,2.45);
\filldraw[fill=black,fill opacity=0.22,draw=black!45,line width=0.2pt] (68.02,0) rectangle (68.95,1.80);
\filldraw[fill=black,fill opacity=0.22,draw=black!45,line width=0.2pt] (68.95,0) rectangle (69.89,1.36);
\filldraw[fill=black,fill opacity=0.22,draw=black!45,line width=0.2pt] (69.89,0) rectangle (70.83,1.06);
\filldraw[fill=black,fill opacity=0.22,draw=black!45,line width=0.2pt] (70.83,0) rectangle (71.77,0.77);
\filldraw[fill=black,fill opacity=0.22,draw=black!45,line width=0.2pt] (71.77,0) rectangle (72.70,0.62);
\draw[blue!45!black,line width=0.9pt,line join=round] (38.94,-0.00) -- (39.49,-0.00) -- (40.03,-0.00) -- (40.56,0.00) -- (41.10,0.03) -- (41.64,0.00) -- (42.17,0.03) -- (42.71,0.06) -- (43.26,0.09) -- (43.78,0.15) -- (44.32,0.18) -- (44.87,0.32) -- (45.39,0.47) -- (45.94,0.65) -- (46.48,0.83) -- (47.01,0.97) -- (47.55,1.12) -- (48.07,1.33) -- (48.62,1.71) -- (49.16,1.71) -- (49.69,1.98) -- (50.23,2.24) -- (50.78,2.65) -- (51.30,3.51) -- (51.84,4.69) -- (52.39,6.90) -- (52.91,10.12) -- (53.46,15.02) -- (54.00,22.92) -- (54.52,33.63) -- (55.07,48.68) -- (55.61,66.46) -- (56.14,86.14) -- (56.68,100.21) -- (57.23,103.43) -- (57.75,95.96) -- (58.29,79.53) -- (58.84,63.25) -- (59.36,49.88) -- (59.91,39.12) -- (60.45,31.27) -- (60.97,24.90) -- (61.52,19.68) -- (62.06,16.20) -- (62.59,13.19) -- (63.13,10.83) -- (63.68,9.14) -- (64.20,7.38) -- (64.74,6.14) -- (65.29,5.13) -- (65.81,4.19) -- (66.36,3.63) -- (66.90,3.01) -- (67.42,2.51) -- (67.97,2.09) -- (68.49,1.80) -- (69.04,1.50) -- (69.58,1.27) -- (70.12,1.12) -- (70.65,0.97) -- (71.19,0.77) -- (71.72,0.68) -- (72.26,0.62) -- (72.81,0.59) -- (73.33,0.50) -- (73.88,0.44) -- (74.42,0.35) -- (74.94,0.32) -- (75.49,0.32) -- (76.03,0.29) -- (76.56,0.27) -- (77.10,0.27) -- (77.64,0.27) -- (78.17,0.24) -- (78.71,0.24) -- (79.26,0.27) -- (79.78,0.24) -- (80.33,0.24) -- (80.87,0.21) -- (81.39,0.15) -- (81.94,0.18) -- (82.48,0.15) -- (83.01,0.15) -- (83.55,0.21) -- (84.09,0.15) -- (84.62,0.18) -- (85.16,0.15) -- (85.71,0.12) -- (86.23,0.15) -- (86.78,0.15) -- (87.30,0.15) -- (87.84,0.12) -- (88.39,0.12) -- (88.93,0.12) -- (89.46,0.09) -- (90.00,0.12) -- (90.53,0.12) -- (91.07,0.12) -- (91.61,0.09) -- (92.14,0.12) -- (92.68,0.09) -- (93.22,0.12) -- (93.77,0.12) -- (94.29,0.12) -- (94.84,0.09) -- (95.36,0.12) -- (95.91,0.15) -- (96.45,0.12) -- (96.98,0.12) -- (97.52,0.12) -- (98.06,0.18) -- (98.59,0.15) -- (99.13,0.15) -- (99.67,0.18) -- (100.20,0.18) -- (100.74,0.15) -- (101.29,0.15) -- (101.81,0.18) -- (102.36,0.21) -- (102.90,0.24) -- (103.42,0.21) -- (103.97,0.27) -- (104.51,0.27) -- (105.04,0.27) -- (105.58,0.24) -- (106.12,0.27) -- (106.65,0.24) -- (107.19,0.21) -- (107.74,0.21) -- (108.26,0.24) -- (108.81,0.18) -- (109.35,0.21) -- (109.88,0.15) -- (110.42,0.15) -- (110.94,0.15) -- (111.49,0.12) -- (112.03,0.09) -- (112.57,0.09) -- (113.10,0.06) -- (113.64,0.03) -- (114.17,0.03) -- (114.71,0.03) -- (115.26,0.00) -- (115.78,0.00) -- (116.32,0.00) -- (116.87,0.00) -- (117.39,0.00) -- (117.94,-0.00) -- (118.48,-0.00) -- (119.01,-0.00);
\draw[red!55!black,line width=0.9pt,line join=round] (35.31,0.00) -- (35.94,-0.00) -- (36.56,-0.00) -- (37.20,-0.00) -- (37.82,0.00) -- (38.44,0.00) -- (39.08,0.00) -- (39.69,0.00) -- (40.33,0.00) -- (40.95,0.03) -- (41.57,0.03) -- (42.21,0.03) -- (42.83,0.03) -- (43.46,0.03) -- (44.08,0.09) -- (44.70,0.09) -- (45.34,0.15) -- (45.96,0.15) -- (46.59,0.21) -- (47.21,0.27) -- (47.83,0.32) -- (48.47,0.32) -- (49.09,0.38) -- (49.72,0.50) -- (50.34,0.62) -- (50.96,0.80) -- (51.60,0.86) -- (52.22,0.97) -- (52.86,1.09) -- (53.47,1.36) -- (54.09,1.56) -- (54.73,1.53) -- (55.35,1.62) -- (55.99,1.74) -- (56.61,1.62) -- (57.23,1.50) -- (57.86,1.50) -- (58.48,1.45) -- (59.12,1.24) -- (59.74,1.06) -- (60.36,1.06) -- (60.99,1.12) -- (61.61,1.15) -- (62.25,1.30) -- (62.87,1.68) -- (63.49,2.45) -- (64.12,3.66) -- (64.74,5.13) -- (65.38,6.81) -- (66.00,9.09) -- (66.62,12.54) -- (67.26,17.23) -- (67.88,22.57) -- (68.51,28.82) -- (69.13,35.13) -- (69.75,40.98) -- (70.39,46.05) -- (71.01,49.77) -- (71.64,51.92) -- (72.26,51.36) -- (72.88,48.08) -- (73.52,43.57) -- (74.14,38.73) -- (74.78,34.57) -- (75.39,30.71) -- (76.01,27.08) -- (76.65,24.19) -- (77.27,21.80) -- (77.91,19.59) -- (78.52,17.38) -- (79.14,15.78) -- (79.78,14.48) -- (80.40,12.95) -- (81.04,11.56) -- (81.66,10.41) -- (82.27,9.38) -- (82.91,8.50) -- (83.53,7.55) -- (84.17,6.73) -- (84.79,5.96) -- (85.41,5.43) -- (86.04,4.96) -- (86.66,4.48) -- (87.30,4.10) -- (87.92,3.72) -- (88.54,3.33) -- (89.18,2.98) -- (89.79,2.77) -- (90.43,2.45) -- (91.05,2.30) -- (91.67,2.21) -- (92.31,2.04) -- (92.93,1.83) -- (93.56,1.68) -- (94.18,1.53) -- (94.80,1.39) -- (95.44,1.27) -- (96.06,1.15) -- (96.69,0.97) -- (97.31,0.88) -- (97.93,0.88) -- (98.57,0.80) -- (99.19,0.68) -- (99.83,0.65) -- (100.44,0.59) -- (101.06,0.53) -- (101.70,0.47) -- (102.32,0.41) -- (102.96,0.35) -- (103.58,0.35) -- (104.19,0.32) -- (104.83,0.29) -- (105.45,0.29) -- (106.09,0.29) -- (106.71,0.24) -- (107.33,0.21) -- (107.96,0.21) -- (108.58,0.18) -- (109.22,0.15) -- (109.84,0.15) -- (110.46,0.12) -- (111.09,0.09) -- (111.71,0.09) -- (112.35,0.06) -- (112.97,0.03) -- (113.59,0.03) -- (114.23,0.03) -- (114.84,0.03) -- (115.48,0.03) -- (116.10,0.03) -- (116.72,0.03) -- (117.36,0.00) -- (117.98,0.00) -- (118.61,0.00) -- (119.23,0.00) -- (119.85,0.00) -- (120.49,0.00) -- (121.11,0.00) -- (121.74,0.00) -- (122.36,0.00) -- (122.98,0.00) -- (123.62,0.00) -- (124.24,0.00) -- (124.88,0.00) -- (125.49,0.00) -- (126.11,0.00) -- (126.75,-0.00) -- (127.37,-0.00) -- (128.01,0.00) -- (128.62,0.00);
\node at (75.0,-22) {within-greeting frequency (Hz)};
\node at (75.0,-32) {(with group mean)};
\node[anchor=south] at (275.0,122.0) {Prob(self-recorded) $>$ 0.5};
\draw[gray!25,line width=0.3pt] (200.0,0.0)--(350.0,0.0);
\draw[gray!25,line width=0.3pt] (200.0,29.5)--(350.0,29.5);
\draw[gray!25,line width=0.3pt] (200.0,59.0)--(350.0,59.0);
\draw[gray!25,line width=0.3pt] (200.0,88.5)--(350.0,88.5);
\draw[gray!25,line width=0.3pt] (200.0,118.0)--(350.0,118.0);
\draw[line width=0.4pt] (200.0,118.0)--(200.0,0)--(350.0,0);
\draw[line width=0.4pt] (200.0,0.0)--(198.0,0.0) node[left=0.5pt]{0};
\draw[line width=0.4pt] (200.0,29.5)--(198.0,29.5) node[left=0.5pt]{.01};
\draw[line width=0.4pt] (200.0,59.0)--(198.0,59.0) node[left=0.5pt]{.02};
\draw[line width=0.4pt] (200.0,88.5)--(198.0,88.5) node[left=0.5pt]{.03};
\draw[line width=0.4pt] (200.0,118.0)--(198.0,118.0) node[left=0.5pt]{.04};
\draw[line width=0.4pt] (200.0,0)--(200.0,-2) node[below=0.5pt]{$-$200};
\draw[line width=0.4pt] (237.5,0)--(237.5,-2) node[below=0.5pt]{0};
\draw[line width=0.4pt] (275.0,0)--(275.0,-2) node[below=0.5pt]{200};
\draw[line width=0.4pt] (312.5,0)--(312.5,-2) node[below=0.5pt]{400};
\draw[line width=0.4pt] (350.0,0)--(350.0,-2) node[below=0.5pt]{600};
\filldraw[fill=black,fill opacity=0.22,draw=black!45,line width=0.2pt] (249.94,0) rectangle (250.87,0.62);
\filldraw[fill=black,fill opacity=0.22,draw=black!45,line width=0.2pt] (250.87,0) rectangle (251.81,0.71);
\filldraw[fill=black,fill opacity=0.22,draw=black!45,line width=0.2pt] (251.81,0) rectangle (252.75,1.00);
\filldraw[fill=black,fill opacity=0.22,draw=black!45,line width=0.2pt] (252.75,0) rectangle (253.68,1.24);
\filldraw[fill=black,fill opacity=0.22,draw=black!45,line width=0.2pt] (253.68,0) rectangle (254.62,1.53);
\filldraw[fill=black,fill opacity=0.22,draw=black!45,line width=0.2pt] (254.62,0) rectangle (255.56,1.62);
\filldraw[fill=black,fill opacity=0.22,draw=black!45,line width=0.2pt] (255.56,0) rectangle (256.50,1.86);
\filldraw[fill=black,fill opacity=0.22,draw=black!45,line width=0.2pt] (256.50,0) rectangle (257.44,1.77);
\filldraw[fill=black,fill opacity=0.22,draw=black!45,line width=0.2pt] (257.44,0) rectangle (258.37,1.77);
\filldraw[fill=black,fill opacity=0.22,draw=black!45,line width=0.2pt] (258.37,0) rectangle (259.31,1.68);
\filldraw[fill=black,fill opacity=0.22,draw=black!45,line width=0.2pt] (259.31,0) rectangle (260.25,1.59);
\filldraw[fill=black,fill opacity=0.22,draw=black!45,line width=0.2pt] (260.25,0) rectangle (261.19,1.68);
\filldraw[fill=black,fill opacity=0.22,draw=black!45,line width=0.2pt] (261.19,0) rectangle (262.12,1.95);
\filldraw[fill=black,fill opacity=0.22,draw=black!45,line width=0.2pt] (262.12,0) rectangle (263.06,2.51);
\filldraw[fill=black,fill opacity=0.22,draw=black!45,line width=0.2pt] (263.06,0) rectangle (264.00,3.75);
\filldraw[fill=black,fill opacity=0.22,draw=black!45,line width=0.2pt] (264.00,0) rectangle (264.94,5.61);
\filldraw[fill=black,fill opacity=0.22,draw=black!45,line width=0.2pt] (264.94,0) rectangle (265.87,8.44);
\filldraw[fill=black,fill opacity=0.22,draw=black!45,line width=0.2pt] (265.87,0) rectangle (266.81,12.71);
\filldraw[fill=black,fill opacity=0.22,draw=black!45,line width=0.2pt] (266.81,0) rectangle (267.75,19.12);
\filldraw[fill=black,fill opacity=0.22,draw=black!45,line width=0.2pt] (267.75,0) rectangle (268.68,26.70);
\filldraw[fill=black,fill opacity=0.22,draw=black!45,line width=0.2pt] (268.68,0) rectangle (269.62,35.05);
\filldraw[fill=black,fill opacity=0.22,draw=black!45,line width=0.2pt] (269.62,0) rectangle (270.56,42.57);
\filldraw[fill=black,fill opacity=0.22,draw=black!45,line width=0.2pt] (270.56,0) rectangle (271.50,47.52);
\filldraw[fill=black,fill opacity=0.22,draw=black!45,line width=0.2pt] (271.50,0) rectangle (272.44,48.41);
\filldraw[fill=black,fill opacity=0.22,draw=black!45,line width=0.2pt] (272.44,0) rectangle (273.38,44.72);
\filldraw[fill=black,fill opacity=0.22,draw=black!45,line width=0.2pt] (273.38,0) rectangle (274.31,39.38);
\filldraw[fill=black,fill opacity=0.22,draw=black!45,line width=0.2pt] (274.31,0) rectangle (275.25,33.92);
\filldraw[fill=black,fill opacity=0.22,draw=black!45,line width=0.2pt] (275.25,0) rectangle (276.19,28.79);
\filldraw[fill=black,fill opacity=0.22,draw=black!45,line width=0.2pt] (276.19,0) rectangle (277.12,24.66);
\filldraw[fill=black,fill opacity=0.22,draw=black!45,line width=0.2pt] (277.12,0) rectangle (278.06,20.83);
\filldraw[fill=black,fill opacity=0.22,draw=black!45,line width=0.2pt] (278.06,0) rectangle (279.00,17.55);
\filldraw[fill=black,fill opacity=0.22,draw=black!45,line width=0.2pt] (279.00,0) rectangle (279.94,15.31);
\filldraw[fill=black,fill opacity=0.22,draw=black!45,line width=0.2pt] (279.94,0) rectangle (280.87,12.89);
\filldraw[fill=black,fill opacity=0.22,draw=black!45,line width=0.2pt] (280.87,0) rectangle (281.81,11.06);
\filldraw[fill=black,fill opacity=0.22,draw=black!45,line width=0.2pt] (281.81,0) rectangle (282.75,9.47);
\filldraw[fill=black,fill opacity=0.22,draw=black!45,line width=0.2pt] (282.75,0) rectangle (283.69,8.08);
\filldraw[fill=black,fill opacity=0.22,draw=black!45,line width=0.2pt] (283.69,0) rectangle (284.62,6.78);
\filldraw[fill=black,fill opacity=0.22,draw=black!45,line width=0.2pt] (284.62,0) rectangle (285.56,5.75);
\filldraw[fill=black,fill opacity=0.22,draw=black!45,line width=0.2pt] (285.56,0) rectangle (286.50,5.07);
\filldraw[fill=black,fill opacity=0.22,draw=black!45,line width=0.2pt] (286.50,0) rectangle (287.44,4.34);
\filldraw[fill=black,fill opacity=0.22,draw=black!45,line width=0.2pt] (287.44,0) rectangle (288.38,3.81);
\filldraw[fill=black,fill opacity=0.22,draw=black!45,line width=0.2pt] (288.38,0) rectangle (289.31,3.25);
\filldraw[fill=black,fill opacity=0.22,draw=black!45,line width=0.2pt] (289.31,0) rectangle (290.25,2.86);
\filldraw[fill=black,fill opacity=0.22,draw=black!45,line width=0.2pt] (290.25,0) rectangle (291.19,2.36);
\filldraw[fill=black,fill opacity=0.22,draw=black!45,line width=0.2pt] (291.19,0) rectangle (292.12,2.18);
\filldraw[fill=black,fill opacity=0.22,draw=black!45,line width=0.2pt] (292.12,0) rectangle (293.06,1.92);
\filldraw[fill=black,fill opacity=0.22,draw=black!45,line width=0.2pt] (293.06,0) rectangle (294.00,1.65);
\filldraw[fill=black,fill opacity=0.22,draw=black!45,line width=0.2pt] (294.00,0) rectangle (294.94,1.42);
\filldraw[fill=black,fill opacity=0.22,draw=black!45,line width=0.2pt] (294.94,0) rectangle (295.87,1.24);
\filldraw[fill=black,fill opacity=0.22,draw=black!45,line width=0.2pt] (295.87,0) rectangle (296.81,1.03);
\filldraw[fill=black,fill opacity=0.22,draw=black!45,line width=0.2pt] (296.81,0) rectangle (297.75,0.88);
\filldraw[fill=black,fill opacity=0.22,draw=black!45,line width=0.2pt] (297.75,0) rectangle (298.69,0.80);
\filldraw[fill=black,fill opacity=0.22,draw=black!45,line width=0.2pt] (298.69,0) rectangle (299.62,0.68);
\filldraw[fill=black,fill opacity=0.22,draw=black!45,line width=0.2pt] (299.62,0) rectangle (300.56,0.62);
\filldraw[fill=black,fill opacity=0.22,draw=black!45,line width=0.2pt] (246.16,0) rectangle (247.10,0.80);
\filldraw[fill=black,fill opacity=0.22,draw=black!45,line width=0.2pt] (247.10,0) rectangle (248.04,1.21);
\filldraw[fill=black,fill opacity=0.22,draw=black!45,line width=0.2pt] (248.04,0) rectangle (248.98,1.48);
\filldraw[fill=black,fill opacity=0.22,draw=black!45,line width=0.2pt] (248.98,0) rectangle (249.91,2.09);
\filldraw[fill=black,fill opacity=0.22,draw=black!45,line width=0.2pt] (249.91,0) rectangle (250.85,2.54);
\filldraw[fill=black,fill opacity=0.22,draw=black!45,line width=0.2pt] (250.85,0) rectangle (251.79,3.36);
\filldraw[fill=black,fill opacity=0.22,draw=black!45,line width=0.2pt] (251.79,0) rectangle (252.73,5.19);
\filldraw[fill=black,fill opacity=0.22,draw=black!45,line width=0.2pt] (252.73,0) rectangle (253.67,8.79);
\filldraw[fill=black,fill opacity=0.22,draw=black!45,line width=0.2pt] (253.67,0) rectangle (254.60,15.93);
\filldraw[fill=black,fill opacity=0.22,draw=black!45,line width=0.2pt] (254.60,0) rectangle (255.54,29.09);
\filldraw[fill=black,fill opacity=0.22,draw=black!45,line width=0.2pt] (255.54,0) rectangle (256.48,51.27);
\filldraw[fill=black,fill opacity=0.22,draw=black!45,line width=0.2pt] (256.48,0) rectangle (257.42,79.77);
\filldraw[fill=black,fill opacity=0.22,draw=black!45,line width=0.2pt] (257.42,0) rectangle (258.36,96.73);
\filldraw[fill=black,fill opacity=0.22,draw=black!45,line width=0.2pt] (258.36,0) rectangle (259.29,85.58);
\filldraw[fill=black,fill opacity=0.22,draw=black!45,line width=0.2pt] (259.29,0) rectangle (260.23,59.83);
\filldraw[fill=black,fill opacity=0.22,draw=black!45,line width=0.2pt] (260.23,0) rectangle (261.16,39.91);
\filldraw[fill=black,fill opacity=0.22,draw=black!45,line width=0.2pt] (261.16,0) rectangle (262.10,27.32);
\filldraw[fill=black,fill opacity=0.22,draw=black!45,line width=0.2pt] (262.10,0) rectangle (263.04,18.67);
\filldraw[fill=black,fill opacity=0.22,draw=black!45,line width=0.2pt] (263.04,0) rectangle (263.98,13.22);
\filldraw[fill=black,fill opacity=0.22,draw=black!45,line width=0.2pt] (263.98,0) rectangle (264.91,9.62);
\filldraw[fill=black,fill opacity=0.22,draw=black!45,line width=0.2pt] (264.91,0) rectangle (265.85,6.84);
\filldraw[fill=black,fill opacity=0.22,draw=black!45,line width=0.2pt] (265.85,0) rectangle (266.79,5.07);
\filldraw[fill=black,fill opacity=0.22,draw=black!45,line width=0.2pt] (266.79,0) rectangle (267.73,3.75);
\filldraw[fill=black,fill opacity=0.22,draw=black!45,line width=0.2pt] (267.73,0) rectangle (268.67,2.83);
\filldraw[fill=black,fill opacity=0.22,draw=black!45,line width=0.2pt] (268.67,0) rectangle (269.61,2.12);
\filldraw[fill=black,fill opacity=0.22,draw=black!45,line width=0.2pt] (269.61,0) rectangle (270.54,1.65);
\filldraw[fill=black,fill opacity=0.22,draw=black!45,line width=0.2pt] (270.54,0) rectangle (271.48,1.27);
\filldraw[fill=black,fill opacity=0.22,draw=black!45,line width=0.2pt] (271.48,0) rectangle (272.42,1.00);
\filldraw[fill=black,fill opacity=0.22,draw=black!45,line width=0.2pt] (272.42,0) rectangle (273.36,0.83);
\filldraw[fill=black,fill opacity=0.22,draw=black!45,line width=0.2pt] (273.36,0) rectangle (274.29,0.74);
\draw[blue!45!black,line width=0.9pt,line join=round] (224.60,-0.00) -- (225.24,-0.00) -- (225.88,-0.00) -- (226.51,-0.00) -- (227.15,-0.00) -- (227.79,-0.00) -- (228.44,0.00) -- (229.08,-0.00) -- (229.72,0.03) -- (230.36,0.00) -- (230.99,-0.00) -- (231.63,-0.00) -- (232.27,-0.00) -- (232.91,-0.00) -- (233.54,0.00) -- (234.18,0.00) -- (234.82,0.00) -- (235.46,0.00) -- (236.09,0.00) -- (236.75,0.00) -- (237.39,0.00) -- (238.03,0.00) -- (238.66,0.03) -- (239.30,0.03) -- (239.94,0.00) -- (240.57,0.06) -- (241.21,0.06) -- (241.85,0.09) -- (242.49,0.09) -- (243.12,0.15) -- (243.76,0.21) -- (244.40,0.27) -- (245.06,0.32) -- (245.69,0.50) -- (246.33,0.65) -- (246.97,0.97) -- (247.61,1.24) -- (248.24,1.33) -- (248.88,1.65) -- (249.52,2.12) -- (250.16,2.27) -- (250.79,2.86) -- (251.43,3.45) -- (252.07,4.78) -- (252.72,6.58) -- (253.36,9.62) -- (254.00,14.40) -- (254.64,21.92) -- (255.28,32.57) -- (255.91,48.44) -- (256.55,67.38) -- (257.19,87.05) -- (257.82,97.79) -- (258.46,93.75) -- (259.10,77.85) -- (259.74,59.91) -- (260.38,45.49) -- (261.03,34.52) -- (261.67,26.79) -- (262.31,20.50) -- (262.94,16.20) -- (263.58,12.86) -- (264.22,10.32) -- (264.86,8.20) -- (265.49,6.52) -- (266.13,5.43) -- (266.77,4.31) -- (267.41,3.51) -- (268.04,2.98) -- (268.68,2.42) -- (269.34,2.01) -- (269.98,1.65) -- (270.61,1.36) -- (271.25,1.24) -- (271.89,1.00) -- (272.52,0.88) -- (273.16,0.80) -- (273.80,0.74) -- (274.44,0.65) -- (275.07,0.53) -- (275.73,0.47) -- (276.35,0.47) -- (276.99,0.41) -- (277.64,0.38) -- (278.28,0.35) -- (278.92,0.35) -- (279.56,0.32) -- (280.19,0.35) -- (280.83,0.32) -- (281.47,0.29) -- (282.11,0.27) -- (282.74,0.27) -- (283.38,0.24) -- (284.04,0.21) -- (284.66,0.24) -- (285.31,0.24) -- (285.95,0.21) -- (286.59,0.18) -- (287.23,0.21) -- (287.86,0.18) -- (288.50,0.15) -- (289.14,0.18) -- (289.77,0.15) -- (290.41,0.15) -- (291.05,0.18) -- (291.69,0.12) -- (292.34,0.15) -- (292.98,0.12) -- (293.62,0.15) -- (294.26,0.15) -- (294.89,0.15) -- (295.53,0.15) -- (296.17,0.15) -- (296.81,0.15) -- (297.44,0.15) -- (298.08,0.15) -- (298.72,0.21) -- (299.36,0.18) -- (299.99,0.18) -- (300.65,0.21) -- (301.29,0.21) -- (301.93,0.18) -- (302.56,0.21) -- (303.20,0.24) -- (303.84,0.24) -- (304.48,0.21) -- (305.11,0.27) -- (305.75,0.27) -- (306.39,0.24) -- (307.02,0.27) -- (307.66,0.24) -- (308.32,0.24) -- (308.96,0.21) -- (309.59,0.18) -- (310.23,0.18) -- (310.87,0.12) -- (311.51,0.15) -- (312.14,0.12) -- (312.78,0.09) -- (313.42,0.06) -- (314.06,0.03) -- (314.69,0.03) -- (315.33,0.03) -- (315.97,0.00) -- (316.62,0.00) -- (317.26,0.00) -- (317.90,0.00) -- (318.54,-0.00) -- (319.18,-0.00) -- (319.81,-0.00);
\draw[red!55!black,line width=0.9pt,line join=round] (229.31,-0.00) -- (230.00,-0.00) -- (230.68,-0.00) -- (231.37,-0.00) -- (232.06,-0.00) -- (232.74,-0.00) -- (233.43,-0.00) -- (234.11,-0.00) -- (234.80,-0.00) -- (235.49,-0.00) -- (236.17,-0.00) -- (236.86,-0.00) -- (237.56,-0.00) -- (238.23,0.00) -- (238.93,0.00) -- (239.62,0.00) -- (240.29,0.03) -- (240.99,0.03) -- (241.68,0.03) -- (242.36,0.03) -- (243.05,0.03) -- (243.72,0.06) -- (244.42,0.09) -- (245.11,0.12) -- (245.79,0.15) -- (246.48,0.18) -- (247.18,0.24) -- (247.85,0.27) -- (248.54,0.32) -- (249.24,0.38) -- (249.91,0.47) -- (250.61,0.65) -- (251.28,0.71) -- (251.97,0.91) -- (252.67,1.03) -- (253.34,1.30) -- (254.04,1.53) -- (254.73,1.56) -- (255.41,1.74) -- (256.10,1.86) -- (256.79,1.80) -- (257.47,1.74) -- (258.16,1.74) -- (258.84,1.68) -- (259.53,1.59) -- (260.23,1.65) -- (260.90,1.65) -- (261.59,1.92) -- (262.29,2.30) -- (262.96,2.89) -- (263.66,4.01) -- (264.35,5.31) -- (265.02,7.14) -- (265.72,9.68) -- (266.39,13.13) -- (267.09,17.70) -- (267.78,23.01) -- (268.46,28.97) -- (269.15,35.05) -- (269.84,40.62) -- (270.52,45.22) -- (271.21,48.03) -- (271.91,48.47) -- (272.58,46.20) -- (273.27,42.77) -- (273.95,38.62) -- (274.64,34.63) -- (275.34,30.77) -- (276.01,27.38) -- (276.71,24.40) -- (277.40,21.56) -- (278.07,19.15) -- (278.77,16.84) -- (279.46,15.28) -- (280.14,13.57) -- (280.83,11.95) -- (281.52,10.74) -- (282.20,9.62) -- (282.89,8.61) -- (283.57,7.55) -- (284.26,6.64) -- (284.96,5.87) -- (285.63,5.37) -- (286.32,4.84) -- (287.02,4.31) -- (287.69,3.92) -- (288.39,3.54) -- (289.08,3.16) -- (289.76,2.86) -- (290.45,2.48) -- (291.12,2.27) -- (291.82,2.15) -- (292.51,1.92) -- (293.19,1.74) -- (293.88,1.59) -- (294.57,1.39) -- (295.25,1.27) -- (295.94,1.12) -- (296.64,0.97) -- (297.31,0.88) -- (298.01,0.83) -- (298.68,0.71) -- (299.38,0.68) -- (300.07,0.62) -- (300.74,0.56) -- (301.44,0.47) -- (302.13,0.44) -- (302.81,0.38) -- (303.50,0.35) -- (304.19,0.32) -- (304.87,0.27) -- (305.56,0.27) -- (306.24,0.24) -- (306.93,0.21) -- (307.62,0.18) -- (308.30,0.15) -- (308.99,0.12) -- (309.69,0.12) -- (310.36,0.09) -- (311.06,0.09) -- (311.75,0.06) -- (312.43,0.06) -- (313.12,0.03) -- (313.79,0.03) -- (314.49,0.03) -- (315.18,0.03) -- (315.86,0.03) -- (316.55,0.00) -- (317.24,0.00) -- (317.92,0.00) -- (318.61,0.00) -- (319.31,0.00) -- (319.98,0.00) -- (320.68,0.00) -- (321.35,-0.00) -- (322.04,0.00) -- (322.74,0.00) -- (323.41,0.00) -- (324.11,-0.00) -- (324.80,-0.00) -- (325.48,0.00) -- (326.17,-0.00) -- (326.86,-0.00) -- (327.54,-0.00) -- (328.23,-0.00) -- (328.93,-0.00) -- (329.60,-0.00) -- (330.29,-0.00) -- (330.97,-0.00) -- (331.66,-0.00);
\node at (275.0,-22) {within-greeting frequency (Hz)};
\node at (275.0,-32) {(with group mean)};
\node[rotate=90] at (-27,59.0) {Density};
\draw[red!55!black,line width=0.9pt] (95,-43.0)--(107,-43.0); \node[anchor=west] at (111,-43.0) {Female lawyers};
\draw[blue!45!black,line width=0.9pt] (195,-43.0)--(207,-43.0); \node[anchor=west] at (211,-43.0) {Male lawyers};
\end{tikzpicture}

%% file: figures/tikz/fig03.tex
\begin{tikzpicture}[x=1pt,y=1pt,font=\fontsize{8}{9}\selectfont, line cap=butt]
\useasboundingbox (-55,-46) rectangle (264.0,134.0);
\draw[gray!25,line width=0.3pt] (0,0.0)--(230.0,0.0);
\draw[gray!25,line width=0.3pt] (0,40.0)--(230.0,40.0);
\draw[gray!25,line width=0.3pt] (0,80.0)--(230.0,80.0);
\draw[gray!25,line width=0.3pt] (0,120.0)--(230.0,120.0);
\fill[blue!45!black,fill opacity=0.25] (5.86,0) -- (5.86,5.43) -- (9.36,9.33) -- (10.23,10.60) -- (11.61,12.87) -- (12.56,14.61) -- (14.04,17.72) -- (14.58,18.98) -- (15.70,21.75) -- (16.14,22.92) -- (17.36,26.38) -- (18.03,28.40) -- (18.83,30.91) -- (19.64,33.65) -- (20.47,36.56) -- (21.36,39.85) -- (22.09,42.63) -- (22.89,45.81) -- (23.38,47.81) -- (23.96,50.22) -- (24.66,53.20) -- (25.36,56.19) -- (25.81,58.15) -- (26.06,59.22) -- (26.47,61.01) -- (27.07,63.65) -- (27.61,66.07) -- (27.90,67.39) -- (28.37,69.48) -- (28.90,71.77) -- (29.28,73.48) -- (29.58,74.77) -- (29.97,76.49) -- (30.36,78.19) -- (30.79,80.00) -- (31.07,81.21) -- (31.28,82.10) -- (31.61,83.48) -- (31.98,84.99) -- (32.36,86.51) -- (32.83,88.36) -- (33.15,89.64) -- (33.43,90.69) -- (33.71,91.72) -- (33.90,92.45) -- (34.29,93.85) -- (34.69,95.23) -- (34.95,96.14) -- (35.20,96.98) -- (35.53,98.05) -- (35.75,98.75) -- (35.93,99.29) -- (36.27,100.29) -- (36.58,101.18) -- (36.86,101.97) -- (37.03,102.41) -- (37.25,102.99) -- (37.48,103.56) -- (37.67,104.03) -- (37.88,104.53) -- (38.06,104.95) -- (38.23,105.32) -- (38.46,105.80) -- (38.79,106.44) -- (39.19,107.20) -- (39.38,107.52) -- (39.66,107.97) -- (39.80,108.18) -- (40.01,108.48) -- (40.25,108.80) -- (40.51,109.12) -- (40.71,109.34) -- (40.99,109.62) -- (41.24,109.84) -- (41.43,109.98) -- (41.58,110.08) -- (41.95,110.29) -- (42.27,110.42) -- (42.61,110.50) -- (42.77,110.51) -- (43.01,110.52) -- (43.10,110.51) -- (43.35,110.47) -- (43.48,110.44) -- (43.79,110.34) -- (44.03,110.22) -- (44.37,110.01) -- (44.57,109.87) -- (44.74,109.73) -- (44.98,109.50) -- (45.21,109.26) -- (45.39,109.04) -- (45.73,108.63) -- (46.05,108.17) -- (46.32,107.75) -- (46.61,107.27) -- (46.84,106.86) -- (47.05,106.47) -- (47.21,106.15) -- (47.48,105.58) -- (47.74,105.04) -- (48.00,104.46) -- (48.16,104.06) -- (48.27,103.79) -- (48.59,102.98) -- (48.76,102.56) -- (49.02,101.87) -- (49.24,101.24) -- (49.52,100.43) -- (49.79,99.64) -- (50.02,98.92) -- (50.30,98.09) -- (50.69,96.79) -- (50.89,96.14) -- (51.15,95.23) -- (51.37,94.48) -- (51.66,93.48) -- (52.02,92.15) -- (52.23,91.39) -- (52.48,90.45) -- (52.71,89.56) -- (52.99,88.47) -- (53.26,87.43) -- (53.60,86.05) -- (53.96,84.62) -- (54.17,83.73) -- (54.44,82.63) -- (54.66,81.71) -- (55.10,79.86) -- (55.44,78.36) -- (55.84,76.63) -- (56.26,74.80) -- (56.44,73.97) -- (56.71,72.83) -- (57.00,71.54) -- (57.41,69.73) -- (57.62,68.83) -- (58.08,66.78) -- (58.57,64.61) -- (58.87,63.26) -- (59.29,61.38) -- (59.78,59.24) -- (60.13,57.67) -- (60.49,56.15) -- (60.96,54.12) -- (61.50,51.80) -- (61.97,49.84) -- (62.26,48.65) -- (62.63,47.13) -- (63.29,44.44) -- (63.88,42.16) -- (64.99,37.97) -- (66.01,34.30) -- (66.64,32.17) -- (67.02,30.90) -- (67.67,28.83) -- (68.45,26.46) -- (69.01,24.83) -- (69.53,23.36) -- (70.87,19.91) -- (71.61,18.15) -- (72.24,16.76) -- (72.73,15.73) -- (73.09,15.01) -- (73.68,13.86) -- (75.17,11.28) -- (75.78,10.33) -- (76.99,8.66) -- (77.62,7.87) -- (78.48,6.89) -- (79.10,6.25) -- (79.73,5.66) -- (80.58,4.91) -- (81.21,4.43) -- (82.17,3.76) -- (82.94,3.29) -- (84.13,2.66) -- (84.71,2.40) -- (85.41,2.10) -- (85.94,1.90) -- (86.85,1.60) -- (87.43,1.43) -- (88.10,1.25) -- (88.71,1.11) -- (89.14,1.02) -- (89.62,0.92) -- (90.29,0.81) -- (90.99,0.70) -- (91.36,0.64) -- (91.78,0.59) -- (92.35,0.52) -- (92.84,0.47) -- (93.31,0.42) -- (93.73,0.38) -- (94.05,0.36) -- (94.51,0.32) -- (94.95,0.29) -- (95.58,0.25) -- (96.32,0.21) -- (96.62,0.20) -- (97.04,0.18) -- (97.40,0.16) -- (97.88,0.15) -- (98.13,0.14) -- (98.34,0.13) -- (98.60,0.12) -- (98.86,0.12) -- (99.22,0.11) -- (99.48,0.10) -- (99.73,0.09) -- (99.95,0.09) -- (100.24,0.08) -- (100.58,0.08) -- (100.80,0.07) -- (101.08,0.07) -- (101.41,0.06) -- (101.75,0.06) -- (102.08,0.05) -- (102.29,0.05) -- (102.57,0.04) -- (102.86,0.04) -- (103.10,0.04) -- (103.44,0.04) -- (103.82,0.03) -- (104.37,0.03) -- (104.62,0.03) -- (104.97,0.02) -- (105.26,0.02) -- (105.61,0.02) -- (105.88,0.02) -- (106.08,0.02) -- (106.28,0.02) -- (106.46,0.02) -- (106.83,0.01) -- (107.20,0.01) -- (107.55,0.01) -- (107.84,0.01) -- (108.01,0.01) -- (108.19,0.01) -- (108.54,0.01) -- (108.79,0.01) -- (109.05,0.01) -- (109.34,0.01) -- (109.60,0.01) -- (109.88,0.01) -- (110.01,0.01) -- (110.22,0.01) -- (110.43,0.01) -- (110.66,0.00) -- (110.92,0.00) -- (111.16,0.00) -- (111.39,0.00) -- (111.61,0.00) -- (111.86,0.00) -- (112.10,0.00) -- (112.36,0.00) -- (112.60,0.00) -- (112.78,0.00) -- (113.02,0.00) -- (113.30,0.00) -- (113.52,0.00) -- (113.71,0.00) -- (113.89,0.00) -- (114.17,0.00) -- (114.32,0.00) -- (114.61,0.00) -- (114.84,0.00) -- (115.03,0.00) -- (115.23,0.00) -- (115.46,0.00) -- (115.71,0.00) -- (115.90,0.00) -- (116.02,0.00) -- (116.20,0.00) -- (116.40,0.00) -- (116.57,0.00) -- (116.71,0.00) -- (116.92,0.00) -- (117.20,0.00) -- (117.32,0.00) -- (117.52,0.00) -- (117.70,0.00) -- (117.89,0.00) -- (118.05,0.00) -- (118.20,0.00) -- (118.44,0.00) -- (118.69,0.00) -- (118.90,0.00) -- (119.15,0.00) -- (119.39,0.00) -- (119.59,0.00) -- (119.78,0.00) -- (119.99,0.00) -- (120.15,0.00) -- (120.40,0.00) -- (120.59,0.00) -- (120.73,0.00) -- (120.91,0.00) -- (121.16,0.00) -- (121.39,0.00) -- (121.53,0.00) -- (121.71,0.00) -- (121.84,0.00) -- (122.05,0.00) -- (122.25,0.00) -- (122.46,0.00) -- (122.64,0.00) -- (122.84,0.00) -- (123.07,0.00) -- (123.33,0.00) -- (123.50,0.00) -- (123.69,0.00) -- (123.97,0.00) -- (124.17,0.00) -- (124.36,0.00) -- (124.61,0.00) -- (124.87,0.00) -- (125.08,0.00) -- (125.25,0.00) -- (125.48,0.00) -- (125.64,0.00) -- (125.77,0.00) -- (125.95,0.00) -- (126.18,0.00) -- (126.31,0.00) -- (126.54,0.00) -- (126.72,0.00) -- (126.93,0.00) -- (127.19,0.00) -- (127.33,0.00) -- (127.66,0.00) -- (128.03,0.00) -- (128.28,0.00) -- (128.48,0.00) -- (128.73,0.00) -- (128.99,0.00) -- (129.19,0.00) -- (129.44,0.00) -- (129.60,0.00) -- (129.86,0.00) -- (130.00,0.00) -- (130.13,0.00) -- (130.36,0.00) -- (130.53,0.00) -- (130.73,0.00) -- (130.86,0.00) -- (131.04,0.00) -- (131.29,0.00) -- (131.42,0.00) -- (131.76,0.00) -- (131.95,0.00) -- (132.11,0.00) -- (132.38,0.00) -- (132.61,0.00) -- (132.78,0.00) -- (133.08,0.00) -- (133.32,0.00) -- (133.52,0.00) -- (133.80,0.00) -- (134.01,0.00) -- (134.15,0.00) -- (134.38,0.00) -- (134.63,0.00) -- (134.80,0.00) -- (135.00,0.00) -- (135.27,0.00) -- (135.54,0.00) -- (135.84,0.00) -- (136.06,0.00) -- (136.35,0.00) -- (136.56,0.00) -- (136.89,0.00) -- (137.16,0.00) -- (137.35,0.00) -- (137.45,0.00) -- (137.80,0.00) -- (138.00,0.00) -- (138.20,0.00) -- (138.37,0.00) -- (138.60,0.00) -- (138.82,0.00) -- (139.13,0.00) -- (139.35,0.00) -- (139.58,0.00) -- (139.83,0.00) -- (140.07,0.00) -- (140.33,0.00) -- (140.57,0.00) -- (140.91,0.00) -- (141.24,0.00) -- (141.49,0.00) -- (141.81,0.00) -- (142.10,0.00) -- (142.38,0.00) -- (142.77,0.00) -- (143.02,0.00) -- (143.29,0.00) -- (143.59,0.00) -- (143.98,0.00) -- (144.28,0.00) -- (144.59,0.00) -- (144.93,0.00) -- (145.19,0.00) -- (145.39,0.00) -- (145.94,0.00) -- (146.28,0.00) -- (146.64,0.00) -- (146.98,0.00) -- (147.28,0.00) -- (147.57,0.00) -- (147.94,0.00) -- (148.36,0.00) -- (148.58,0.00) -- (149.00,0.00) -- (149.38,0.00) -- (149.94,0.00) -- (150.51,0.00) -- (150.96,0.00) -- (151.47,0.00) -- (151.85,0.00) -- (152.23,0.00) -- (152.79,0.00) -- (153.18,0.00) -- (153.62,0.00) -- (154.29,0.00) -- (154.93,0.00) -- (155.56,0.00) -- (156.27,0.00) -- (156.84,0.00) -- (157.49,0.00) -- (157.83,0.00) -- (158.71,0.00) -- (159.28,0.00) -- (159.91,0.00) -- (161.23,0.00) -- (162.64,0.00) -- (163.47,0.00) -- (164.69,0.00) -- (166.36,0.00) -- (167.42,0.00) -- (168.97,0.00) -- (170.43,0.00) -- (171.73,0.00) -- (173.20,0.00) -- (174.66,0.00) -- (176.26,0.00) -- (178.63,0.00) -- (183.13,0.00) -- (186.12,0.00) -- (195.13,0.00) -- (224.71,0.00) -- (224.71,0) -- cycle;
\fill[red!55!black,fill opacity=0.25] (5.86,0) -- (5.86,0.00) -- (9.36,0.00) -- (10.23,0.00) -- (11.61,0.00) -- (12.56,0.00) -- (14.04,0.00) -- (14.58,0.00) -- (15.70,0.00) -- (16.14,0.00) -- (17.36,0.01) -- (18.03,0.01) -- (18.83,0.01) -- (19.64,0.01) -- (20.47,0.01) -- (21.36,0.01) -- (22.09,0.01) -- (22.89,0.02) -- (23.38,0.02) -- (23.96,0.02) -- (24.66,0.02) -- (25.36,0.02) -- (25.81,0.03) -- (26.06,0.03) -- (26.47,0.03) -- (27.07,0.03) -- (27.61,0.03) -- (27.90,0.04) -- (28.37,0.04) -- (28.90,0.04) -- (29.28,0.04) -- (29.58,0.05) -- (29.97,0.05) -- (30.36,0.05) -- (30.79,0.06) -- (31.07,0.06) -- (31.28,0.06) -- (31.61,0.06) -- (31.98,0.07) -- (32.36,0.07) -- (32.83,0.08) -- (33.15,0.08) -- (33.43,0.08) -- (33.71,0.09) -- (33.90,0.09) -- (34.29,0.10) -- (34.69,0.10) -- (34.95,0.10) -- (35.20,0.11) -- (35.53,0.11) -- (35.75,0.12) -- (35.93,0.12) -- (36.27,0.13) -- (36.58,0.13) -- (36.86,0.14) -- (37.03,0.14) -- (37.25,0.15) -- (37.48,0.15) -- (37.67,0.16) -- (37.88,0.16) -- (38.06,0.16) -- (38.23,0.17) -- (38.46,0.17) -- (38.79,0.18) -- (39.19,0.19) -- (39.38,0.20) -- (39.66,0.21) -- (39.80,0.21) -- (40.01,0.22) -- (40.25,0.22) -- (40.51,0.23) -- (40.71,0.24) -- (40.99,0.25) -- (41.24,0.26) -- (41.43,0.26) -- (41.58,0.27) -- (41.95,0.28) -- (42.27,0.30) -- (42.61,0.31) -- (42.77,0.32) -- (43.01,0.33) -- (43.10,0.33) -- (43.35,0.34) -- (43.48,0.35) -- (43.79,0.36) -- (44.03,0.37) -- (44.37,0.39) -- (44.57,0.40) -- (44.74,0.41) -- (44.98,0.42) -- (45.21,0.44) -- (45.39,0.45) -- (45.73,0.47) -- (46.05,0.49) -- (46.32,0.50) -- (46.61,0.52) -- (46.84,0.54) -- (47.05,0.55) -- (47.21,0.57) -- (47.48,0.59) -- (47.74,0.60) -- (48.00,0.62) -- (48.16,0.64) -- (48.27,0.65) -- (48.59,0.67) -- (48.76,0.69) -- (49.02,0.71) -- (49.24,0.73) -- (49.52,0.76) -- (49.79,0.78) -- (50.02,0.80) -- (50.30,0.83) -- (50.69,0.87) -- (50.89,0.89) -- (51.15,0.92) -- (51.37,0.95) -- (51.66,0.98) -- (52.02,1.02) -- (52.23,1.05) -- (52.48,1.08) -- (52.71,1.11) -- (52.99,1.15) -- (53.26,1.18) -- (53.60,1.23) -- (53.96,1.28) -- (54.17,1.31) -- (54.44,1.35) -- (54.66,1.39) -- (55.10,1.46) -- (55.44,1.52) -- (55.84,1.59) -- (56.26,1.67) -- (56.44,1.70) -- (56.71,1.75) -- (57.00,1.81) -- (57.41,1.89) -- (57.62,1.94) -- (58.08,2.04) -- (58.57,2.15) -- (58.87,2.22) -- (59.29,2.32) -- (59.78,2.45) -- (60.13,2.54) -- (60.49,2.64) -- (60.96,2.77) -- (61.50,2.93) -- (61.97,3.07) -- (62.26,3.16) -- (62.63,3.28) -- (63.29,3.51) -- (63.88,3.72) -- (64.99,4.15) -- (66.01,4.58) -- (66.64,4.86) -- (67.02,5.04) -- (67.67,5.35) -- (68.45,5.75) -- (69.01,6.05) -- (69.53,6.34) -- (70.87,7.14) -- (71.61,7.61) -- (72.24,8.03) -- (72.73,8.37) -- (73.09,8.62) -- (73.68,9.06) -- (75.17,10.23) -- (75.78,10.74) -- (76.99,11.80) -- (77.62,12.38) -- (78.48,13.21) -- (79.10,13.83) -- (79.73,14.47) -- (80.58,15.39) -- (81.21,16.09) -- (82.17,17.19) -- (82.94,18.10) -- (84.13,19.57) -- (84.71,20.32) -- (85.41,21.25) -- (85.94,21.96) -- (86.85,23.20) -- (87.43,24.04) -- (88.10,25.00) -- (88.71,25.89) -- (89.14,26.53) -- (89.62,27.26) -- (90.29,28.28) -- (90.99,29.37) -- (91.36,29.97) -- (91.78,30.63) -- (92.35,31.53) -- (92.84,32.33) -- (93.31,33.10) -- (93.73,33.79) -- (94.05,34.32) -- (94.51,35.08) -- (94.95,35.82) -- (95.58,36.87) -- (96.32,38.12) -- (96.62,38.63) -- (97.04,39.34) -- (97.40,39.97) -- (97.88,40.77) -- (98.13,41.20) -- (98.34,41.55) -- (98.60,42.00) -- (98.86,42.44) -- (99.22,43.06) -- (99.48,43.49) -- (99.73,43.92) -- (99.95,44.30) -- (100.24,44.78) -- (100.58,45.36) -- (100.80,45.74) -- (101.08,46.21) -- (101.41,46.77) -- (101.75,47.34) -- (102.08,47.87) -- (102.29,48.23) -- (102.57,48.69) -- (102.86,49.16) -- (103.10,49.56) -- (103.44,50.10) -- (103.82,50.74) -- (104.37,51.61) -- (104.62,52.00) -- (104.97,52.56) -- (105.26,53.01) -- (105.61,53.56) -- (105.88,53.97) -- (106.08,54.27) -- (106.28,54.58) -- (106.46,54.84) -- (106.83,55.40) -- (107.20,55.94) -- (107.55,56.44) -- (107.84,56.86) -- (108.01,57.10) -- (108.19,57.36) -- (108.54,57.85) -- (108.79,58.19) -- (109.05,58.53) -- (109.34,58.92) -- (109.60,59.26) -- (109.88,59.62) -- (110.01,59.80) -- (110.22,60.06) -- (110.43,60.33) -- (110.66,60.61) -- (110.92,60.93) -- (111.16,61.22) -- (111.39,61.49) -- (111.61,61.74) -- (111.86,62.03) -- (112.10,62.29) -- (112.36,62.57) -- (112.60,62.84) -- (112.78,63.03) -- (113.02,63.28) -- (113.30,63.56) -- (113.52,63.78) -- (113.71,63.98) -- (113.89,64.15) -- (114.17,64.41) -- (114.32,64.54) -- (114.61,64.81) -- (114.84,65.01) -- (115.03,65.16) -- (115.23,65.33) -- (115.46,65.51) -- (115.71,65.71) -- (115.90,65.85) -- (116.02,65.95) -- (116.20,66.08) -- (116.40,66.22) -- (116.57,66.34) -- (116.71,66.43) -- (116.92,66.57) -- (117.20,66.74) -- (117.32,66.82) -- (117.52,66.94) -- (117.70,67.04) -- (117.89,67.14) -- (118.05,67.23) -- (118.20,67.31) -- (118.44,67.43) -- (118.69,67.55) -- (118.90,67.64) -- (119.15,67.74) -- (119.39,67.84) -- (119.59,67.91) -- (119.78,67.97) -- (119.99,68.04) -- (120.15,68.09) -- (120.40,68.16) -- (120.59,68.21) -- (120.73,68.24) -- (120.91,68.28) -- (121.16,68.33) -- (121.39,68.36) -- (121.53,68.38) -- (121.71,68.41) -- (121.84,68.42) -- (122.05,68.44) -- (122.25,68.45) -- (122.46,68.46) -- (122.64,68.46) -- (122.84,68.46) -- (123.07,68.45) -- (123.33,68.44) -- (123.50,68.42) -- (123.69,68.40) -- (123.97,68.37) -- (124.17,68.34) -- (124.36,68.30) -- (124.61,68.25) -- (124.87,68.19) -- (125.08,68.13) -- (125.25,68.08) -- (125.48,68.01) -- (125.64,67.96) -- (125.77,67.92) -- (125.95,67.85) -- (126.18,67.77) -- (126.31,67.71) -- (126.54,67.61) -- (126.72,67.53) -- (126.93,67.43) -- (127.19,67.30) -- (127.33,67.23) -- (127.66,67.05) -- (128.03,66.84) -- (128.28,66.68) -- (128.48,66.56) -- (128.73,66.39) -- (128.99,66.21) -- (129.19,66.07) -- (129.44,65.89) -- (129.60,65.76) -- (129.86,65.56) -- (130.00,65.45) -- (130.13,65.35) -- (130.36,65.15) -- (130.53,65.01) -- (130.73,64.83) -- (130.86,64.72) -- (131.04,64.56) -- (131.29,64.32) -- (131.42,64.20) -- (131.76,63.87) -- (131.95,63.70) -- (132.11,63.52) -- (132.38,63.26) -- (132.61,63.02) -- (132.78,62.84) -- (133.08,62.51) -- (133.32,62.25) -- (133.52,62.02) -- (133.80,61.70) -- (134.01,61.46) -- (134.15,61.29) -- (134.38,61.01) -- (134.63,60.71) -- (134.80,60.51) -- (135.00,60.26) -- (135.27,59.91) -- (135.54,59.57) -- (135.84,59.19) -- (136.06,58.90) -- (136.35,58.51) -- (136.56,58.22) -- (136.89,57.77) -- (137.16,57.39) -- (137.35,57.13) -- (137.45,56.98) -- (137.80,56.49) -- (138.00,56.19) -- (138.20,55.91) -- (138.37,55.66) -- (138.60,55.32) -- (138.82,54.99) -- (139.13,54.52) -- (139.35,54.19) -- (139.58,53.84) -- (139.83,53.45) -- (140.07,53.08) -- (140.33,52.68) -- (140.57,52.30) -- (140.91,51.77) -- (141.24,51.23) -- (141.49,50.83) -- (141.81,50.32) -- (142.10,49.85) -- (142.38,49.40) -- (142.77,48.75) -- (143.02,48.34) -- (143.29,47.90) -- (143.59,47.39) -- (143.98,46.75) -- (144.28,46.23) -- (144.59,45.72) -- (144.93,45.14) -- (145.19,44.69) -- (145.39,44.36) -- (145.94,43.44) -- (146.28,42.85) -- (146.64,42.25) -- (146.98,41.65) -- (147.28,41.13) -- (147.57,40.65) -- (147.94,40.01) -- (148.36,39.30) -- (148.58,38.94) -- (149.00,38.22) -- (149.38,37.57) -- (149.94,36.64) -- (150.51,35.67) -- (150.96,34.92) -- (151.47,34.10) -- (151.85,33.45) -- (152.23,32.83) -- (152.79,31.91) -- (153.18,31.30) -- (153.62,30.60) -- (154.29,29.54) -- (154.93,28.54) -- (155.56,27.56) -- (156.27,26.48) -- (156.84,25.65) -- (157.49,24.70) -- (157.83,24.20) -- (158.71,22.96) -- (159.28,22.19) -- (159.91,21.32) -- (161.23,19.60) -- (162.64,17.86) -- (163.47,16.88) -- (164.69,15.50) -- (166.36,13.74) -- (167.42,12.70) -- (168.97,11.28) -- (170.43,10.04) -- (171.73,9.04) -- (173.20,7.99) -- (174.66,7.04) -- (176.26,6.11) -- (178.63,4.91) -- (183.13,3.16) -- (186.12,2.31) -- (195.13,0.82) -- (224.71,0.01) -- (224.71,0) -- cycle;
\draw[black,line width=0.2pt] (5.86,0) rectangle (11.09,4.64);
\draw[black,line width=0.2pt] (11.09,0) rectangle (16.32,10.00);
\draw[black,line width=0.2pt] (16.32,0) rectangle (21.55,10.84);
\draw[black,line width=0.2pt] (21.55,0) rectangle (26.77,16.24);
\draw[black,line width=0.2pt] (26.77,0) rectangle (32.00,24.32);
\draw[black,line width=0.2pt] (32.00,0) rectangle (37.22,31.48);
\draw[black,line width=0.2pt] (37.22,0) rectangle (42.46,38.64);
\draw[black,line width=0.2pt] (42.46,0) rectangle (47.68,39.24);
\draw[black,line width=0.2pt] (47.68,0) rectangle (52.91,37.80);
\draw[black,line width=0.2pt] (52.91,0) rectangle (58.14,29.36);
\draw[black,line width=0.2pt] (58.14,0) rectangle (63.37,21.00);
\draw[black,line width=0.2pt] (63.37,0) rectangle (68.59,12.88);
\draw[black,line width=0.2pt] (68.59,0) rectangle (73.82,13.84);
\draw[black,line width=0.2pt] (73.82,0) rectangle (79.05,10.28);
\draw[black,line width=0.2pt] (79.05,0) rectangle (84.27,11.68);
\draw[black,line width=0.2pt] (84.27,0) rectangle (89.50,14.80);
\draw[black,line width=0.2pt] (89.50,0) rectangle (94.73,19.08);
\draw[black,line width=0.2pt] (94.73,0) rectangle (99.96,26.24);
\draw[black,line width=0.2pt] (99.96,0) rectangle (105.18,29.60);
\draw[black,line width=0.2pt] (105.18,0) rectangle (110.41,36.16);
\draw[black,line width=0.2pt] (110.41,0) rectangle (115.64,40.44);
\draw[black,line width=0.2pt] (115.64,0) rectangle (120.87,47.96);
\draw[black,line width=0.2pt] (120.87,0) rectangle (126.08,46.28);
\draw[black,line width=0.2pt] (126.08,0) rectangle (131.32,43.92);
\draw[black,line width=0.2pt] (131.32,0) rectangle (136.55,40.32);
\draw[black,line width=0.2pt] (136.55,0) rectangle (141.77,37.24);
\draw[black,line width=0.2pt] (141.77,0) rectangle (147.00,29.00);
\draw[black,line width=0.2pt] (147.00,0) rectangle (152.23,22.92);
\draw[black,line width=0.2pt] (152.23,0) rectangle (157.45,16.12);
\draw[black,line width=0.2pt] (157.45,0) rectangle (162.68,10.84);
\draw[black,line width=0.2pt] (162.68,0) rectangle (167.91,7.40);
\draw[black,line width=0.2pt] (167.91,0) rectangle (173.14,6.68);
\draw[black,line width=0.2pt] (173.14,0) rectangle (178.37,5.00);
\draw[black,line width=0.2pt] (178.37,0) rectangle (183.59,2.52);
\draw[black,line width=0.2pt] (183.59,0) rectangle (188.82,2.04);
\draw[black,line width=0.2pt] (188.82,0) rectangle (194.05,1.08);
\draw[black,line width=0.2pt] (194.05,0) rectangle (199.27,0.72);
\draw[black,line width=0.2pt] (199.27,0) rectangle (204.50,0.72);
\draw[black,line width=0.2pt] (204.50,0) rectangle (209.73,0.12);
\draw[black,line width=0.2pt] (209.73,0) rectangle (214.95,0.24);
\draw[black,line width=0.2pt] (214.95,0) rectangle (220.18,0.12);
\draw[black,line width=0.2pt] (220.18,0) rectangle (225.41,0.12);
\draw[black,dashed,line width=0.8pt,line join=round] (5.85,1.92) -- (9.02,3.16) -- (10.16,3.72) -- (11.26,4.32) -- (12.29,5.00) -- (13.86,6.12) -- (14.31,6.52) -- (15.16,7.20) -- (15.82,7.84) -- (16.49,8.44) -- (17.38,9.36) -- (17.98,10.00) -- (18.66,10.76) -- (19.49,11.76) -- (20.24,12.68) -- (21.08,13.76) -- (21.62,14.48) -- (22.24,15.32) -- (22.98,16.40) -- (23.41,17.00) -- (23.87,17.68) -- (24.60,18.76) -- (25.11,19.56) -- (25.69,20.40) -- (25.90,20.76) -- (26.19,21.20) -- (26.62,21.88) -- (27.23,22.84) -- (27.60,23.44) -- (27.91,23.92) -- (28.35,24.60) -- (28.80,25.32) -- (29.19,25.92) -- (29.53,26.44) -- (29.81,26.88) -- (30.17,27.48) -- (30.53,28.00) -- (30.85,28.48) -- (31.14,28.92) -- (31.44,29.36) -- (31.67,29.72) -- (32.11,30.36) -- (32.56,31.00) -- (32.88,31.44) -- (33.16,31.84) -- (33.42,32.20) -- (33.64,32.48) -- (33.89,32.80) -- (34.31,33.36) -- (34.68,33.80) -- (34.93,34.12) -- (35.15,34.36) -- (35.34,34.60) -- (35.68,35.00) -- (35.85,35.16) -- (36.13,35.48) -- (36.37,35.72) -- (36.66,36.04) -- (36.89,36.24) -- (37.07,36.44) -- (37.26,36.60) -- (37.49,36.80) -- (37.71,37.00) -- (37.95,37.20) -- (38.09,37.32) -- (38.31,37.48) -- (38.48,37.60) -- (38.81,37.84) -- (39.20,38.12) -- (39.37,38.24) -- (39.56,38.32) -- (39.79,38.48) -- (39.99,38.56) -- (40.23,38.68) -- (40.51,38.84) -- (40.77,38.92) -- (41.02,39.00) -- (41.27,39.12) -- (41.53,39.16) -- (41.93,39.24) -- (42.15,39.32) -- (42.47,39.32) -- (42.70,39.36) -- (42.95,39.36) -- (43.17,39.36) -- (43.38,39.36) -- (43.64,39.36) -- (43.94,39.32) -- (44.24,39.24) -- (44.48,39.20) -- (44.71,39.16) -- (44.98,39.08) -- (45.22,39.00) -- (45.46,38.88) -- (45.74,38.80) -- (46.06,38.64) -- (46.33,38.48) -- (46.60,38.36) -- (46.84,38.20) -- (47.06,38.08) -- (47.24,37.96) -- (47.51,37.76) -- (47.78,37.56) -- (48.05,37.36) -- (48.21,37.24) -- (48.49,37.00) -- (48.68,36.84) -- (48.95,36.60) -- (49.20,36.40) -- (49.51,36.08) -- (49.79,35.80) -- (50.02,35.56) -- (50.29,35.28) -- (50.65,34.88) -- (50.85,34.68) -- (51.14,34.36) -- (51.28,34.20) -- (51.49,33.96) -- (51.83,33.52) -- (52.18,33.12) -- (52.36,32.88) -- (52.61,32.56) -- (52.76,32.36) -- (53.06,32.00) -- (53.40,31.56) -- (53.67,31.16) -- (53.95,30.80) -- (54.17,30.52) -- (54.43,30.16) -- (54.62,29.88) -- (54.98,29.40) -- (55.35,28.88) -- (55.69,28.36) -- (55.94,28.04) -- (56.33,27.48) -- (56.60,27.08) -- (56.84,26.72) -- (57.29,26.08) -- (57.51,25.76) -- (57.87,25.28) -- (58.28,24.68) -- (58.60,24.24) -- (59.06,23.56) -- (59.29,23.24) -- (59.78,22.56) -- (60.10,22.12) -- (60.32,21.80) -- (60.76,21.20) -- (61.09,20.76) -- (61.60,20.12) -- (62.01,19.60) -- (62.28,19.24) -- (62.62,18.84) -- (63.15,18.16) -- (63.76,17.48) -- (64.20,16.96) -- (65.34,15.76) -- (66.19,14.92) -- (66.70,14.48) -- (67.17,14.08) -- (67.77,13.60) -- (68.44,13.08) -- (68.83,12.80) -- (69.42,12.44) -- (70.25,11.96) -- (71.31,11.44) -- (71.73,11.28) -- (72.37,11.08) -- (72.78,10.96) -- (73.20,10.84) -- (73.62,10.76) -- (75.08,10.60) -- (75.57,10.60) -- (76.50,10.64) -- (77.18,10.72) -- (77.75,10.80) -- (78.63,11.00) -- (79.19,11.16) -- (79.90,11.40) -- (80.68,11.72) -- (81.21,11.96) -- (82.10,12.40) -- (82.83,12.80) -- (83.64,13.28) -- (84.39,13.76) -- (85.06,14.20) -- (85.58,14.60) -- (86.25,15.08) -- (86.95,15.64) -- (87.44,16.04) -- (87.98,16.48) -- (88.53,16.96) -- (88.97,17.36) -- (89.48,17.80) -- (90.01,18.28) -- (90.55,18.80) -- (91.09,19.32) -- (91.50,19.72) -- (92.01,20.20) -- (92.46,20.64) -- (92.95,21.16) -- (93.30,21.52) -- (93.60,21.80) -- (93.99,22.24) -- (94.31,22.56) -- (94.82,23.08) -- (95.13,23.44) -- (95.69,24.00) -- (96.38,24.76) -- (96.70,25.08) -- (97.03,25.44) -- (97.39,25.84) -- (97.83,26.32) -- (98.06,26.60) -- (98.30,26.84) -- (98.53,27.08) -- (98.76,27.32) -- (99.14,27.76) -- (99.38,28.00) -- (99.62,28.28) -- (99.84,28.52) -- (100.09,28.80) -- (100.32,29.04) -- (100.61,29.36) -- (100.88,29.64) -- (101.17,29.96) -- (101.47,30.28) -- (101.80,30.64) -- (102.09,30.92) -- (102.29,31.16) -- (102.56,31.44) -- (102.86,31.76) -- (103.07,31.96) -- (103.43,32.36) -- (103.80,32.72) -- (104.25,33.20) -- (104.59,33.56) -- (104.93,33.88) -- (105.21,34.20) -- (105.51,34.48) -- (105.77,34.76) -- (106.00,34.96) -- (106.21,35.16) -- (106.42,35.36) -- (106.69,35.64) -- (107.13,36.04) -- (107.38,36.28) -- (107.67,36.56) -- (107.89,36.76) -- (108.10,36.96) -- (108.46,37.28) -- (108.76,37.52) -- (108.92,37.68) -- (109.25,37.96) -- (109.51,38.20) -- (109.76,38.40) -- (109.91,38.52) -- (110.14,38.72) -- (110.38,38.92) -- (110.64,39.12) -- (110.88,39.32) -- (111.15,39.52) -- (111.35,39.68) -- (111.58,39.84) -- (111.82,40.00) -- (112.04,40.16) -- (112.32,40.36) -- (112.51,40.52) -- (112.77,40.68) -- (113.06,40.88) -- (113.36,41.08) -- (113.55,41.20) -- (113.70,41.28) -- (113.95,41.44) -- (114.18,41.60) -- (114.47,41.76) -- (114.72,41.88) -- (114.96,42.04) -- (115.13,42.12) -- (115.36,42.24) -- (115.59,42.36) -- (115.82,42.48) -- (115.95,42.56) -- (116.18,42.64) -- (116.40,42.76) -- (116.62,42.84) -- (116.82,42.92) -- (117.10,43.04) -- (117.29,43.12) -- (117.54,43.20) -- (117.74,43.28) -- (117.94,43.36) -- (118.13,43.44) -- (118.38,43.52) -- (118.62,43.56) -- (118.88,43.64) -- (119.07,43.72) -- (119.29,43.76) -- (119.51,43.80) -- (119.74,43.88) -- (119.93,43.92) -- (120.10,43.96) -- (120.36,44.00) -- (120.62,44.04) -- (120.79,44.08) -- (121.00,44.08) -- (121.29,44.12) -- (121.50,44.16) -- (121.70,44.16) -- (121.83,44.16) -- (122.05,44.16) -- (122.28,44.20) -- (122.53,44.20) -- (122.75,44.20) -- (122.93,44.20) -- (123.26,44.16) -- (123.49,44.16) -- (123.69,44.16) -- (123.96,44.12) -- (124.16,44.12) -- (124.35,44.08) -- (124.63,44.04) -- (124.91,44.00) -- (125.12,43.96) -- (125.28,43.92) -- (125.49,43.92) -- (125.66,43.84) -- (125.84,43.84) -- (126.01,43.80) -- (126.24,43.72) -- (126.41,43.68) -- (126.65,43.60) -- (126.85,43.56) -- (127.05,43.48) -- (127.30,43.40) -- (127.63,43.28) -- (127.83,43.20) -- (128.16,43.08) -- (128.36,43.00) -- (128.60,42.92) -- (128.88,42.80) -- (129.15,42.68) -- (129.36,42.56) -- (129.55,42.48) -- (129.73,42.40) -- (129.96,42.28) -- (130.14,42.16) -- (130.38,42.04) -- (130.53,41.96) -- (130.74,41.84) -- (130.94,41.72) -- (131.12,41.64) -- (131.35,41.48) -- (131.63,41.32) -- (131.88,41.16) -- (132.06,41.04) -- (132.26,40.92) -- (132.54,40.72) -- (132.74,40.60) -- (132.95,40.44) -- (133.18,40.28) -- (133.40,40.12) -- (133.65,39.92) -- (133.91,39.72) -- (134.07,39.64) -- (134.30,39.44) -- (134.62,39.20) -- (134.77,39.08) -- (134.96,38.92) -- (135.26,38.68) -- (135.53,38.48) -- (135.80,38.24) -- (135.94,38.12) -- (136.24,37.84) -- (136.47,37.64) -- (136.70,37.44) -- (136.95,37.24) -- (137.22,37.00) -- (137.36,36.84) -- (137.61,36.64) -- (137.85,36.40) -- (138.04,36.24) -- (138.26,36.04) -- (138.49,35.80) -- (138.73,35.60) -- (138.99,35.32) -- (139.23,35.08) -- (139.40,34.92) -- (139.66,34.68) -- (139.91,34.44) -- (140.21,34.12) -- (140.40,33.92) -- (140.69,33.64) -- (141.05,33.24) -- (141.26,33.04) -- (141.59,32.72) -- (141.81,32.48) -- (142.10,32.16) -- (142.46,31.80) -- (142.80,31.40) -- (143.01,31.20) -- (143.26,30.92) -- (143.51,30.68) -- (143.89,30.28) -- (144.18,29.96) -- (144.47,29.64) -- (144.65,29.44) -- (145.02,29.04) -- (145.29,28.72) -- (145.56,28.44) -- (146.03,27.92) -- (146.39,27.52) -- (146.62,27.28) -- (146.98,26.88) -- (147.26,26.56) -- (147.48,26.32) -- (147.86,25.92) -- (148.27,25.48) -- (148.50,25.20) -- (148.90,24.76) -- (149.22,24.44) -- (149.57,24.04) -- (150.14,23.44) -- (150.63,22.88) -- (151.15,22.32) -- (151.56,21.88) -- (151.84,21.60) -- (152.19,21.24) -- (152.57,20.84) -- (153.09,20.28) -- (153.41,19.96) -- (153.90,19.44) -- (154.47,18.88) -- (155.07,18.28) -- (155.55,17.80) -- (156.17,17.20) -- (156.68,16.68) -- (157.37,16.04) -- (157.70,15.72) -- (158.46,15.04) -- (158.90,14.64) -- (159.53,14.08) -- (159.99,13.68) -- (161.22,12.64) -- (162.57,11.56) -- (163.40,10.92) -- (164.04,10.48) -- (165.45,9.48) -- (166.74,8.60) -- (167.76,8.00) -- (168.96,7.28) -- (170.35,6.52) -- (171.36,6.00) -- (172.47,5.48) -- (173.97,4.80) -- (175.45,4.24) -- (177.38,3.56) -- (179.87,2.80) -- (183.22,2.00) -- (185.91,1.52) -- (193.76,0.64) -- (203.09,0.20) -- (224.70,-0.00);
\draw[line width=0.4pt] (0,120.0)--(0,0)--(230.0,0);
\draw[line width=0.4pt] (0,0.0)--(-2,0.0) node[left=0.5pt]{0};
\draw[line width=0.4pt] (0,40.0)--(-2,40.0) node[left=0.5pt]{.01};
\draw[line width=0.4pt] (0,80.0)--(-2,80.0) node[left=0.5pt]{.02};
\draw[line width=0.4pt] (0,120.0)--(-2,120.0) node[left=0.5pt]{.03};
\draw[line width=0.4pt] (5.2,0)--(5.2,-2) node[below=0.5pt]{50};
\draw[line width=0.4pt] (57.5,0)--(57.5,-2) node[below=0.5pt]{100};
\draw[line width=0.4pt] (109.8,0)--(109.8,-2) node[below=0.5pt]{150};
\draw[line width=0.4pt] (162.0,0)--(162.0,-2) node[below=0.5pt]{200};
\draw[line width=0.4pt] (214.3,0)--(214.3,-2) node[below=0.5pt]{250};
\node at (115.0,-22) {low mode estimate (Hz)};
\node[rotate=90] at (-30,60.0) {Density};
\node[anchor=south,blue!45!black] at (42.9,114.0) {Two-mode};
\node[anchor=south,red!55!black] at (122.3,74.0) {One-mode};
\draw[black,line width=0.4pt] (23,-43.0) rectangle (33,-37.0); \node[anchor=west] at (36,-40.0) {Histogram of estimates};
\draw[black,dashed,line width=0.8pt] (133,-40.0)--(145,-40.0); \node[anchor=west] at (148,-40.0) {Predicted density};
\end{tikzpicture}

%% file: figures/tikz/fig04.tex
\begin{tikzpicture}[x=1pt,y=1pt,font=\fontsize{8}{9}\selectfont, line cap=butt]
\node[anchor=south] at (75.0,121.0) {Two-mode};
\draw[gray!25,line width=0.3pt] (0.0,0.0)--(150.0,0.0);
\draw[gray!25,line width=0.3pt] (0.0,28.1)--(150.0,28.1);
\draw[gray!25,line width=0.3pt] (0.0,56.2)--(150.0,56.2);
\draw[gray!25,line width=0.3pt] (0.0,84.3)--(150.0,84.3);
\draw[gray!25,line width=0.3pt] (0.0,112.4)--(150.0,112.4);
\fill[blue!45!black,fill opacity=0.45] (19.35,0.00) rectangle (20.85,0.17);
\fill[blue!45!black,fill opacity=0.45] (20.85,0.00) rectangle (22.33,0.28);
\fill[blue!45!black,fill opacity=0.45] (22.33,0.00) rectangle (23.83,0.45);
\fill[blue!45!black,fill opacity=0.45] (23.83,0.00) rectangle (25.33,0.62);
\fill[blue!45!black,fill opacity=0.45] (25.33,0.00) rectangle (26.83,0.84);
\fill[blue!45!black,fill opacity=0.45] (26.83,0.00) rectangle (28.34,1.12);
\fill[blue!45!black,fill opacity=0.45] (28.34,0.00) rectangle (29.84,1.52);
\fill[blue!45!black,fill opacity=0.45] (29.84,0.00) rectangle (31.34,1.85);
\fill[blue!45!black,fill opacity=0.45] (31.34,0.00) rectangle (32.84,2.98);
\fill[blue!45!black,fill opacity=0.45] (32.84,0.00) rectangle (34.34,3.37);
\fill[blue!45!black,fill opacity=0.45] (34.34,0.00) rectangle (35.84,4.72);
\fill[blue!45!black,fill opacity=0.45] (35.84,0.00) rectangle (37.34,6.24);
\fill[blue!45!black,fill opacity=0.45] (37.34,0.00) rectangle (38.84,7.47);
\fill[blue!45!black,fill opacity=0.45] (38.84,0.00) rectangle (40.34,8.37);
\fill[blue!45!black,fill opacity=0.45] (40.34,0.00) rectangle (41.84,9.10);
\fill[blue!45!black,fill opacity=0.45] (41.84,0.00) rectangle (43.34,8.37);
\fill[blue!45!black,fill opacity=0.45] (43.34,0.00) rectangle (44.84,7.87);
\fill[blue!45!black,fill opacity=0.45] (44.84,0.00) rectangle (46.34,6.97);
\fill[blue!45!black,fill opacity=0.45] (46.34,0.00) rectangle (47.84,5.62);
\fill[blue!45!black,fill opacity=0.45] (47.84,0.00) rectangle (49.34,4.33);
\fill[blue!45!black,fill opacity=0.45] (49.34,0.00) rectangle (50.84,3.88);
\fill[blue!45!black,fill opacity=0.45] (50.84,0.00) rectangle (52.34,3.48);
\fill[blue!45!black,fill opacity=0.45] (52.34,0.00) rectangle (53.84,4.50);
\fill[blue!45!black,fill opacity=0.45] (53.84,0.00) rectangle (55.34,6.46);
\fill[blue!45!black,fill opacity=0.45] (55.34,0.00) rectangle (56.84,9.83);
\fill[blue!45!black,fill opacity=0.45] (56.84,0.00) rectangle (58.34,16.58);
\fill[blue!45!black,fill opacity=0.45] (58.34,0.00) rectangle (59.84,26.58);
\fill[blue!45!black,fill opacity=0.45] (59.84,0.00) rectangle (61.34,39.84);
\fill[blue!45!black,fill opacity=0.45] (61.34,0.00) rectangle (62.84,54.73);
\fill[blue!45!black,fill opacity=0.45] (62.84,0.00) rectangle (64.34,70.58);
\fill[blue!45!black,fill opacity=0.45] (64.34,0.00) rectangle (65.84,80.52);
\fill[blue!45!black,fill opacity=0.45] (65.84,0.00) rectangle (67.34,86.14);
\fill[blue!45!black,fill opacity=0.45] (67.34,0.00) rectangle (68.84,81.42);
\fill[blue!45!black,fill opacity=0.45] (68.84,0.00) rectangle (70.34,74.85);
\fill[blue!45!black,fill opacity=0.45] (70.34,0.00) rectangle (71.84,67.88);
\fill[blue!45!black,fill opacity=0.45] (71.84,0.00) rectangle (73.34,58.72);
\fill[blue!45!black,fill opacity=0.45] (73.34,0.00) rectangle (74.84,50.40);
\fill[blue!45!black,fill opacity=0.45] (74.84,0.00) rectangle (76.34,42.93);
\fill[blue!45!black,fill opacity=0.45] (76.34,0.00) rectangle (77.84,37.76);
\fill[blue!45!black,fill opacity=0.45] (77.84,0.00) rectangle (79.34,32.70);
\fill[blue!45!black,fill opacity=0.45] (79.34,0.00) rectangle (80.84,27.36);
\fill[blue!45!black,fill opacity=0.45] (80.84,0.00) rectangle (82.34,23.38);
\fill[blue!45!black,fill opacity=0.45] (82.34,0.00) rectangle (83.84,20.45);
\fill[blue!45!black,fill opacity=0.45] (83.84,0.00) rectangle (85.34,17.31);
\fill[blue!45!black,fill opacity=0.45] (85.34,0.00) rectangle (86.84,14.72);
\fill[blue!45!black,fill opacity=0.45] (86.84,0.00) rectangle (88.34,12.70);
\fill[blue!45!black,fill opacity=0.45] (88.34,0.00) rectangle (89.84,11.13);
\fill[blue!45!black,fill opacity=0.45] (89.84,0.00) rectangle (91.34,9.55);
\fill[blue!45!black,fill opacity=0.45] (91.34,0.00) rectangle (92.84,8.43);
\fill[blue!45!black,fill opacity=0.45] (92.84,0.00) rectangle (94.34,6.91);
\fill[blue!45!black,fill opacity=0.45] (94.34,0.00) rectangle (95.84,5.79);
\fill[blue!45!black,fill opacity=0.45] (95.84,0.00) rectangle (97.34,4.83);
\fill[blue!45!black,fill opacity=0.45] (97.34,0.00) rectangle (98.84,4.44);
\fill[blue!45!black,fill opacity=0.45] (98.84,0.00) rectangle (100.34,3.82);
\fill[blue!45!black,fill opacity=0.45] (100.34,0.00) rectangle (101.84,3.32);
\fill[blue!45!black,fill opacity=0.45] (101.84,0.00) rectangle (103.34,2.70);
\fill[blue!45!black,fill opacity=0.45] (103.34,0.00) rectangle (104.84,2.19);
\fill[blue!45!black,fill opacity=0.45] (104.84,0.00) rectangle (106.34,1.85);
\fill[blue!45!black,fill opacity=0.45] (106.34,0.00) rectangle (107.84,1.63);
\fill[blue!45!black,fill opacity=0.45] (107.84,0.00) rectangle (109.34,1.40);
\fill[blue!45!black,fill opacity=0.45] (109.34,0.00) rectangle (110.84,1.07);
\fill[blue!45!black,fill opacity=0.45] (110.84,0.00) rectangle (112.34,0.96);
\fill[blue!45!black,fill opacity=0.45] (112.34,0.00) rectangle (113.84,0.90);
\fill[blue!45!black,fill opacity=0.45] (113.84,0.00) rectangle (115.34,0.73);
\fill[blue!45!black,fill opacity=0.45] (115.34,0.00) rectangle (116.84,0.62);
\fill[blue!45!black,fill opacity=0.45] (116.84,0.00) rectangle (118.34,0.62);
\fill[blue!45!black,fill opacity=0.45] (118.34,0.00) rectangle (119.84,0.45);
\fill[blue!45!black,fill opacity=0.45] (119.84,0.00) rectangle (121.34,0.51);
\fill[blue!45!black,fill opacity=0.45] (121.34,0.00) rectangle (122.84,0.39);
\fill[blue!45!black,fill opacity=0.45] (122.84,0.00) rectangle (124.34,0.28);
\fill[blue!45!black,fill opacity=0.45] (124.34,0.00) rectangle (125.84,0.22);
\fill[blue!45!black,fill opacity=0.45] (125.84,0.00) rectangle (127.34,0.22);
\fill[blue!45!black,fill opacity=0.45] (127.34,0.00) rectangle (128.84,0.22);
\draw[line width=0.4pt] (0.0,118.0)--(0.0,0)--(150.0,0);
\draw[line width=0.4pt] (0.0,0.0)--(-2.0,0.0) node[left=0.5pt]{0};
\draw[line width=0.4pt] (0.0,28.1)--(-2.0,28.1) node[left=0.5pt]{.005};
\draw[line width=0.4pt] (0.0,56.2)--(-2.0,56.2) node[left=0.5pt]{.01};
\draw[line width=0.4pt] (0.0,84.3)--(-2.0,84.3) node[left=0.5pt]{.015};
\draw[line width=0.4pt] (0.0,112.4)--(-2.0,112.4) node[left=0.5pt]{.02};
\draw[line width=0.4pt] (9.0,0)--(9.0,-2) node[below=0.5pt]{$-$200};
\draw[line width=0.4pt] (69.0,0)--(69.0,-2) node[below=0.5pt]{0};
\draw[line width=0.4pt] (129.0,0)--(129.0,-2) node[below=0.5pt]{200};
\node at (75.0,-22) {within-greeting frequency (Hz)};
\node[anchor=south] at (275.0,121.0) {One-mode};
\draw[gray!25,line width=0.3pt] (200.0,0.0)--(350.0,0.0);
\draw[gray!25,line width=0.3pt] (200.0,28.1)--(350.0,28.1);
\draw[gray!25,line width=0.3pt] (200.0,56.2)--(350.0,56.2);
\draw[gray!25,line width=0.3pt] (200.0,84.3)--(350.0,84.3);
\draw[gray!25,line width=0.3pt] (200.0,112.4)--(350.0,112.4);
\fill[red!55!black,fill opacity=0.45] (224.99,0.00) rectangle (226.49,0.17);
\fill[red!55!black,fill opacity=0.45] (226.49,0.00) rectangle (227.99,0.17);
\fill[red!55!black,fill opacity=0.45] (227.99,0.00) rectangle (229.49,0.17);
\fill[red!55!black,fill opacity=0.45] (229.49,0.00) rectangle (230.99,0.28);
\fill[red!55!black,fill opacity=0.45] (230.99,0.00) rectangle (232.49,0.39);
\fill[red!55!black,fill opacity=0.45] (232.49,0.00) rectangle (233.99,0.45);
\fill[red!55!black,fill opacity=0.45] (233.99,0.00) rectangle (235.49,0.67);
\fill[red!55!black,fill opacity=0.45] (235.49,0.00) rectangle (236.99,0.67);
\fill[red!55!black,fill opacity=0.45] (236.99,0.00) rectangle (238.49,0.79);
\fill[red!55!black,fill opacity=0.45] (238.49,0.00) rectangle (239.99,0.67);
\fill[red!55!black,fill opacity=0.45] (239.99,0.00) rectangle (241.49,0.73);
\fill[red!55!black,fill opacity=0.45] (241.49,0.00) rectangle (242.99,0.79);
\fill[red!55!black,fill opacity=0.45] (242.99,0.00) rectangle (244.49,0.96);
\fill[red!55!black,fill opacity=0.45] (244.49,0.00) rectangle (245.99,1.01);
\fill[red!55!black,fill opacity=0.45] (245.99,0.00) rectangle (247.49,1.35);
\fill[red!55!black,fill opacity=0.45] (247.49,0.00) rectangle (248.99,1.80);
\fill[red!55!black,fill opacity=0.45] (248.99,0.00) rectangle (250.49,2.87);
\fill[red!55!black,fill opacity=0.45] (250.49,0.00) rectangle (251.99,4.50);
\fill[red!55!black,fill opacity=0.45] (251.99,0.00) rectangle (253.49,7.70);
\fill[red!55!black,fill opacity=0.45] (253.49,0.00) rectangle (254.99,12.25);
\fill[red!55!black,fill opacity=0.45] (254.99,0.00) rectangle (256.49,18.99);
\fill[red!55!black,fill opacity=0.45] (256.49,0.00) rectangle (257.99,29.67);
\fill[red!55!black,fill opacity=0.45] (257.99,0.00) rectangle (259.49,44.50);
\fill[red!55!black,fill opacity=0.45] (259.49,0.00) rectangle (260.99,61.92);
\fill[red!55!black,fill opacity=0.45] (260.99,0.00) rectangle (262.49,79.28);
\fill[red!55!black,fill opacity=0.45] (262.49,0.00) rectangle (263.99,92.21);
\fill[red!55!black,fill opacity=0.45] (263.99,0.00) rectangle (265.49,98.67);
\fill[red!55!black,fill opacity=0.45] (265.49,0.00) rectangle (266.99,93.78);
\fill[red!55!black,fill opacity=0.45] (266.99,0.00) rectangle (268.49,81.98);
\fill[red!55!black,fill opacity=0.45] (268.49,0.00) rectangle (269.99,69.34);
\fill[red!55!black,fill opacity=0.45] (269.99,0.00) rectangle (271.49,59.17);
\fill[red!55!black,fill opacity=0.45] (271.49,0.00) rectangle (272.99,50.57);
\fill[red!55!black,fill opacity=0.45] (272.99,0.00) rectangle (274.49,43.94);
\fill[red!55!black,fill opacity=0.45] (274.49,0.00) rectangle (275.99,37.03);
\fill[red!55!black,fill opacity=0.45] (275.99,0.00) rectangle (277.49,31.30);
\fill[red!55!black,fill opacity=0.45] (277.49,0.00) rectangle (278.99,27.20);
\fill[red!55!black,fill opacity=0.45] (278.99,0.00) rectangle (280.49,23.60);
\fill[red!55!black,fill opacity=0.45] (280.49,0.00) rectangle (281.99,19.89);
\fill[red!55!black,fill opacity=0.45] (281.99,0.00) rectangle (283.49,16.91);
\fill[red!55!black,fill opacity=0.45] (283.49,0.00) rectangle (284.99,14.44);
\fill[red!55!black,fill opacity=0.45] (284.99,0.00) rectangle (286.49,12.31);
\fill[red!55!black,fill opacity=0.45] (286.49,0.00) rectangle (287.99,10.40);
\fill[red!55!black,fill opacity=0.45] (287.99,0.00) rectangle (289.49,9.16);
\fill[red!55!black,fill opacity=0.45] (289.49,0.00) rectangle (290.99,7.75);
\fill[red!55!black,fill opacity=0.45] (290.99,0.00) rectangle (292.49,6.69);
\fill[red!55!black,fill opacity=0.45] (292.49,0.00) rectangle (293.99,5.79);
\fill[red!55!black,fill opacity=0.45] (293.99,0.00) rectangle (295.49,5.06);
\fill[red!55!black,fill opacity=0.45] (295.49,0.00) rectangle (296.99,4.33);
\fill[red!55!black,fill opacity=0.45] (296.99,0.00) rectangle (298.49,3.99);
\fill[red!55!black,fill opacity=0.45] (298.49,0.00) rectangle (299.99,3.54);
\fill[red!55!black,fill opacity=0.45] (299.99,0.00) rectangle (301.49,3.03);
\fill[red!55!black,fill opacity=0.45] (301.49,0.00) rectangle (302.99,2.58);
\fill[red!55!black,fill opacity=0.45] (302.99,0.00) rectangle (304.49,2.30);
\fill[red!55!black,fill opacity=0.45] (304.49,0.00) rectangle (305.99,1.97);
\fill[red!55!black,fill opacity=0.45] (305.99,0.00) rectangle (307.49,1.69);
\fill[red!55!black,fill opacity=0.45] (307.49,0.00) rectangle (308.99,1.46);
\fill[red!55!black,fill opacity=0.45] (308.99,0.00) rectangle (310.49,1.18);
\fill[red!55!black,fill opacity=0.45] (310.49,0.00) rectangle (311.99,1.12);
\fill[red!55!black,fill opacity=0.45] (311.99,0.00) rectangle (313.49,1.01);
\fill[red!55!black,fill opacity=0.45] (313.49,0.00) rectangle (314.99,0.84);
\fill[red!55!black,fill opacity=0.45] (314.99,0.00) rectangle (316.49,0.79);
\fill[red!55!black,fill opacity=0.45] (316.49,0.00) rectangle (317.99,0.62);
\fill[red!55!black,fill opacity=0.45] (317.99,0.00) rectangle (319.49,0.56);
\fill[red!55!black,fill opacity=0.45] (319.49,0.00) rectangle (320.99,0.56);
\fill[red!55!black,fill opacity=0.45] (320.99,0.00) rectangle (322.49,0.45);
\fill[red!55!black,fill opacity=0.45] (322.49,0.00) rectangle (323.99,0.39);
\fill[red!55!black,fill opacity=0.45] (323.99,0.00) rectangle (325.49,0.28);
\fill[red!55!black,fill opacity=0.45] (325.49,0.00) rectangle (326.99,0.28);
\fill[red!55!black,fill opacity=0.45] (326.99,0.00) rectangle (328.49,0.22);
\fill[red!55!black,fill opacity=0.45] (328.49,0.00) rectangle (329.99,0.17);
\fill[red!55!black,fill opacity=0.45] (329.99,0.00) rectangle (331.49,0.17);
\draw[line width=0.4pt] (200.0,118.0)--(200.0,0)--(350.0,0);
\draw[line width=0.4pt] (200.0,0.0)--(198.0,0.0) node[left=0.5pt]{0};
\draw[line width=0.4pt] (200.0,28.1)--(198.0,28.1) node[left=0.5pt]{.005};
\draw[line width=0.4pt] (200.0,56.2)--(198.0,56.2) node[left=0.5pt]{.01};
\draw[line width=0.4pt] (200.0,84.3)--(198.0,84.3) node[left=0.5pt]{.015};
\draw[line width=0.4pt] (200.0,112.4)--(198.0,112.4) node[left=0.5pt]{.02};
\draw[line width=0.4pt] (209.0,0)--(209.0,-2) node[below=0.5pt]{$-$200};
\draw[line width=0.4pt] (269.0,0)--(269.0,-2) node[below=0.5pt]{0};
\draw[line width=0.4pt] (329.0,0)--(329.0,-2) node[below=0.5pt]{200};
\node at (275.0,-22) {within-greeting frequency (Hz)};
\node[rotate=90] at (-30,59.0) {Density};
\end{tikzpicture}

%% file: figures/tikz/fig05.tex
\begin{tikzpicture}[x=1pt,y=1pt,font=\fontsize{8}{9}\selectfont, line cap=butt]
\node[anchor=east] at (-3,-6.0) {Litigation};
\draw[line width=0.9pt,red!55!black] (82.49,-6.0)--(96.04,-6.0);
\draw[line width=0.5pt,red!55!black] (82.49,-8.0)--(82.49,-4.0) (96.04,-8.0)--(96.04,-4.0);
\fill[black] (89.25,-6.0) circle (1.2);
\node[anchor=east] at (-3,-18.0) {Other};
\draw[line width=0.9pt,red!55!black] (86.03,-18.0)--(98.56,-18.0);
\draw[line width=0.5pt,red!55!black] (86.03,-20.0)--(86.03,-16.0) (98.56,-20.0)--(98.56,-16.0);
\fill[black] (92.30,-18.0) circle (1.2);
\node[anchor=east,font=\itshape\fontsize{8}{9}\selectfont] at (-70,-12.0) {Practice Area};
\draw[gray!45,line width=0.3pt] (-118,-24.0)--(140.0,-24.0);
\node[anchor=east] at (-3,-30.0) {Partner};
\draw[line width=0.9pt,red!55!black] (64.05,-30.0)--(78.26,-30.0);
\draw[line width=0.5pt,red!55!black] (64.05,-32.0)--(64.05,-28.0) (78.26,-32.0)--(78.26,-28.0);
\fill[black] (71.16,-30.0) circle (1.2);
\node[anchor=east] at (-3,-42.0) {Counsel/Other};
\draw[line width=0.9pt,red!55!black] (66.05,-42.0)--(85.82,-42.0);
\draw[line width=0.5pt,red!55!black] (66.05,-44.0)--(66.05,-40.0) (85.82,-44.0)--(85.82,-40.0);
\fill[black] (75.92,-42.0) circle (1.2);
\node[anchor=east] at (-3,-54.0) {Associate};
\draw[line width=0.9pt,red!55!black] (110.42,-54.0)--(123.90,-54.0);
\draw[line width=0.5pt,red!55!black] (110.42,-56.0)--(110.42,-52.0) (123.90,-56.0)--(123.90,-52.0);
\fill[black] (117.14,-54.0) circle (1.2);
\node[anchor=east,font=\itshape\fontsize{8}{9}\selectfont] at (-70,-42.0) {Lawyer Title};
\draw[gray!45,line width=0.3pt] (-118,-60.0)--(140.0,-60.0);
\node[anchor=east] at (-3,-66.0) {Top Ranked};
\draw[line width=0.9pt,red!55!black] (89.63,-66.0)--(102.06,-66.0);
\draw[line width=0.5pt,red!55!black] (89.63,-68.0)--(89.63,-64.0) (102.06,-68.0)--(102.06,-64.0);
\fill[black] (95.83,-66.0) circle (1.2);
\node[anchor=east] at (-3,-78.0) {Bottom Ranked};
\draw[line width=0.9pt,red!55!black] (77.98,-78.0)--(91.63,-78.0);
\draw[line width=0.5pt,red!55!black] (77.98,-80.0)--(77.98,-76.0) (91.63,-80.0)--(91.63,-76.0);
\fill[black] (84.80,-78.0) circle (1.2);
\node[anchor=east,font=\itshape\fontsize{8}{9}\selectfont] at (-70,-72.0) {Vault Law 100};
\draw[gray!45,line width=0.3pt] (-118,-84.0)--(140.0,-84.0);
\node[anchor=east] at (-3,-90.0) {Top Ranked};
\draw[line width=0.9pt,red!55!black] (89.25,-90.0)--(101.89,-90.0);
\draw[line width=0.5pt,red!55!black] (89.25,-92.0)--(89.25,-88.0) (101.89,-92.0)--(101.89,-88.0);
\fill[black] (95.58,-90.0) circle (1.2);
\node[anchor=east] at (-3,-102.0) {Bottom Ranked};
\draw[line width=0.9pt,red!55!black] (78.12,-102.0)--(91.91,-102.0);
\draw[line width=0.5pt,red!55!black] (78.12,-104.0)--(78.12,-100.0) (91.91,-104.0)--(91.91,-100.0);
\fill[black] (85.02,-102.0) circle (1.2);
\node[anchor=east,font=\itshape\fontsize{8}{9}\selectfont] at (-70,-96.0) {Women in Law};
\draw[gray!45,line width=0.3pt] (-118,-108.0)--(140.0,-108.0);
\node[anchor=east] at (-3,-114.0) {Above Median};
\draw[line width=0.9pt,red!55!black] (86.34,-114.0)--(98.73,-114.0);
\draw[line width=0.5pt,red!55!black] (86.34,-116.0)--(86.34,-112.0) (98.73,-116.0)--(98.73,-112.0);
\fill[black] (92.54,-114.0) circle (1.2);
\node[anchor=east] at (-3,-126.0) {Below Median};
\draw[line width=0.9pt,red!55!black] (81.93,-126.0)--(95.65,-126.0);
\draw[line width=0.5pt,red!55!black] (81.93,-128.0)--(81.93,-124.0) (95.65,-128.0)--(95.65,-124.0);
\fill[black] (88.80,-126.0) circle (1.2);
\node[anchor=east,font=\itshape\fontsize{8}{9}\selectfont] at (-70,-120.0) {Law Firm Age};
\draw[line width=0.4pt] (0.00,-132.0)--(140.00,-132.0);
\draw[line width=0.4pt] (0.00,-132.0)--(0.00,-134.0) node[below=0.5pt]{.1};
\draw[line width=0.4pt] (35.00,-132.0)--(35.00,-134.0) node[below=0.5pt]{.2};
\draw[line width=0.4pt] (70.00,-132.0)--(70.00,-134.0) node[below=0.5pt]{.3};
\draw[line width=0.4pt] (105.00,-132.0)--(105.00,-134.0) node[below=0.5pt]{.4};
\draw[line width=0.4pt] (140.00,-132.0)--(140.00,-134.0) node[below=0.5pt]{.5};
\node at (70.00,-153.0) {Fraction of Sample};
\fill[black] (0.00,-168.0) circle (1.2); \node[anchor=west] at (4.00,-168.0) {Estimate};
\draw[line width=0.9pt,red!55!black] (55.00,-168.0)--(67.00,-168.0); \node[anchor=west] at (71.00,-168.0) {95\% confidence intervals};
\end{tikzpicture}

%% file: figures/tikz/fig06.tex
\begin{tikzpicture}[x=1pt,y=1pt,font=\fontsize{8}{9}\selectfont, line cap=butt]
\node[anchor=east] at (-3,-6.0) {Partner};
\draw[line width=0.9pt,red!55!black] (75.39,-6.0)--(124.35,-6.0);
\draw[line width=0.5pt,red!55!black] (75.39,-8.0)--(75.39,-4.0) (124.35,-8.0)--(124.35,-4.0);
\fill[black] (99.89,-6.0) circle (1.2);
\node[anchor=east] at (-3,-18.0) {Counsel/Other};
\draw[line width=0.9pt,red!55!black] (80.88,-18.0)--(139.09,-18.0);
\draw[line width=0.5pt,red!55!black] (80.88,-20.0)--(80.88,-16.0) (139.09,-20.0)--(139.09,-16.0);
\fill[black] (110.01,-18.0) circle (1.2);
\node[anchor=east,font=\itshape\fontsize{8}{9}\selectfont] at (-70,-12.0) {Promotions};
\draw[gray!45,line width=0.3pt] (-118,-24.0)--(140.0,-24.0);
\node[anchor=east] at (-3,-30.0) {Former Firm};
\draw[line width=0.9pt,red!55!black] (59.33,-30.0)--(107.31,-30.0);
\draw[line width=0.5pt,red!55!black] (59.33,-32.0)--(59.33,-28.0) (107.31,-32.0)--(107.31,-28.0);
\fill[black] (83.33,-30.0) circle (1.2);
\node[anchor=east] at (-3,-42.0) {Current Firm};
\draw[line width=0.9pt,red!55!black] (72.76,-42.0)--(123.48,-42.0);
\draw[line width=0.5pt,red!55!black] (72.76,-44.0)--(72.76,-40.0) (123.48,-44.0)--(123.48,-40.0);
\fill[black] (98.11,-42.0) circle (1.2);
\node[anchor=east,font=\itshape\fontsize{8}{9}\selectfont] at (-70,-36.0) {Separations};
\draw[gray!45,line width=0.3pt] (-118,-48.0)--(140.0,-48.0);
\node[anchor=east] at (-3,-54.0) {Beginning};
\draw[line width=0.9pt,red!55!black] (49.91,-54.0)--(110.32,-54.0);
\draw[line width=0.5pt,red!55!black] (49.91,-56.0)--(49.91,-52.0) (110.32,-56.0)--(110.32,-52.0);
\fill[black] (80.12,-54.0) circle (1.2);
\node[anchor=east] at (-3,-66.0) {Middle};
\draw[line width=0.9pt,red!55!black] (66.50,-66.0)--(129.64,-66.0);
\draw[line width=0.5pt,red!55!black] (66.50,-68.0)--(66.50,-64.0) (129.64,-68.0)--(129.64,-64.0);
\fill[black] (98.07,-66.0) circle (1.2);
\node[anchor=east] at (-3,-78.0) {End};
\draw[line width=0.9pt,red!55!black] (76.48,-78.0)--(140.38,-78.0);
\draw[line width=0.5pt,red!55!black] (76.48,-80.0)--(76.48,-76.0) (140.38,-80.0)--(140.38,-76.0);
\fill[black] (108.43,-78.0) circle (1.2);
\node[anchor=east,font=\itshape\fontsize{8}{9}\selectfont] at (-70,-66.0) {Oral Arguments};
\draw[gray!45,line width=0.3pt] (-118,-84.0)--(140.0,-84.0);
\node[anchor=east] at (-3,-90.0) {Female Employer};
\draw[line width=0.9pt,red!55!black] (77.35,-90.0)--(123.52,-90.0);
\draw[line width=0.5pt,red!55!black] (77.35,-92.0)--(77.35,-88.0) (123.52,-92.0)--(123.52,-88.0);
\fill[black] (100.42,-90.0) circle (1.2);
\node[anchor=east] at (-3,-102.0) {Male Employer};
\draw[line width=0.9pt,red!55!black] (35.31,-102.0)--(73.50,-102.0);
\draw[line width=0.5pt,red!55!black] (35.31,-104.0)--(35.31,-100.0) (73.50,-104.0)--(73.50,-100.0);
\fill[black] (54.42,-102.0) circle (1.2);
\node[anchor=east,font=\itshape\fontsize{8}{9}\selectfont] at (-70,-96.0) {Law Firm Assistants};
\draw[gray!45,line width=0.3pt] (-118,-108.0)--(140.0,-108.0);
\node[anchor=east] at (-3,-114.0) {Residential};
\draw[line width=0.9pt,red!55!black] (21.49,-114.0)--(57.99,-114.0);
\draw[line width=0.5pt,red!55!black] (21.49,-116.0)--(21.49,-112.0) (57.99,-116.0)--(57.99,-112.0);
\fill[black] (39.76,-114.0) circle (1.2);
\node[anchor=east] at (-3,-126.0) {Commercial};
\draw[line width=0.9pt,red!55!black] (-0.74,-126.0)--(57.19,-126.0);
\draw[line width=0.5pt,red!55!black] (-0.74,-128.0)--(-0.74,-124.0) (57.19,-128.0)--(57.19,-124.0);
\fill[black] (28.21,-126.0) circle (1.2);
\node[anchor=east,font=\itshape\fontsize{8}{9}\selectfont] at (-70,-120.0) {Real Estate Agents};
\draw[line width=0.4pt] (0.00,-132.0)--(140.00,-132.0);
\draw[line width=0.4pt] (0.00,-132.0)--(0.00,-134.0) node[below=0.5pt]{.1};
\draw[line width=0.4pt] (35.00,-132.0)--(35.00,-134.0) node[below=0.5pt]{.2};
\draw[line width=0.4pt] (70.00,-132.0)--(70.00,-134.0) node[below=0.5pt]{.3};
\draw[line width=0.4pt] (105.00,-132.0)--(105.00,-134.0) node[below=0.5pt]{.4};
\draw[line width=0.4pt] (140.00,-132.0)--(140.00,-134.0) node[below=0.5pt]{.5};
\node at (70.00,-153.0) {Fraction of Sample};
\fill[black] (0.00,-168.0) circle (1.2); \node[anchor=west] at (4.00,-168.0) {Estimate};
\draw[line width=0.9pt,red!55!black] (55.00,-168.0)--(67.00,-168.0); \node[anchor=west] at (71.00,-168.0) {95\% confidence intervals};
\end{tikzpicture}

%% file: figures/tikz/fig07.tex
\begin{tikzpicture}[x=1pt,y=1pt,font=\fontsize{8}{9}\selectfont, line cap=butt]
\draw[black,line width=0.6pt] (0,2.0)--(0,-160.0);
\draw[gray!45,line width=0.3pt] (-120.0,-32.0)--(120.0,-32.0);
\draw[gray!45,line width=0.3pt] (-120.0,-64.0)--(120.0,-64.0);
\draw[gray!45,line width=0.3pt] (-120.0,-96.0)--(120.0,-96.0);
\draw[gray!45,line width=0.3pt] (-120.0,-128.0)--(120.0,-128.0);
\node[anchor=east] at (-126.0,-16.0) {Competitive};
\draw[line width=0.7pt,red!55!black] (-88.98,-11.5)--(-51.78,-11.5) (-88.98,-13.5)--(-88.98,-9.5) (-51.78,-13.5)--(-51.78,-9.5);
\fill[red!55!black] (-70.38,-11.5) circle (1.9);
\draw[line width=0.7pt,blue!45!black] (-43.41,-20.5)--(-6.24,-20.5) (-43.41,-22.5)--(-43.41,-18.5) (-6.24,-22.5)--(-6.24,-18.5);
\filldraw[fill=white,draw=blue!45!black,line width=0.6pt] (-24.84,-22.9) -- ++(2.4,2.4) -- ++(-2.4,2.4) -- ++(-2.4,-2.4) -- cycle;
\node[anchor=east] at (-126.0,-48.0) {Dominance};
\draw[line width=0.7pt,red!55!black] (-95.37,-43.5)--(-58.20,-43.5) (-95.37,-45.5)--(-95.37,-41.5) (-58.20,-45.5)--(-58.20,-41.5);
\fill[red!55!black] (-76.77,-43.5) circle (1.9);
\draw[line width=0.7pt,blue!45!black] (-48.21,-52.5)--(-11.01,-52.5) (-48.21,-54.5)--(-48.21,-50.5) (-11.01,-54.5)--(-11.01,-50.5);
\filldraw[fill=white,draw=blue!45!black,line width=0.6pt] (-29.61,-54.9) -- ++(2.4,2.4) -- ++(-2.4,2.4) -- ++(-2.4,-2.4) -- cycle;
\node[anchor=east] at (-126.0,-80.0) {Risk taking};
\draw[line width=0.7pt,red!55!black] (-72.84,-75.5)--(-35.64,-75.5) (-72.84,-77.5)--(-72.84,-73.5) (-35.64,-77.5)--(-35.64,-73.5);
\fill[red!55!black] (-54.24,-75.5) circle (1.9);
\draw[line width=0.7pt,blue!45!black] (-39.99,-84.5)--(-2.82,-84.5) (-39.99,-86.5)--(-39.99,-82.5) (-2.82,-86.5)--(-2.82,-82.5);
\filldraw[fill=white,draw=blue!45!black,line width=0.6pt] (-21.42,-86.9) -- ++(2.4,2.4) -- ++(-2.4,2.4) -- ++(-2.4,-2.4) -- cycle;
\node[anchor=east] at (-126.0,-112.0) {Seniority};
\draw[line width=0.7pt,red!55!black] (-94.38,-107.5)--(-57.21,-107.5) (-94.38,-109.5)--(-94.38,-105.5) (-57.21,-109.5)--(-57.21,-105.5);
\fill[red!55!black] (-75.81,-107.5) circle (1.9);
\draw[line width=0.7pt,blue!45!black] (-58.53,-116.5)--(-21.33,-116.5) (-58.53,-118.5)--(-58.53,-114.5) (-21.33,-118.5)--(-21.33,-114.5);
\filldraw[fill=white,draw=blue!45!black,line width=0.6pt] (-39.93,-118.9) -- ++(2.4,2.4) -- ++(-2.4,2.4) -- ++(-2.4,-2.4) -- cycle;
\node[anchor=east] at (-126.0,-144.0) {Trustworthy};
\draw[line width=0.7pt,red!55!black] (-1.32,-139.5)--(35.85,-139.5) (-1.32,-141.5)--(-1.32,-137.5) (35.85,-141.5)--(35.85,-137.5);
\fill[red!55!black] (17.25,-139.5) circle (1.9);
\draw[line width=0.7pt,blue!45!black] (6.36,-148.5)--(43.56,-148.5) (6.36,-150.5)--(6.36,-146.5) (43.56,-150.5)--(43.56,-146.5);
\filldraw[fill=white,draw=blue!45!black,line width=0.6pt] (24.96,-150.9) -- ++(2.4,2.4) -- ++(-2.4,2.4) -- ++(-2.4,-2.4) -- cycle;
\draw[line width=0.4pt] (-120.0,-160.0)--(120.0,-160.0);
\draw[line width=0.4pt] (-120.0,-160.0)--(-120.0,-162.0) node[below=0.5pt]{$-$0.4};
\draw[line width=0.4pt] (-60.0,-160.0)--(-60.0,-162.0) node[below=0.5pt]{$-$0.2};
\draw[line width=0.4pt] (0.0,-160.0)--(0.0,-162.0) node[below=0.5pt]{0};
\draw[line width=0.4pt] (60.0,-160.0)--(60.0,-162.0) node[below=0.5pt]{0.2};
\draw[line width=0.4pt] (120.0,-160.0)--(120.0,-162.0) node[below=0.5pt]{0.4};
\node at (-60.0,9.0) {$\leftarrow$ One-mode};
\node at (60.0,9.0) {Two-mode $\rightarrow$};
\node at (0,-177.0) {Standard Deviations};
\fill[red!55!black] (-70,-191.0) circle (1.9); \draw[red!55!black,line width=0.7pt] (-76,-191.0)--(-64,-191.0); \node[anchor=west] at (-60,-191.0) {Female listeners};
\filldraw[fill=white,draw=blue!45!black,line width=0.6pt] (30,-193.4) -- ++(2.4,2.4) -- ++(-2.4,2.4) -- ++(-2.4,-2.4) -- cycle; \draw[blue!45!black,line width=0.7pt] (24,-191.0)--(36,-191.0); \node[anchor=west] at (40,-191.0) {Male listeners};
\end{tikzpicture}

%% file: figures/tikz/fig08.tex
\begin{tikzpicture}[x=1pt,y=1pt,font=\fontsize{8}{9}\selectfont, line cap=butt]
\draw[gray!25,line width=0.3pt] (0,0.0)--(230.0,0.0);
\draw[gray!25,line width=0.3pt] (0,27.4)--(230.0,27.4);
\draw[gray!25,line width=0.3pt] (0,54.9)--(230.0,54.9);
\draw[gray!25,line width=0.3pt] (0,82.3)--(230.0,82.3);
\draw[gray!25,line width=0.3pt] (0,109.8)--(230.0,109.8);
\fill[black,fill opacity=0.30] (8.40,0.00) rectangle (13.88,0.33);
\fill[black,fill opacity=0.30] (19.35,0.00) rectangle (24.83,0.16);
\fill[black,fill opacity=0.30] (24.83,0.00) rectangle (30.29,0.66);
\fill[black,fill opacity=0.30] (30.29,0.00) rectangle (35.77,0.88);
\fill[black,fill opacity=0.30] (35.77,0.00) rectangle (41.26,1.54);
\fill[black,fill opacity=0.30] (41.26,0.00) rectangle (46.73,2.58);
\fill[black,fill opacity=0.30] (46.73,0.00) rectangle (52.21,4.45);
\fill[black,fill opacity=0.30] (52.21,0.00) rectangle (57.69,11.85);
\fill[black,fill opacity=0.30] (57.69,0.00) rectangle (63.15,16.30);
\fill[black,fill opacity=0.30] (63.15,0.00) rectangle (68.63,22.45);
\fill[black,fill opacity=0.30] (68.63,0.00) rectangle (74.10,35.18);
\fill[black,fill opacity=0.30] (74.10,0.00) rectangle (79.59,38.09);
\fill[black,fill opacity=0.30] (79.59,0.00) rectangle (85.07,56.75);
\fill[black,fill opacity=0.30] (85.07,0.00) rectangle (90.54,64.16);
\fill[black,fill opacity=0.30] (90.54,0.00) rectangle (96.02,82.65);
\fill[black,fill opacity=0.30] (96.02,0.00) rectangle (101.48,83.53);
\fill[black,fill opacity=0.30] (101.48,0.00) rectangle (106.96,91.27);
\fill[black,fill opacity=0.30] (106.96,0.00) rectangle (112.44,91.11);
\fill[black,fill opacity=0.30] (112.44,0.00) rectangle (117.92,87.98);
\fill[black,fill opacity=0.30] (117.92,0.00) rectangle (123.40,88.69);
\fill[black,fill opacity=0.30] (123.40,0.00) rectangle (128.88,73.93);
\fill[black,fill opacity=0.30] (128.88,0.00) rectangle (134.35,64.65);
\fill[black,fill opacity=0.30] (134.35,0.00) rectangle (139.82,50.77);
\fill[black,fill opacity=0.30] (139.82,0.00) rectangle (145.29,39.13);
\fill[black,fill opacity=0.30] (145.29,0.00) rectangle (150.77,29.31);
\fill[black,fill opacity=0.30] (150.77,0.00) rectangle (156.26,20.58);
\fill[black,fill opacity=0.30] (156.26,0.00) rectangle (161.73,12.84);
\fill[black,fill opacity=0.30] (161.73,0.00) rectangle (167.21,9.28);
\fill[black,fill opacity=0.30] (167.21,0.00) rectangle (172.68,5.16);
\fill[black,fill opacity=0.30] (172.68,0.00) rectangle (178.15,3.62);
\fill[black,fill opacity=0.30] (178.15,0.00) rectangle (183.63,2.74);
\fill[black,fill opacity=0.30] (183.63,0.00) rectangle (189.10,1.70);
\fill[black,fill opacity=0.30] (189.10,0.00) rectangle (194.58,1.54);
\fill[black,fill opacity=0.30] (194.58,0.00) rectangle (200.07,0.66);
\fill[black,fill opacity=0.30] (200.07,0.00) rectangle (205.54,0.33);
\fill[black,fill opacity=0.30] (205.54,0.00) rectangle (211.01,0.33);
\fill[black,fill opacity=0.30] (227.44,0.00) rectangle (232.91,0.33);
\draw[line width=0.4pt] (0,118.0)--(0,0)--(230.0,0);
\draw[line width=0.4pt] (0,0.0)--(-2,0.0) node[left=0.5pt]{0};
\draw[line width=0.4pt] (0,27.4)--(-2,27.4) node[left=0.5pt]{.005};
\draw[line width=0.4pt] (0,54.9)--(-2,54.9) node[left=0.5pt]{.01};
\draw[line width=0.4pt] (0,82.3)--(-2,82.3) node[left=0.5pt]{.015};
\draw[line width=0.4pt] (0,109.8)--(-2,109.8) node[left=0.5pt]{.02};
\draw[line width=0.4pt] (5.5,0)--(5.5,-2) node[below=0.5pt]{100};
\draw[line width=0.4pt] (60.2,0)--(60.2,-2) node[below=0.5pt]{150};
\draw[line width=0.4pt] (115.0,0)--(115.0,-2) node[below=0.5pt]{200};
\draw[line width=0.4pt] (169.8,0)--(169.8,-2) node[below=0.5pt]{250};
\draw[line width=0.4pt] (224.5,0)--(224.5,-2) node[below=0.5pt]{300};
\node at (115.0,-22) {Mean voice frequency (Hz)};
\node[rotate=90] at (-30,59.0) {Density};
\end{tikzpicture}

%% file: figures/tikz/fig09.tex
\begin{tikzpicture}[x=1pt,y=1pt,font=\fontsize{8}{9}\selectfont, line cap=butt]
\node[anchor=south] at (47.0,103.0) {Experience};
\draw[gray!25,line width=0.3pt] (0.0,0)--(0.0,100.0);
\draw[gray!25,line width=0.3pt] (30.3,0)--(30.3,100.0);
\draw[gray!25,line width=0.3pt] (60.6,0)--(60.6,100.0);
\draw[gray!25,line width=0.3pt] (91.0,0)--(91.0,100.0);
\draw[gray!25,line width=0.3pt] (0.0,1.9)--(94.0,1.9);
\draw[gray!25,line width=0.3pt] (0.0,21.2)--(94.0,21.2);
\draw[gray!25,line width=0.3pt] (0.0,40.4)--(94.0,40.4);
\draw[gray!25,line width=0.3pt] (0.0,59.6)--(94.0,59.6);
\draw[gray!25,line width=0.3pt] (0.0,78.8)--(94.0,78.8);
\draw[gray!25,line width=0.3pt] (0.0,98.1)--(94.0,98.1);
\draw[line width=0.4pt] (0.0,100.0)--(0.0,0)--(94.0,0);
\draw[line width=0.4pt] (0.0,0)--(0.0,-2) node[below=0.5pt]{0};
\draw[line width=0.4pt] (30.3,0)--(30.3,-2) node[below=0.5pt]{20};
\draw[line width=0.4pt] (60.6,0)--(60.6,-2) node[below=0.5pt]{40};
\draw[line width=0.4pt] (91.0,0)--(91.0,-2) node[below=0.5pt]{60};
\draw[line width=0.4pt] (0.0,1.9)--(-2.0,1.9) node[left=0.5pt]{0};
\draw[line width=0.4pt] (0.0,21.2)--(-2.0,21.2) node[left=0.5pt]{.2};
\draw[line width=0.4pt] (0.0,40.4)--(-2.0,40.4) node[left=0.5pt]{.4};
\draw[line width=0.4pt] (0.0,59.6)--(-2.0,59.6) node[left=0.5pt]{.6};
\draw[line width=0.4pt] (0.0,78.8)--(-2.0,78.8) node[left=0.5pt]{.8};
\draw[line width=0.4pt] (0.0,98.1)--(-2.0,98.1) node[left=0.5pt]{1};
\node at (47.0,-18) {Experience (years)};
\node[rotate=90] at (-25.0,50.0) {Share Junior Lawyers};
\draw[blue!45!black,line width=0.5pt] (3.03,97.99) circle (0.30);
\draw[blue!45!black,line width=0.5pt] (4.55,97.99) circle (1.88);
\draw[blue!45!black,line width=0.5pt] (6.06,97.99) circle (2.65);
\draw[blue!45!black,line width=0.5pt] (7.58,97.12) circle (2.54);
\draw[blue!45!black,line width=0.5pt] (9.10,97.23) circle (2.73);
\draw[blue!45!black,line width=0.5pt] (10.61,97.22) circle (2.72);
\draw[blue!45!black,line width=0.5pt] (12.13,94.19) circle (2.73);
\draw[blue!45!black,line width=0.5pt] (13.65,88.71) circle (2.28);
\draw[blue!45!black,line width=0.5pt] (15.16,83.41) circle (2.49);
\draw[blue!45!black,line width=0.5pt] (16.68,74.18) circle (2.56);
\draw[blue!45!black,line width=0.5pt] (18.19,48.40) circle (2.34);
\draw[blue!45!black,line width=0.5pt] (19.71,37.59) circle (2.22);
\draw[blue!45!black,line width=0.5pt] (21.23,24.44) circle (2.38);
\draw[blue!45!black,line width=0.5pt] (22.74,18.48) circle (2.07);
\draw[blue!45!black,line width=0.5pt] (24.26,9.87) circle (2.07);
\draw[blue!45!black,line width=0.5pt] (25.77,13.18) circle (2.07);
\draw[blue!45!black,line width=0.5pt] (27.29,10.65) circle (1.97);
\draw[blue!45!black,line width=0.5pt] (28.82,7.12) circle (1.81);
\draw[blue!45!black,line width=0.5pt] (30.34,4.72) circle (1.74);
\draw[blue!45!black,line width=0.5pt] (31.85,6.25) circle (1.81);
\draw[blue!45!black,line width=0.5pt] (33.37,3.90) circle (1.69);
\draw[blue!45!black,line width=0.5pt] (34.89,5.88) circle (1.69);
\draw[blue!45!black,line width=0.5pt] (36.40,5.36) circle (1.82);
\draw[blue!45!black,line width=0.5pt] (37.92,3.07) circle (1.58);
\draw[blue!45!black,line width=0.5pt] (39.43,6.01) circle (1.66);
\draw[blue!45!black,line width=0.5pt] (40.95,3.32) circle (1.43);
\draw[blue!45!black,line width=0.5pt] (42.47,4.92) circle (1.37);
\draw[blue!45!black,line width=0.5pt] (43.98,6.89) circle (1.30);
\draw[blue!45!black,line width=0.5pt] (45.50,1.92) circle (1.40);
\draw[blue!45!black,line width=0.5pt] (47.02,5.30) circle (1.29);
\draw[blue!45!black,line width=0.5pt] (48.53,3.55) circle (1.32);
\draw[blue!45!black,line width=0.5pt] (50.05,3.92) circle (1.19);
\draw[blue!45!black,line width=0.5pt] (51.56,1.92) circle (1.33);
\draw[blue!45!black,line width=0.5pt] (53.08,6.50) circle (1.11);
\draw[blue!45!black,line width=0.5pt] (54.60,1.92) circle (1.21);
\draw[blue!45!black,line width=0.5pt] (56.11,1.92) circle (1.03);
\draw[blue!45!black,line width=0.5pt] (57.63,1.92) circle (0.96);
\draw[blue!45!black,line width=0.5pt] (59.14,1.92) circle (1.11);
\draw[blue!45!black,line width=0.5pt] (60.66,1.92) circle (0.86);
\draw[blue!45!black,line width=0.5pt] (62.18,1.92) circle (0.75);
\draw[blue!45!black,line width=0.5pt] (63.69,1.92) circle (0.82);
\draw[blue!45!black,line width=0.5pt] (65.21,1.92) circle (0.82);
\draw[blue!45!black,line width=0.5pt] (66.72,1.92) circle (0.62);
\draw[blue!45!black,line width=0.5pt] (68.24,9.92) circle (0.59);
\draw[blue!45!black,line width=0.5pt] (69.76,1.92) circle (0.42);
\draw[blue!45!black,line width=0.5pt] (71.27,1.92) circle (0.38);
\draw[blue!45!black,line width=0.5pt] (72.79,1.92) circle (0.30);
\draw[blue!45!black,line width=0.5pt] (74.31,1.92) circle (0.30);
\draw[blue!45!black,line width=0.5pt] (75.82,1.92) circle (0.30);
\draw[blue!45!black,line width=0.5pt] (77.35,1.92) circle (0.30);
\draw[blue!45!black,line width=0.5pt] (80.39,1.92) circle (0.30);
\draw[blue!45!black,line width=0.5pt] (87.97,1.92) circle (0.30);
\node[anchor=south] at (179.0,103.0) {Unconditional};
\draw[gray!25,line width=0.3pt] (140.2,0)--(140.2,100.0);
\draw[gray!25,line width=0.3pt] (181.0,0)--(181.0,100.0);
\draw[gray!25,line width=0.3pt] (221.9,0)--(221.9,100.0);
\draw[gray!25,line width=0.3pt] (132.0,3.6)--(226.0,3.6);
\draw[gray!25,line width=0.3pt] (132.0,21.4)--(226.0,21.4);
\draw[gray!25,line width=0.3pt] (132.0,39.3)--(226.0,39.3);
\draw[gray!25,line width=0.3pt] (132.0,57.1)--(226.0,57.1);
\draw[gray!25,line width=0.3pt] (132.0,75.0)--(226.0,75.0);
\draw[gray!25,line width=0.3pt] (132.0,92.9)--(226.0,92.9);
\draw[line width=0.4pt] (132.0,100.0)--(132.0,0)--(226.0,0);
\draw[line width=0.4pt] (140.2,0)--(140.2,-2) node[below=0.5pt]{150};
\draw[line width=0.4pt] (181.0,0)--(181.0,-2) node[below=0.5pt]{200};
\draw[line width=0.4pt] (221.9,0)--(221.9,-2) node[below=0.5pt]{250};
\draw[line width=0.4pt] (132.0,3.6)--(130.0,3.6) node[left=0.5pt]{.2};
\draw[line width=0.4pt] (132.0,21.4)--(130.0,21.4) node[left=0.5pt]{.3};
\draw[line width=0.4pt] (132.0,39.3)--(130.0,39.3) node[left=0.5pt]{.4};
\draw[line width=0.4pt] (132.0,57.1)--(130.0,57.1) node[left=0.5pt]{.5};
\draw[line width=0.4pt] (132.0,75.0)--(130.0,75.0) node[left=0.5pt]{.6};
\draw[line width=0.4pt] (132.0,92.9)--(130.0,92.9) node[left=0.5pt]{.7};
\node at (179.0,-18) {Mean greeting frequency (Hz)};
\node[rotate=90] at (107.0,50.0) {Share Junior Lawyers};
\draw[red!55!black,line width=0.7pt] (138.21,4.46)--(218.32,96.95);
\fill[blue!45!black] (138.21,10.39) circle (1.5);
\fill[blue!45!black] (149.08,11.36) circle (1.5);
\fill[blue!45!black] (154.89,11.36) circle (1.5);
\fill[blue!45!black] (158.97,28.89) circle (1.5);
\fill[blue!45!black] (162.41,26.61) circle (1.5);
\fill[blue!45!black] (165.35,31.18) circle (1.5);
\fill[blue!45!black] (167.97,38.04) circle (1.5);
\fill[blue!45!black] (170.58,44.91) circle (1.5);
\fill[blue!45!black] (172.95,45.66) circle (1.5);
\fill[blue!45!black] (175.49,57.11) circle (1.5);
\fill[blue!45!black] (177.94,41.54) circle (1.5);
\fill[blue!45!black] (180.47,62.45) circle (1.5);
\fill[blue!45!black] (182.92,65.50) circle (1.5);
\fill[blue!45!black] (185.46,57.11) circle (1.5);
\fill[blue!45!black] (188.15,64.73) circle (1.5);
\fill[blue!45!black] (191.26,73.89) circle (1.5);
\fill[blue!45!black] (194.37,66.27) circle (1.5);
\fill[blue!45!black] (198.54,77.70) circle (1.5);
\fill[blue!45!black] (204.50,78.46) circle (1.5);
\fill[blue!45!black] (218.32,89.14) circle (1.5);
\node[anchor=south] at (311.0,103.0) {Conditional on experience};
\draw[gray!25,line width=0.3pt] (272.2,0)--(272.2,100.0);
\draw[gray!25,line width=0.3pt] (313.0,0)--(313.0,100.0);
\draw[gray!25,line width=0.3pt] (353.9,0)--(353.9,100.0);
\draw[gray!25,line width=0.3pt] (264.0,3.6)--(358.0,3.6);
\draw[gray!25,line width=0.3pt] (264.0,21.4)--(358.0,21.4);
\draw[gray!25,line width=0.3pt] (264.0,39.3)--(358.0,39.3);
\draw[gray!25,line width=0.3pt] (264.0,57.1)--(358.0,57.1);
\draw[gray!25,line width=0.3pt] (264.0,75.0)--(358.0,75.0);
\draw[gray!25,line width=0.3pt] (264.0,92.9)--(358.0,92.9);
\draw[line width=0.4pt] (264.0,100.0)--(264.0,0)--(358.0,0);
\draw[line width=0.4pt] (272.2,0)--(272.2,-2) node[below=0.5pt]{150};
\draw[line width=0.4pt] (313.0,0)--(313.0,-2) node[below=0.5pt]{200};
\draw[line width=0.4pt] (353.9,0)--(353.9,-2) node[below=0.5pt]{250};
\draw[line width=0.4pt] (264.0,3.6)--(262.0,3.6) node[left=0.5pt]{.2};
\draw[line width=0.4pt] (264.0,21.4)--(262.0,21.4) node[left=0.5pt]{.3};
\draw[line width=0.4pt] (264.0,39.3)--(262.0,39.3) node[left=0.5pt]{.4};
\draw[line width=0.4pt] (264.0,57.1)--(262.0,57.1) node[left=0.5pt]{.5};
\draw[line width=0.4pt] (264.0,75.0)--(262.0,75.0) node[left=0.5pt]{.6};
\draw[line width=0.4pt] (264.0,92.9)--(262.0,92.9) node[left=0.5pt]{.7};
\node at (311.0,-18) {Mean greeting frequency (Hz)};
\node[rotate=90] at (239.0,50.0) {Share Junior Lawyers};
\draw[red!55!black,line width=0.7pt] (271.77,42.98)--(349.01,55.73);
\fill[blue!45!black] (271.77,44.54) circle (1.5);
\fill[blue!45!black] (283.13,39.70) circle (1.5);
\fill[blue!45!black] (288.19,49.68) circle (1.5);
\fill[blue!45!black] (292.04,45.14) circle (1.5);
\fill[blue!45!black] (295.22,46.68) circle (1.5);
\fill[blue!45!black] (297.84,44.12) circle (1.5);
\fill[blue!45!black] (300.29,45.64) circle (1.5);
\fill[blue!45!black] (302.66,50.84) circle (1.5);
\fill[blue!45!black] (305.11,46.84) circle (1.5);
\fill[blue!45!black] (307.57,48.86) circle (1.5);
\fill[blue!45!black] (309.77,50.36) circle (1.5);
\fill[blue!45!black] (311.98,54.89) circle (1.5);
\fill[blue!45!black] (314.35,52.64) circle (1.5);
\fill[blue!45!black] (316.80,46.30) circle (1.5);
\fill[blue!45!black] (319.50,57.39) circle (1.5);
\fill[blue!45!black] (322.28,51.29) circle (1.5);
\fill[blue!45!black] (325.63,48.70) circle (1.5);
\fill[blue!45!black] (329.64,50.48) circle (1.5);
\fill[blue!45!black] (335.19,52.96) circle (1.5);
\fill[blue!45!black] (349.01,55.04) circle (1.5);
\end{tikzpicture}

%% file: figures/tikz/figS5.tex
\begin{tikzpicture}[x=1pt,y=1pt,font=\fontsize{8}{9}\selectfont, line cap=butt]
\node[anchor=south west] at (0.0,123.0) {Greeting A};
\draw[gray!25,line width=0.3pt] (0.0,17.1)--(150.0,17.1);
\draw[gray!25,line width=0.3pt] (0.0,51.4)--(150.0,51.4);
\draw[gray!25,line width=0.3pt] (0.0,85.7)--(150.0,85.7);
\draw[gray!25,line width=0.3pt] (0.0,120.0)--(150.0,120.0);
\draw[line width=0.4pt] (0.0,120.0)--(0.0,0)--(150.0,0);
\draw[line width=0.4pt] (0.0,17.1)--(-2.0,17.1) node[left=0.5pt]{100};
\draw[line width=0.4pt] (0.0,51.4)--(-2.0,51.4) node[left=0.5pt]{200};
\draw[line width=0.4pt] (0.0,85.7)--(-2.0,85.7) node[left=0.5pt]{300};
\draw[line width=0.4pt] (0.0,120.0)--(-2.0,120.0) node[left=0.5pt]{400};
\draw[line width=0.4pt] (0.0,0)--(0.0,-2) node[below=0.5pt]{0};
\draw[line width=0.4pt] (50.0,0)--(50.0,-2) node[below=0.5pt]{1};
\draw[line width=0.4pt] (100.0,0)--(100.0,-2) node[below=0.5pt]{2};
\draw[line width=0.4pt] (150.0,0)--(150.0,-2) node[below=0.5pt]{3};
\node at (75.0,-22) {Seconds};
\fill[blue!45!black] (1.50,88.35) circle (0.8);
\fill[blue!45!black] (1.75,88.35) circle (0.8);
\fill[blue!45!black] (2.00,88.35) circle (0.8);
\fill[blue!45!black] (2.25,88.35) circle (0.8);
\fill[blue!45!black] (2.50,88.35) circle (0.8);
\fill[blue!45!black] (2.75,88.35) circle (0.8);
\fill[blue!45!black] (3.00,84.45) circle (0.8);
\fill[blue!45!black] (3.25,84.45) circle (0.8);
\fill[blue!45!black] (3.50,84.45) circle (0.8);
\fill[blue!45!black] (3.75,84.45) circle (0.8);
\fill[blue!45!black] (4.00,84.45) circle (0.8);
\fill[blue!45!black] (4.25,84.45) circle (0.8);
\fill[blue!45!black] (4.50,88.35) circle (0.8);
\fill[blue!45!black] (4.75,88.35) circle (0.8);
\fill[blue!45!black] (5.00,88.35) circle (0.8);
\fill[blue!45!black] (5.25,88.35) circle (0.8);
\fill[blue!45!black] (5.50,88.35) circle (0.8);
\fill[blue!45!black] (5.75,88.35) circle (0.8);
\fill[blue!45!black] (6.00,88.35) circle (0.8);
\fill[blue!45!black] (6.25,88.35) circle (0.8);
\fill[blue!45!black] (6.50,88.35) circle (0.8);
\fill[blue!45!black] (6.75,92.57) circle (0.8);
\fill[blue!45!black] (7.00,92.57) circle (0.8);
\fill[blue!45!black] (7.25,92.57) circle (0.8);
\fill[blue!45!black] (7.50,88.35) circle (0.8);
\fill[blue!45!black] (7.75,88.35) circle (0.8);
\fill[blue!45!black] (8.00,88.35) circle (0.8);
\fill[blue!45!black] (8.25,88.35) circle (0.8);
\fill[blue!45!black] (8.50,88.35) circle (0.8);
\fill[blue!45!black] (8.75,88.35) circle (0.8);
\fill[blue!45!black] (9.00,88.35) circle (0.8);
\fill[blue!45!black] (9.25,88.35) circle (0.8);
\fill[blue!45!black] (9.50,84.45) circle (0.8);
\fill[blue!45!black] (9.75,84.45) circle (0.8);
\fill[blue!45!black] (10.00,84.45) circle (0.8);
\fill[blue!45!black] (10.25,80.81) circle (0.8);
\fill[blue!45!black] (10.50,80.81) circle (0.8);
\fill[blue!45!black] (10.75,77.45) circle (0.8);
\fill[blue!45!black] (11.00,77.45) circle (0.8);
\fill[blue!45!black] (13.50,56.98) circle (0.8);
\fill[blue!45!black] (13.75,55.03) circle (0.8);
\fill[blue!45!black] (14.00,53.18) circle (0.8);
\fill[blue!45!black] (14.25,53.18) circle (0.8);
\fill[blue!45!black] (14.50,51.43) circle (0.8);
\fill[blue!45!black] (14.75,51.43) circle (0.8);
\fill[blue!45!black] (15.00,51.43) circle (0.8);
\fill[blue!45!black] (15.25,51.43) circle (0.8);
\fill[blue!45!black] (15.50,51.43) circle (0.8);
\fill[blue!45!black] (15.75,51.43) circle (0.8);
\fill[blue!45!black] (16.00,51.43) circle (0.8);
\fill[blue!45!black] (16.25,53.18) circle (0.8);
\fill[blue!45!black] (16.50,51.43) circle (0.8);
\fill[blue!45!black] (16.75,51.43) circle (0.8);
\fill[blue!45!black] (17.00,51.43) circle (0.8);
\fill[blue!45!black] (17.25,51.43) circle (0.8);
\fill[blue!45!black] (17.50,49.75) circle (0.8);
\fill[blue!45!black] (17.75,51.43) circle (0.8);
\fill[blue!45!black] (18.00,53.18) circle (0.8);
\fill[blue!45!black] (18.25,53.18) circle (0.8);
\fill[blue!45!black] (18.50,53.18) circle (0.8);
\fill[blue!45!black] (18.75,53.18) circle (0.8);
\fill[blue!45!black] (19.00,53.18) circle (0.8);
\fill[blue!45!black] (19.25,55.03) circle (0.8);
\fill[blue!45!black] (19.50,55.03) circle (0.8);
\fill[blue!45!black] (19.75,55.03) circle (0.8);
\fill[blue!45!black] (20.00,55.03) circle (0.8);
\fill[blue!45!black] (20.25,55.03) circle (0.8);
\fill[blue!45!black] (20.50,55.03) circle (0.8);
\fill[blue!45!black] (20.75,55.03) circle (0.8);
\fill[blue!45!black] (21.00,55.03) circle (0.8);
\fill[blue!45!black] (21.25,55.03) circle (0.8);
\fill[blue!45!black] (21.50,55.03) circle (0.8);
\fill[blue!45!black] (21.75,55.03) circle (0.8);
\fill[blue!45!black] (22.00,55.03) circle (0.8);
\fill[blue!45!black] (22.25,55.03) circle (0.8);
\fill[blue!45!black] (22.50,55.03) circle (0.8);
\fill[blue!45!black] (22.75,55.03) circle (0.8);
\fill[blue!45!black] (23.00,55.03) circle (0.8);
\fill[blue!45!black] (23.25,53.18) circle (0.8);
\fill[blue!45!black] (23.50,51.43) circle (0.8);
\fill[blue!45!black] (23.75,51.43) circle (0.8);
\fill[blue!45!black] (24.00,51.43) circle (0.8);
\fill[blue!45!black] (24.25,51.43) circle (0.8);
\fill[blue!45!black] (24.50,55.03) circle (0.8);
\fill[blue!45!black] (24.75,59.04) circle (0.8);
\fill[blue!45!black] (25.00,61.23) circle (0.8);
\fill[blue!45!black] (25.25,61.23) circle (0.8);
\fill[blue!45!black] (25.50,61.23) circle (0.8);
\fill[blue!45!black] (25.75,63.53) circle (0.8);
\fill[blue!45!black] (26.00,63.53) circle (0.8);
\fill[blue!45!black] (26.25,63.53) circle (0.8);
\fill[blue!45!black] (26.50,63.53) circle (0.8);
\fill[blue!45!black] (26.75,63.53) circle (0.8);
\fill[blue!45!black] (27.00,63.53) circle (0.8);
\fill[blue!45!black] (27.25,63.53) circle (0.8);
\fill[blue!45!black] (27.50,63.53) circle (0.8);
\fill[blue!45!black] (27.75,63.53) circle (0.8);
\fill[blue!45!black] (28.00,63.53) circle (0.8);
\fill[blue!45!black] (28.25,63.53) circle (0.8);
\fill[blue!45!black] (28.50,63.53) circle (0.8);
\fill[blue!45!black] (28.75,63.53) circle (0.8);
\fill[blue!45!black] (29.00,63.53) circle (0.8);
\fill[blue!45!black] (29.25,63.53) circle (0.8);
\fill[blue!45!black] (29.50,63.53) circle (0.8);
\fill[blue!45!black] (29.75,63.53) circle (0.8);
\fill[blue!45!black] (30.00,63.53) circle (0.8);
\fill[blue!45!black] (30.25,61.23) circle (0.8);
\fill[blue!45!black] (30.50,59.04) circle (0.8);
\fill[blue!45!black] (30.75,56.98) circle (0.8);
\fill[blue!45!black] (31.00,61.23) circle (0.8);
\fill[blue!45!black] (36.50,53.18) circle (0.8);
\fill[blue!45!black] (36.75,53.18) circle (0.8);
\fill[blue!45!black] (37.00,53.18) circle (0.8);
\fill[blue!45!black] (37.25,55.03) circle (0.8);
\fill[blue!45!black] (37.50,56.98) circle (0.8);
\fill[blue!45!black] (37.75,55.03) circle (0.8);
\fill[blue!45!black] (38.00,55.03) circle (0.8);
\fill[blue!45!black] (38.25,55.03) circle (0.8);
\fill[blue!45!black] (38.50,55.03) circle (0.8);
\fill[blue!45!black] (38.75,53.18) circle (0.8);
\fill[blue!45!black] (39.00,53.18) circle (0.8);
\fill[blue!45!black] (39.25,53.18) circle (0.8);
\fill[blue!45!black] (39.50,53.18) circle (0.8);
\fill[blue!45!black] (39.75,53.18) circle (0.8);
\fill[blue!45!black] (40.00,53.18) circle (0.8);
\fill[blue!45!black] (40.25,53.18) circle (0.8);
\fill[blue!45!black] (40.50,51.43) circle (0.8);
\fill[blue!45!black] (40.75,51.43) circle (0.8);
\fill[blue!45!black] (41.00,51.43) circle (0.8);
\fill[blue!45!black] (41.25,51.43) circle (0.8);
\fill[blue!45!black] (41.50,51.43) circle (0.8);
\fill[blue!45!black] (41.75,51.43) circle (0.8);
\fill[blue!45!black] (42.00,51.43) circle (0.8);
\fill[blue!45!black] (42.25,51.43) circle (0.8);
\fill[blue!45!black] (42.50,51.43) circle (0.8);
\fill[blue!45!black] (42.75,49.75) circle (0.8);
\fill[blue!45!black] (43.00,49.75) circle (0.8);
\fill[blue!45!black] (43.25,49.75) circle (0.8);
\fill[blue!45!black] (43.50,49.75) circle (0.8);
\fill[blue!45!black] (43.75,49.75) circle (0.8);
\fill[blue!45!black] (44.00,49.75) circle (0.8);
\fill[blue!45!black] (44.25,49.75) circle (0.8);
\fill[blue!45!black] (44.50,49.75) circle (0.8);
\fill[blue!45!black] (44.75,49.75) circle (0.8);
\fill[blue!45!black] (45.00,49.75) circle (0.8);
\fill[blue!45!black] (45.25,49.75) circle (0.8);
\fill[blue!45!black] (45.50,49.75) circle (0.8);
\fill[blue!45!black] (45.75,49.75) circle (0.8);
\fill[blue!45!black] (46.00,49.75) circle (0.8);
\fill[blue!45!black] (46.25,49.75) circle (0.8);
\fill[blue!45!black] (46.50,49.75) circle (0.8);
\fill[blue!45!black] (46.75,49.75) circle (0.8);
\fill[blue!45!black] (47.00,49.75) circle (0.8);
\fill[blue!45!black] (47.25,49.75) circle (0.8);
\fill[blue!45!black] (47.50,49.75) circle (0.8);
\fill[blue!45!black] (47.75,48.17) circle (0.8);
\fill[blue!45!black] (48.00,48.17) circle (0.8);
\fill[blue!45!black] (48.25,48.17) circle (0.8);
\fill[blue!45!black] (48.50,48.17) circle (0.8);
\fill[blue!45!black] (48.75,48.17) circle (0.8);
\fill[blue!45!black] (49.00,46.63) circle (0.8);
\fill[blue!45!black] (49.25,46.63) circle (0.8);
\fill[blue!45!black] (49.50,46.63) circle (0.8);
\fill[blue!45!black] (49.75,46.63) circle (0.8);
\fill[blue!45!black] (50.00,46.63) circle (0.8);
\fill[blue!45!black] (50.25,46.63) circle (0.8);
\fill[blue!45!black] (50.50,46.63) circle (0.8);
\fill[blue!45!black] (50.75,45.19) circle (0.8);
\fill[blue!45!black] (51.00,45.19) circle (0.8);
\fill[blue!45!black] (51.25,45.19) circle (0.8);
\fill[blue!45!black] (51.50,45.19) circle (0.8);
\fill[blue!45!black] (51.75,45.19) circle (0.8);
\fill[blue!45!black] (52.00,45.19) circle (0.8);
\fill[blue!45!black] (52.25,45.19) circle (0.8);
\fill[blue!45!black] (52.50,45.19) circle (0.8);
\fill[blue!45!black] (52.75,43.82) circle (0.8);
\fill[blue!45!black] (53.00,43.82) circle (0.8);
\fill[blue!45!black] (53.25,43.82) circle (0.8);
\fill[blue!45!black] (53.50,43.82) circle (0.8);
\fill[blue!45!black] (53.75,43.82) circle (0.8);
\fill[blue!45!black] (54.00,43.82) circle (0.8);
\fill[blue!45!black] (54.25,43.82) circle (0.8);
\fill[blue!45!black] (54.50,43.82) circle (0.8);
\fill[blue!45!black] (54.75,43.82) circle (0.8);
\fill[blue!45!black] (55.00,43.82) circle (0.8);
\fill[blue!45!black] (55.25,43.82) circle (0.8);
\fill[blue!45!black] (55.50,45.19) circle (0.8);
\fill[blue!45!black] (55.75,43.82) circle (0.8);
\fill[blue!45!black] (56.00,45.19) circle (0.8);
\fill[blue!45!black] (56.25,45.19) circle (0.8);
\fill[blue!45!black] (56.50,45.19) circle (0.8);
\fill[blue!45!black] (56.75,45.19) circle (0.8);
\fill[blue!45!black] (57.00,43.82) circle (0.8);
\fill[blue!45!black] (57.25,43.82) circle (0.8);
\fill[blue!45!black] (57.50,43.82) circle (0.8);
\fill[blue!45!black] (61.75,51.43) circle (0.8);
\fill[blue!45!black] (62.00,53.18) circle (0.8);
\fill[blue!45!black] (62.25,53.18) circle (0.8);
\fill[blue!45!black] (62.50,53.18) circle (0.8);
\fill[blue!45!black] (62.75,53.18) circle (0.8);
\fill[blue!45!black] (63.00,53.18) circle (0.8);
\fill[blue!45!black] (63.25,53.18) circle (0.8);
\fill[blue!45!black] (63.50,53.18) circle (0.8);
\fill[blue!45!black] (63.75,53.18) circle (0.8);
\fill[blue!45!black] (64.00,53.18) circle (0.8);
\fill[blue!45!black] (64.25,53.18) circle (0.8);
\fill[blue!45!black] (64.50,53.18) circle (0.8);
\fill[blue!45!black] (64.75,53.18) circle (0.8);
\fill[blue!45!black] (65.00,53.18) circle (0.8);
\fill[blue!45!black] (65.25,55.03) circle (0.8);
\fill[blue!45!black] (65.50,55.03) circle (0.8);
\fill[blue!45!black] (65.75,55.03) circle (0.8);
\fill[blue!45!black] (66.00,55.03) circle (0.8);
\fill[blue!45!black] (66.25,55.03) circle (0.8);
\fill[blue!45!black] (66.50,55.03) circle (0.8);
\fill[blue!45!black] (66.75,55.03) circle (0.8);
\fill[blue!45!black] (67.00,55.03) circle (0.8);
\fill[blue!45!black] (67.25,55.03) circle (0.8);
\fill[blue!45!black] (67.50,55.03) circle (0.8);
\fill[blue!45!black] (67.75,55.03) circle (0.8);
\fill[blue!45!black] (68.00,55.03) circle (0.8);
\fill[blue!45!black] (68.25,53.18) circle (0.8);
\fill[blue!45!black] (68.50,53.18) circle (0.8);
\fill[blue!45!black] (68.75,53.18) circle (0.8);
\fill[blue!45!black] (69.00,53.18) circle (0.8);
\fill[blue!45!black] (69.25,53.18) circle (0.8);
\fill[blue!45!black] (69.50,53.18) circle (0.8);
\fill[blue!45!black] (70.00,56.98) circle (0.8);
\fill[blue!45!black] (70.25,53.18) circle (0.8);
\fill[blue!45!black] (70.50,53.18) circle (0.8);
\fill[blue!45!black] (70.75,51.43) circle (0.8);
\fill[blue!45!black] (71.00,51.43) circle (0.8);
\fill[blue!45!black] (71.25,51.43) circle (0.8);
\fill[blue!45!black] (71.50,51.43) circle (0.8);
\fill[blue!45!black] (71.75,49.75) circle (0.8);
\fill[blue!45!black] (72.00,49.75) circle (0.8);
\fill[blue!45!black] (72.25,49.75) circle (0.8);
\fill[blue!45!black] (72.50,49.75) circle (0.8);
\fill[blue!45!black] (72.75,48.17) circle (0.8);
\fill[blue!45!black] (73.00,48.17) circle (0.8);
\fill[blue!45!black] (73.25,46.63) circle (0.8);
\fill[blue!45!black] (73.50,46.63) circle (0.8);
\fill[blue!45!black] (73.75,45.19) circle (0.8);
\fill[blue!45!black] (74.00,43.82) circle (0.8);
\fill[blue!45!black] (74.25,43.82) circle (0.8);
\fill[blue!45!black] (74.50,42.48) circle (0.8);
\fill[blue!45!black] (74.75,42.48) circle (0.8);
\fill[blue!45!black] (75.00,42.48) circle (0.8);
\fill[blue!45!black] (75.25,42.48) circle (0.8);
\fill[blue!45!black] (75.50,41.21) circle (0.8);
\fill[blue!45!black] (75.75,41.21) circle (0.8);
\fill[blue!45!black] (76.00,41.21) circle (0.8);
\fill[blue!45!black] (76.25,41.21) circle (0.8);
\fill[blue!45!black] (76.50,41.21) circle (0.8);
\fill[blue!45!black] (76.75,41.21) circle (0.8);
\fill[blue!45!black] (77.00,40.01) circle (0.8);
\fill[blue!45!black] (77.25,40.01) circle (0.8);
\fill[blue!45!black] (77.50,40.01) circle (0.8);
\fill[blue!45!black] (77.75,40.01) circle (0.8);
\fill[blue!45!black] (78.00,40.01) circle (0.8);
\fill[blue!45!black] (78.25,40.01) circle (0.8);
\fill[blue!45!black] (78.50,40.01) circle (0.8);
\fill[blue!45!black] (78.75,40.01) circle (0.8);
\fill[blue!45!black] (79.00,41.21) circle (0.8);
\fill[blue!45!black] (79.25,41.21) circle (0.8);
\fill[blue!45!black] (79.50,41.21) circle (0.8);
\fill[blue!45!black] (79.75,41.21) circle (0.8);
\fill[blue!45!black] (80.00,41.21) circle (0.8);
\fill[blue!45!black] (80.25,41.21) circle (0.8);
\fill[blue!45!black] (80.50,41.21) circle (0.8);
\fill[blue!45!black] (80.75,41.21) circle (0.8);
\fill[blue!45!black] (81.00,41.21) circle (0.8);
\fill[blue!45!black] (81.25,41.21) circle (0.8);
\fill[blue!45!black] (81.50,41.21) circle (0.8);
\fill[blue!45!black] (81.75,41.21) circle (0.8);
\fill[blue!45!black] (82.00,41.21) circle (0.8);
\fill[blue!45!black] (82.25,41.21) circle (0.8);
\fill[blue!45!black] (82.50,40.01) circle (0.8);
\fill[blue!45!black] (82.75,40.01) circle (0.8);
\fill[blue!45!black] (83.00,40.01) circle (0.8);
\fill[blue!45!black] (83.25,40.01) circle (0.8);
\fill[blue!45!black] (83.50,40.01) circle (0.8);
\fill[blue!45!black] (83.75,40.01) circle (0.8);
\fill[blue!45!black] (84.00,40.01) circle (0.8);
\fill[blue!45!black] (84.25,38.85) circle (0.8);
\fill[blue!45!black] (84.50,40.01) circle (0.8);
\fill[blue!45!black] (84.75,40.01) circle (0.8);
\fill[blue!45!black] (85.00,40.01) circle (0.8);
\fill[blue!45!black] (85.25,40.01) circle (0.8);
\fill[blue!45!black] (85.50,40.01) circle (0.8);
\fill[blue!45!black] (85.75,40.01) circle (0.8);
\fill[blue!45!black] (86.00,41.21) circle (0.8);
\fill[blue!45!black] (86.25,41.21) circle (0.8);
\fill[blue!45!black] (86.50,41.21) circle (0.8);
\fill[blue!45!black] (86.75,41.21) circle (0.8);
\fill[blue!45!black] (87.00,41.21) circle (0.8);
\fill[blue!45!black] (87.25,41.21) circle (0.8);
\fill[blue!45!black] (87.50,41.21) circle (0.8);
\fill[blue!45!black] (87.75,41.21) circle (0.8);
\fill[blue!45!black] (88.00,41.21) circle (0.8);
\fill[blue!45!black] (88.25,40.01) circle (0.8);
\fill[blue!45!black] (88.50,40.01) circle (0.8);
\fill[blue!45!black] (88.75,40.01) circle (0.8);
\fill[blue!45!black] (89.00,40.01) circle (0.8);
\fill[blue!45!black] (89.25,40.01) circle (0.8);
\fill[blue!45!black] (89.50,40.01) circle (0.8);
\fill[blue!45!black] (89.75,40.01) circle (0.8);
\fill[blue!45!black] (90.00,40.01) circle (0.8);
\fill[blue!45!black] (90.25,40.01) circle (0.8);
\fill[blue!45!black] (90.50,40.01) circle (0.8);
\fill[blue!45!black] (90.75,40.01) circle (0.8);
\fill[blue!45!black] (91.00,40.01) circle (0.8);
\fill[blue!45!black] (91.25,41.21) circle (0.8);
\fill[blue!45!black] (91.50,41.21) circle (0.8);
\fill[blue!45!black] (91.75,41.21) circle (0.8);
\fill[blue!45!black] (92.00,41.21) circle (0.8);
\fill[blue!45!black] (92.25,41.21) circle (0.8);
\fill[blue!45!black] (92.50,41.21) circle (0.8);
\fill[blue!45!black] (92.75,41.21) circle (0.8);
\fill[blue!45!black] (93.00,41.21) circle (0.8);
\fill[blue!45!black] (93.25,41.21) circle (0.8);
\fill[blue!45!black] (93.50,41.21) circle (0.8);
\fill[blue!45!black] (93.75,40.01) circle (0.8);
\fill[blue!45!black] (94.00,40.01) circle (0.8);
\fill[blue!45!black] (94.25,40.01) circle (0.8);
\fill[blue!45!black] (94.50,40.01) circle (0.8);
\fill[blue!45!black] (94.75,40.01) circle (0.8);
\fill[blue!45!black] (95.00,40.01) circle (0.8);
\fill[blue!45!black] (95.25,40.01) circle (0.8);
\fill[blue!45!black] (95.50,40.01) circle (0.8);
\fill[blue!45!black] (95.75,40.01) circle (0.8);
\fill[blue!45!black] (96.00,40.01) circle (0.8);
\fill[blue!45!black] (96.25,40.01) circle (0.8);
\fill[blue!45!black] (96.50,40.01) circle (0.8);
\fill[blue!45!black] (96.75,40.01) circle (0.8);
\fill[blue!45!black] (97.00,40.01) circle (0.8);
\fill[blue!45!black] (97.25,40.01) circle (0.8);
\fill[blue!45!black] (97.50,40.01) circle (0.8);
\fill[blue!45!black] (97.75,40.01) circle (0.8);
\fill[blue!45!black] (98.00,40.01) circle (0.8);
\fill[blue!45!black] (98.25,38.85) circle (0.8);
\fill[blue!45!black] (98.50,38.85) circle (0.8);
\fill[blue!45!black] (98.75,38.85) circle (0.8);
\fill[blue!45!black] (99.00,38.85) circle (0.8);
\fill[blue!45!black] (99.25,38.85) circle (0.8);
\fill[blue!45!black] (99.50,38.85) circle (0.8);
\fill[blue!45!black] (99.75,38.85) circle (0.8);
\fill[blue!45!black] (100.00,38.85) circle (0.8);
\fill[blue!45!black] (100.25,38.85) circle (0.8);
\fill[blue!45!black] (100.50,38.85) circle (0.8);
\fill[blue!45!black] (100.75,38.85) circle (0.8);
\fill[blue!45!black] (101.00,38.85) circle (0.8);
\fill[blue!45!black] (101.25,38.85) circle (0.8);
\fill[blue!45!black] (101.50,38.85) circle (0.8);
\fill[blue!45!black] (101.75,38.85) circle (0.8);
\fill[blue!45!black] (102.00,38.85) circle (0.8);
\fill[blue!45!black] (102.25,38.85) circle (0.8);
\fill[blue!45!black] (102.50,38.85) circle (0.8);
\fill[blue!45!black] (102.75,38.85) circle (0.8);
\fill[blue!45!black] (103.00,37.71) circle (0.8);
\fill[blue!45!black] (103.25,38.85) circle (0.8);
\fill[blue!45!black] (103.50,38.85) circle (0.8);
\fill[blue!45!black] (103.75,38.85) circle (0.8);
\fill[blue!45!black] (104.00,38.85) circle (0.8);
\fill[blue!45!black] (104.25,38.85) circle (0.8);
\fill[blue!45!black] (104.50,38.85) circle (0.8);
\fill[blue!45!black] (104.75,38.85) circle (0.8);
\fill[blue!45!black] (105.00,38.85) circle (0.8);
\fill[blue!45!black] (105.25,38.85) circle (0.8);
\fill[blue!45!black] (105.50,38.85) circle (0.8);
\fill[blue!45!black] (105.75,38.85) circle (0.8);
\fill[blue!45!black] (106.00,38.85) circle (0.8);
\fill[blue!45!black] (106.25,38.85) circle (0.8);
\fill[blue!45!black] (106.50,37.71) circle (0.8);
\fill[blue!45!black] (106.75,37.71) circle (0.8);
\fill[blue!45!black] (107.00,37.71) circle (0.8);
\fill[blue!45!black] (107.25,38.85) circle (0.8);
\fill[blue!45!black] (107.50,38.85) circle (0.8);
\fill[blue!45!black] (107.75,38.85) circle (0.8);
\fill[blue!45!black] (108.00,40.01) circle (0.8);
\fill[blue!45!black] (108.25,40.01) circle (0.8);
\fill[blue!45!black] (108.50,40.01) circle (0.8);
\fill[blue!45!black] (108.75,41.21) circle (0.8);
\fill[blue!45!black] (109.00,41.21) circle (0.8);
\fill[blue!45!black] (109.25,41.21) circle (0.8);
\fill[blue!45!black] (109.50,42.48) circle (0.8);
\fill[blue!45!black] (109.75,42.48) circle (0.8);
\fill[blue!45!black] (110.00,42.48) circle (0.8);
\fill[blue!45!black] (110.25,42.48) circle (0.8);
\fill[blue!45!black] (110.50,42.48) circle (0.8);
\fill[blue!45!black] (110.75,42.48) circle (0.8);
\fill[blue!45!black] (111.00,42.48) circle (0.8);
\fill[blue!45!black] (111.25,42.48) circle (0.8);
\fill[blue!45!black] (111.50,42.48) circle (0.8);
\fill[blue!45!black] (111.75,42.48) circle (0.8);
\fill[blue!45!black] (112.00,43.82) circle (0.8);
\fill[blue!45!black] (112.25,43.82) circle (0.8);
\fill[blue!45!black] (112.50,43.82) circle (0.8);
\fill[blue!45!black] (112.75,43.82) circle (0.8);
\fill[blue!45!black] (113.00,43.82) circle (0.8);
\fill[blue!45!black] (113.25,43.82) circle (0.8);
\fill[blue!45!black] (113.50,43.82) circle (0.8);
\fill[blue!45!black] (113.75,43.82) circle (0.8);
\fill[blue!45!black] (114.00,43.82) circle (0.8);
\fill[blue!45!black] (114.25,43.82) circle (0.8);
\fill[blue!45!black] (114.50,43.82) circle (0.8);
\fill[blue!45!black] (114.75,43.82) circle (0.8);
\fill[blue!45!black] (115.00,43.82) circle (0.8);
\fill[blue!45!black] (115.25,43.82) circle (0.8);
\fill[blue!45!black] (115.50,43.82) circle (0.8);
\fill[blue!45!black] (115.75,43.82) circle (0.8);
\fill[blue!45!black] (116.00,43.82) circle (0.8);
\fill[blue!45!black] (116.25,43.82) circle (0.8);
\fill[blue!45!black] (116.50,43.82) circle (0.8);
\fill[blue!45!black] (116.75,43.82) circle (0.8);
\fill[blue!45!black] (117.00,43.82) circle (0.8);
\fill[blue!45!black] (117.25,43.82) circle (0.8);
\fill[blue!45!black] (117.50,42.48) circle (0.8);
\fill[blue!45!black] (117.75,42.48) circle (0.8);
\fill[blue!45!black] (118.00,42.48) circle (0.8);
\fill[blue!45!black] (118.25,42.48) circle (0.8);
\fill[blue!45!black] (118.50,42.48) circle (0.8);
\fill[blue!45!black] (118.75,41.21) circle (0.8);
\fill[blue!45!black] (119.00,41.21) circle (0.8);
\fill[blue!45!black] (119.25,41.21) circle (0.8);
\fill[blue!45!black] (119.50,40.01) circle (0.8);
\fill[blue!45!black] (119.75,40.01) circle (0.8);
\fill[blue!45!black] (120.00,38.85) circle (0.8);
\fill[blue!45!black] (120.25,38.85) circle (0.8);
\fill[blue!45!black] (120.50,38.85) circle (0.8);
\fill[blue!45!black] (120.75,38.85) circle (0.8);
\fill[blue!45!black] (121.00,38.85) circle (0.8);
\fill[blue!45!black] (121.25,38.85) circle (0.8);
\fill[blue!45!black] (121.50,38.85) circle (0.8);
\fill[blue!45!black] (121.75,38.85) circle (0.8);
\fill[blue!45!black] (122.00,38.85) circle (0.8);
\fill[blue!45!black] (122.25,38.85) circle (0.8);
\fill[blue!45!black] (122.50,38.85) circle (0.8);
\fill[blue!45!black] (122.75,38.85) circle (0.8);
\fill[blue!45!black] (123.00,38.85) circle (0.8);
\fill[blue!45!black] (123.25,40.01) circle (0.8);
\fill[blue!45!black] (123.50,40.01) circle (0.8);
\fill[blue!45!black] (123.75,40.01) circle (0.8);
\fill[blue!45!black] (124.00,40.01) circle (0.8);
\fill[blue!45!black] (124.25,40.01) circle (0.8);
\fill[blue!45!black] (124.50,40.01) circle (0.8);
\fill[blue!45!black] (124.75,40.01) circle (0.8);
\fill[blue!45!black] (125.00,40.01) circle (0.8);
\fill[blue!45!black] (140.25,49.75) circle (0.8);
\fill[blue!45!black] (140.50,49.75) circle (0.8);
\fill[blue!45!black] (140.75,49.75) circle (0.8);
\fill[blue!45!black] (141.00,49.75) circle (0.8);
\fill[blue!45!black] (141.25,49.75) circle (0.8);
\fill[blue!45!black] (141.50,49.75) circle (0.8);
\fill[blue!45!black] (141.75,49.75) circle (0.8);
\fill[blue!45!black] (142.00,49.75) circle (0.8);
\fill[blue!45!black] (142.25,49.75) circle (0.8);
\fill[blue!45!black] (142.50,49.75) circle (0.8);
\fill[blue!45!black] (142.75,49.75) circle (0.8);
\fill[blue!45!black] (143.00,49.75) circle (0.8);
\fill[blue!45!black] (143.25,51.43) circle (0.8);
\fill[blue!45!black] (143.50,51.43) circle (0.8);
\fill[blue!45!black] (143.75,51.43) circle (0.8);
\fill[blue!45!black] (144.00,51.43) circle (0.8);
\fill[blue!45!black] (144.25,51.43) circle (0.8);
\fill[blue!45!black] (144.50,51.43) circle (0.8);
\fill[blue!45!black] (144.75,51.43) circle (0.8);
\fill[blue!45!black] (145.00,51.43) circle (0.8);
\fill[blue!45!black] (145.25,51.43) circle (0.8);
\fill[blue!45!black] (145.50,51.43) circle (0.8);
\fill[blue!45!black] (145.75,51.43) circle (0.8);
\fill[blue!45!black] (146.00,51.43) circle (0.8);
\fill[blue!45!black] (146.25,51.43) circle (0.8);
\fill[blue!45!black] (146.50,51.43) circle (0.8);
\fill[blue!45!black] (146.75,51.43) circle (0.8);
\fill[blue!45!black] (147.00,51.43) circle (0.8);
\fill[blue!45!black] (147.25,51.43) circle (0.8);
\fill[blue!45!black] (147.50,51.43) circle (0.8);
\fill[blue!45!black] (147.75,51.43) circle (0.8);
\fill[blue!45!black] (148.00,51.43) circle (0.8);
\fill[blue!45!black] (148.25,51.43) circle (0.8);
\fill[blue!45!black] (148.50,51.43) circle (0.8);
\draw[gray!70!black,dashed,line width=0.5pt] (0.0,50.1)--(150.0,50.1);
\node[anchor=south west] at (188.0,123.0) {Greeting B};
\draw[gray!25,line width=0.3pt] (188.0,17.1)--(338.0,17.1);
\draw[gray!25,line width=0.3pt] (188.0,51.4)--(338.0,51.4);
\draw[gray!25,line width=0.3pt] (188.0,85.7)--(338.0,85.7);
\draw[gray!25,line width=0.3pt] (188.0,120.0)--(338.0,120.0);
\draw[line width=0.4pt] (188.0,120.0)--(188.0,0)--(338.0,0);
\draw[line width=0.4pt] (188.0,17.1)--(186.0,17.1) node[left=0.5pt]{100};
\draw[line width=0.4pt] (188.0,51.4)--(186.0,51.4) node[left=0.5pt]{200};
\draw[line width=0.4pt] (188.0,85.7)--(186.0,85.7) node[left=0.5pt]{300};
\draw[line width=0.4pt] (188.0,120.0)--(186.0,120.0) node[left=0.5pt]{400};
\draw[line width=0.4pt] (188.0,0)--(188.0,-2) node[below=0.5pt]{0};
\draw[line width=0.4pt] (238.0,0)--(238.0,-2) node[below=0.5pt]{1};
\draw[line width=0.4pt] (288.0,0)--(288.0,-2) node[below=0.5pt]{2};
\draw[line width=0.4pt] (338.0,0)--(338.0,-2) node[below=0.5pt]{3};
\node at (263.0,-22) {Seconds};
\fill[blue!45!black] (192.25,97.13) circle (0.8);
\fill[blue!45!black] (192.50,97.13) circle (0.8);
\fill[blue!45!black] (192.75,97.13) circle (0.8);
\fill[blue!45!black] (193.00,97.13) circle (0.8);
\fill[blue!45!black] (193.25,97.13) circle (0.8);
\fill[blue!45!black] (193.50,97.13) circle (0.8);
\fill[blue!45!black] (193.75,97.13) circle (0.8);
\fill[blue!45!black] (194.00,102.10) circle (0.8);
\fill[blue!45!black] (194.25,102.10) circle (0.8);
\fill[blue!45!black] (194.50,102.10) circle (0.8);
\fill[blue!45!black] (194.75,102.10) circle (0.8);
\fill[blue!45!black] (195.00,102.10) circle (0.8);
\fill[blue!45!black] (195.25,102.10) circle (0.8);
\fill[blue!45!black] (195.50,102.10) circle (0.8);
\fill[blue!45!black] (195.75,102.10) circle (0.8);
\fill[blue!45!black] (196.00,102.10) circle (0.8);
\fill[blue!45!black] (196.25,102.10) circle (0.8);
\fill[blue!45!black] (196.50,102.10) circle (0.8);
\fill[blue!45!black] (196.75,102.10) circle (0.8);
\fill[blue!45!black] (197.00,107.52) circle (0.8);
\fill[blue!45!black] (197.25,107.52) circle (0.8);
\fill[blue!45!black] (197.50,107.52) circle (0.8);
\fill[blue!45!black] (197.75,107.52) circle (0.8);
\fill[blue!45!black] (198.00,107.52) circle (0.8);
\fill[blue!45!black] (198.25,107.52) circle (0.8);
\fill[blue!45!black] (198.50,107.52) circle (0.8);
\fill[blue!45!black] (198.75,113.49) circle (0.8);
\fill[blue!45!black] (199.00,113.49) circle (0.8);
\fill[blue!45!black] (199.25,113.49) circle (0.8);
\fill[blue!45!black] (199.50,113.49) circle (0.8);
\fill[blue!45!black] (199.75,113.49) circle (0.8);
\fill[blue!45!black] (200.00,113.49) circle (0.8);
\fill[blue!45!black] (200.25,113.49) circle (0.8);
\fill[blue!45!black] (200.50,113.49) circle (0.8);
\fill[blue!45!black] (200.75,113.49) circle (0.8);
\fill[blue!45!black] (201.00,113.49) circle (0.8);
\fill[blue!45!black] (201.25,113.49) circle (0.8);
\fill[blue!45!black] (201.50,113.49) circle (0.8);
\fill[blue!45!black] (201.75,113.49) circle (0.8);
\fill[blue!45!black] (202.00,113.49) circle (0.8);
\fill[blue!45!black] (202.25,113.49) circle (0.8);
\fill[blue!45!black] (202.50,107.52) circle (0.8);
\fill[blue!45!black] (202.75,107.52) circle (0.8);
\fill[blue!45!black] (203.00,107.52) circle (0.8);
\fill[blue!45!black] (203.25,102.10) circle (0.8);
\fill[blue!45!black] (203.50,102.10) circle (0.8);
\fill[blue!45!black] (203.75,97.13) circle (0.8);
\fill[blue!45!black] (204.00,92.57) circle (0.8);
\fill[blue!45!black] (204.25,88.35) circle (0.8);
\fill[blue!45!black] (204.50,84.45) circle (0.8);
\fill[blue!45!black] (204.75,80.81) circle (0.8);
\fill[blue!45!black] (205.00,77.45) circle (0.8);
\fill[blue!45!black] (205.25,77.45) circle (0.8);
\fill[blue!45!black] (205.50,77.45) circle (0.8);
\fill[blue!45!black] (205.75,74.30) circle (0.8);
\fill[blue!45!black] (206.00,71.35) circle (0.8);
\fill[blue!45!black] (206.25,68.57) circle (0.8);
\fill[blue!45!black] (206.50,68.57) circle (0.8);
\fill[blue!45!black] (206.75,63.53) circle (0.8);
\fill[blue!45!black] (207.00,63.53) circle (0.8);
\fill[blue!45!black] (207.25,63.53) circle (0.8);
\fill[blue!45!black] (207.50,63.53) circle (0.8);
\fill[blue!45!black] (207.75,63.53) circle (0.8);
\fill[blue!45!black] (208.00,63.53) circle (0.8);
\fill[blue!45!black] (208.25,63.53) circle (0.8);
\fill[blue!45!black] (208.50,63.53) circle (0.8);
\fill[blue!45!black] (208.75,63.53) circle (0.8);
\fill[blue!45!black] (209.00,63.53) circle (0.8);
\fill[blue!45!black] (209.25,63.53) circle (0.8);
\fill[blue!45!black] (209.50,63.53) circle (0.8);
\fill[blue!45!black] (209.75,63.53) circle (0.8);
\fill[blue!45!black] (210.00,63.53) circle (0.8);
\fill[blue!45!black] (210.25,63.53) circle (0.8);
\fill[blue!45!black] (210.50,63.53) circle (0.8);
\fill[blue!45!black] (210.75,63.53) circle (0.8);
\fill[blue!45!black] (211.00,61.23) circle (0.8);
\fill[blue!45!black] (211.25,59.04) circle (0.8);
\fill[blue!45!black] (211.50,56.98) circle (0.8);
\fill[blue!45!black] (211.75,56.98) circle (0.8);
\fill[blue!45!black] (212.00,55.03) circle (0.8);
\fill[blue!45!black] (212.25,55.03) circle (0.8);
\fill[blue!45!black] (212.50,55.03) circle (0.8);
\fill[blue!45!black] (212.75,55.03) circle (0.8);
\fill[blue!45!black] (213.00,55.03) circle (0.8);
\fill[blue!45!black] (213.25,55.03) circle (0.8);
\fill[blue!45!black] (213.50,55.03) circle (0.8);
\fill[blue!45!black] (213.75,55.03) circle (0.8);
\fill[blue!45!black] (214.00,55.03) circle (0.8);
\fill[blue!45!black] (215.75,63.53) circle (0.8);
\fill[blue!45!black] (216.00,63.53) circle (0.8);
\fill[blue!45!black] (216.25,63.53) circle (0.8);
\fill[blue!45!black] (216.50,63.53) circle (0.8);
\fill[blue!45!black] (216.75,65.97) circle (0.8);
\fill[blue!45!black] (217.00,65.97) circle (0.8);
\fill[blue!45!black] (217.25,65.97) circle (0.8);
\fill[blue!45!black] (217.50,65.97) circle (0.8);
\fill[blue!45!black] (217.75,68.57) circle (0.8);
\fill[blue!45!black] (218.00,68.57) circle (0.8);
\fill[blue!45!black] (218.25,68.57) circle (0.8);
\fill[blue!45!black] (218.50,68.57) circle (0.8);
\fill[blue!45!black] (218.75,68.57) circle (0.8);
\fill[blue!45!black] (219.00,68.57) circle (0.8);
\fill[blue!45!black] (219.25,68.57) circle (0.8);
\fill[blue!45!black] (219.50,68.57) circle (0.8);
\fill[blue!45!black] (219.75,68.57) circle (0.8);
\fill[blue!45!black] (220.00,68.57) circle (0.8);
\fill[blue!45!black] (220.25,65.97) circle (0.8);
\fill[blue!45!black] (220.50,65.97) circle (0.8);
\fill[blue!45!black] (220.75,65.97) circle (0.8);
\fill[blue!45!black] (221.00,65.97) circle (0.8);
\fill[blue!45!black] (221.25,65.97) circle (0.8);
\fill[blue!45!black] (221.50,65.97) circle (0.8);
\fill[blue!45!black] (221.75,65.97) circle (0.8);
\fill[blue!45!black] (222.00,65.97) circle (0.8);
\fill[blue!45!black] (222.25,65.97) circle (0.8);
\fill[blue!45!black] (228.75,2.02) circle (0.8);
\fill[blue!45!black] (229.00,2.02) circle (0.8);
\fill[blue!45!black] (229.25,1.92) circle (0.8);
\fill[blue!45!black] (229.50,1.92) circle (0.8);
\fill[blue!45!black] (229.75,1.92) circle (0.8);
\fill[blue!45!black] (230.00,1.92) circle (0.8);
\fill[blue!45!black] (230.25,2.16) circle (0.8);
\fill[blue!45!black] (230.50,2.16) circle (0.8);
\fill[blue!45!black] (232.50,19.92) circle (0.8);
\fill[blue!45!black] (232.75,19.92) circle (0.8);
\fill[blue!45!black] (233.00,19.92) circle (0.8);
\fill[blue!45!black] (233.25,19.92) circle (0.8);
\fill[blue!45!black] (233.50,19.92) circle (0.8);
\fill[blue!45!black] (233.75,19.92) circle (0.8);
\fill[blue!45!black] (234.00,19.92) circle (0.8);
\fill[blue!45!black] (234.25,19.92) circle (0.8);
\fill[blue!45!black] (234.50,19.92) circle (0.8);
\fill[blue!45!black] (234.75,19.92) circle (0.8);
\fill[blue!45!black] (235.00,19.92) circle (0.8);
\fill[blue!45!black] (235.25,19.92) circle (0.8);
\fill[blue!45!black] (242.00,26.40) circle (0.8);
\fill[blue!45!black] (242.25,26.40) circle (0.8);
\fill[blue!45!black] (242.50,26.40) circle (0.8);
\fill[blue!45!black] (242.75,26.40) circle (0.8);
\fill[blue!45!black] (243.00,26.40) circle (0.8);
\fill[blue!45!black] (243.25,26.40) circle (0.8);
\fill[blue!45!black] (243.50,27.09) circle (0.8);
\fill[blue!45!black] (243.75,27.09) circle (0.8);
\fill[blue!45!black] (244.00,27.09) circle (0.8);
\fill[blue!45!black] (244.25,27.09) circle (0.8);
\fill[blue!45!black] (244.50,27.09) circle (0.8);
\fill[blue!45!black] (244.75,27.81) circle (0.8);
\fill[blue!45!black] (245.00,27.81) circle (0.8);
\fill[blue!45!black] (245.25,27.81) circle (0.8);
\fill[blue!45!black] (245.50,27.81) circle (0.8);
\fill[blue!45!black] (245.75,27.81) circle (0.8);
\fill[blue!45!black] (246.00,28.56) circle (0.8);
\fill[blue!45!black] (246.25,74.30) circle (0.8);
\fill[blue!45!black] (246.50,71.35) circle (0.8);
\fill[blue!45!black] (246.75,71.35) circle (0.8);
\fill[blue!45!black] (247.00,71.35) circle (0.8);
\fill[blue!45!black] (247.25,71.35) circle (0.8);
\fill[blue!45!black] (247.50,68.57) circle (0.8);
\fill[blue!45!black] (247.75,68.57) circle (0.8);
\fill[blue!45!black] (248.00,68.57) circle (0.8);
\fill[blue!45!black] (248.25,68.57) circle (0.8);
\fill[blue!45!black] (248.50,68.57) circle (0.8);
\fill[blue!45!black] (248.75,68.57) circle (0.8);
\fill[blue!45!black] (249.00,68.57) circle (0.8);
\fill[blue!45!black] (252.25,55.03) circle (0.8);
\fill[blue!45!black] (252.50,55.03) circle (0.8);
\fill[blue!45!black] (252.75,55.03) circle (0.8);
\fill[blue!45!black] (253.00,55.03) circle (0.8);
\fill[blue!45!black] (253.25,55.03) circle (0.8);
\fill[blue!45!black] (253.50,55.03) circle (0.8);
\fill[blue!45!black] (253.75,55.03) circle (0.8);
\fill[blue!45!black] (254.00,55.03) circle (0.8);
\fill[blue!45!black] (254.25,55.03) circle (0.8);
\fill[blue!45!black] (254.50,55.03) circle (0.8);
\fill[blue!45!black] (254.75,55.03) circle (0.8);
\fill[blue!45!black] (255.00,55.03) circle (0.8);
\fill[blue!45!black] (255.25,55.03) circle (0.8);
\fill[blue!45!black] (255.50,55.03) circle (0.8);
\fill[blue!45!black] (255.75,55.03) circle (0.8);
\fill[blue!45!black] (256.00,51.43) circle (0.8);
\fill[blue!45!black] (256.25,51.43) circle (0.8);
\fill[blue!45!black] (256.50,53.18) circle (0.8);
\fill[blue!45!black] (256.75,51.43) circle (0.8);
\fill[blue!45!black] (257.00,53.18) circle (0.8);
\fill[blue!45!black] (257.25,55.03) circle (0.8);
\fill[blue!45!black] (257.50,55.03) circle (0.8);
\fill[blue!45!black] (257.75,56.98) circle (0.8);
\fill[blue!45!black] (258.00,56.98) circle (0.8);
\fill[blue!45!black] (258.25,56.98) circle (0.8);
\fill[blue!45!black] (258.50,56.98) circle (0.8);
\fill[blue!45!black] (258.75,56.98) circle (0.8);
\fill[blue!45!black] (259.00,56.98) circle (0.8);
\fill[blue!45!black] (259.25,56.98) circle (0.8);
\fill[blue!45!black] (259.50,56.98) circle (0.8);
\fill[blue!45!black] (259.75,56.98) circle (0.8);
\fill[blue!45!black] (260.00,56.98) circle (0.8);
\fill[blue!45!black] (260.25,59.04) circle (0.8);
\fill[blue!45!black] (260.50,59.04) circle (0.8);
\fill[blue!45!black] (260.75,61.23) circle (0.8);
\fill[blue!45!black] (261.00,61.23) circle (0.8);
\fill[blue!45!black] (261.25,61.23) circle (0.8);
\fill[blue!45!black] (261.50,61.23) circle (0.8);
\fill[blue!45!black] (261.75,61.23) circle (0.8);
\fill[blue!45!black] (262.00,61.23) circle (0.8);
\fill[blue!45!black] (262.25,61.23) circle (0.8);
\fill[blue!45!black] (262.50,61.23) circle (0.8);
\fill[blue!45!black] (262.75,63.53) circle (0.8);
\fill[blue!45!black] (263.00,63.53) circle (0.8);
\fill[blue!45!black] (263.25,63.53) circle (0.8);
\fill[blue!45!black] (263.50,61.23) circle (0.8);
\fill[blue!45!black] (263.75,61.23) circle (0.8);
\fill[blue!45!black] (264.00,63.53) circle (0.8);
\fill[blue!45!black] (264.50,28.56) circle (0.8);
\fill[blue!45!black] (264.75,28.56) circle (0.8);
\fill[blue!45!black] (265.00,28.56) circle (0.8);
\fill[blue!45!black] (265.25,28.56) circle (0.8);
\fill[blue!45!black] (265.50,28.56) circle (0.8);
\fill[blue!45!black] (265.75,29.35) circle (0.8);
\fill[blue!45!black] (266.00,30.14) circle (0.8);
\fill[blue!45!black] (266.25,30.14) circle (0.8);
\fill[blue!45!black] (266.50,30.14) circle (0.8);
\fill[blue!45!black] (266.75,30.14) circle (0.8);
\fill[blue!45!black] (268.00,12.34) circle (0.8);
\fill[blue!45!black] (268.25,12.69) circle (0.8);
\fill[blue!45!black] (268.50,12.69) circle (0.8);
\fill[blue!45!black] (268.75,12.69) circle (0.8);
\fill[blue!45!black] (269.00,12.99) circle (0.8);
\fill[blue!45!black] (269.25,12.99) circle (0.8);
\fill[blue!45!black] (269.50,19.92) circle (0.8);
\fill[blue!45!black] (269.75,19.92) circle (0.8);
\fill[blue!45!black] (270.00,19.92) circle (0.8);
\fill[blue!45!black] (270.25,19.92) circle (0.8);
\fill[blue!45!black] (270.50,19.92) circle (0.8);
\fill[blue!45!black] (270.75,19.92) circle (0.8);
\fill[blue!45!black] (271.00,19.92) circle (0.8);
\fill[blue!45!black] (271.25,19.92) circle (0.8);
\fill[blue!45!black] (271.50,19.92) circle (0.8);
\fill[blue!45!black] (271.75,37.71) circle (0.8);
\fill[blue!45!black] (272.00,37.71) circle (0.8);
\fill[blue!45!black] (272.25,37.71) circle (0.8);
\fill[blue!45!black] (272.50,37.71) circle (0.8);
\fill[blue!45!black] (272.75,37.71) circle (0.8);
\fill[blue!45!black] (273.00,37.71) circle (0.8);
\fill[blue!45!black] (273.25,37.71) circle (0.8);
\fill[blue!45!black] (273.50,37.71) circle (0.8);
\fill[blue!45!black] (273.75,92.57) circle (0.8);
\fill[blue!45!black] (274.00,92.57) circle (0.8);
\fill[blue!45!black] (274.25,92.57) circle (0.8);
\fill[blue!45!black] (274.50,92.57) circle (0.8);
\fill[blue!45!black] (277.25,68.57) circle (0.8);
\fill[blue!45!black] (277.50,68.57) circle (0.8);
\fill[blue!45!black] (277.75,65.97) circle (0.8);
\fill[blue!45!black] (278.00,63.53) circle (0.8);
\fill[blue!45!black] (278.25,63.53) circle (0.8);
\fill[blue!45!black] (280.75,19.92) circle (0.8);
\fill[blue!45!black] (281.00,19.92) circle (0.8);
\fill[blue!45!black] (281.25,19.92) circle (0.8);
\fill[blue!45!black] (281.50,19.92) circle (0.8);
\fill[blue!45!black] (281.75,19.92) circle (0.8);
\fill[blue!45!black] (282.00,19.92) circle (0.8);
\fill[blue!45!black] (282.25,19.92) circle (0.8);
\fill[blue!45!black] (282.50,19.92) circle (0.8);
\fill[blue!45!black] (282.75,19.44) circle (0.8);
\fill[blue!45!black] (283.25,59.04) circle (0.8);
\fill[blue!45!black] (283.50,55.03) circle (0.8);
\fill[blue!45!black] (283.75,55.03) circle (0.8);
\fill[blue!45!black] (287.25,63.53) circle (0.8);
\fill[blue!45!black] (287.50,61.23) circle (0.8);
\fill[blue!45!black] (287.75,61.23) circle (0.8);
\fill[blue!45!black] (288.00,61.23) circle (0.8);
\fill[blue!45!black] (288.25,61.23) circle (0.8);
\fill[blue!45!black] (288.50,61.23) circle (0.8);
\fill[blue!45!black] (288.75,59.04) circle (0.8);
\fill[blue!45!black] (289.00,59.04) circle (0.8);
\fill[blue!45!black] (289.25,59.04) circle (0.8);
\fill[blue!45!black] (289.50,59.04) circle (0.8);
\fill[blue!45!black] (289.75,59.04) circle (0.8);
\fill[blue!45!black] (290.00,59.04) circle (0.8);
\fill[blue!45!black] (290.25,59.04) circle (0.8);
\fill[blue!45!black] (290.50,59.04) circle (0.8);
\fill[blue!45!black] (290.75,59.04) circle (0.8);
\fill[blue!45!black] (299.25,68.57) circle (0.8);
\fill[blue!45!black] (299.50,68.57) circle (0.8);
\fill[blue!45!black] (299.75,68.57) circle (0.8);
\fill[blue!45!black] (300.00,68.57) circle (0.8);
\fill[blue!45!black] (300.25,68.57) circle (0.8);
\fill[blue!45!black] (300.50,68.57) circle (0.8);
\fill[blue!45!black] (300.75,68.57) circle (0.8);
\fill[blue!45!black] (301.00,65.97) circle (0.8);
\fill[blue!45!black] (301.25,65.97) circle (0.8);
\fill[blue!45!black] (301.50,65.97) circle (0.8);
\fill[blue!45!black] (301.75,65.97) circle (0.8);
\fill[blue!45!black] (302.00,63.53) circle (0.8);
\fill[blue!45!black] (302.25,63.53) circle (0.8);
\fill[blue!45!black] (302.50,63.53) circle (0.8);
\fill[blue!45!black] (302.75,63.53) circle (0.8);
\fill[blue!45!black] (303.00,63.53) circle (0.8);
\fill[blue!45!black] (303.25,63.53) circle (0.8);
\fill[blue!45!black] (303.50,65.97) circle (0.8);
\fill[blue!45!black] (303.75,63.53) circle (0.8);
\fill[blue!45!black] (304.00,65.97) circle (0.8);
\fill[blue!45!black] (304.25,65.97) circle (0.8);
\fill[blue!45!black] (304.50,23.79) circle (0.8);
\fill[blue!45!black] (304.75,23.79) circle (0.8);
\fill[blue!45!black] (305.00,23.79) circle (0.8);
\fill[blue!45!black] (305.25,23.79) circle (0.8);
\fill[blue!45!black] (305.50,23.79) circle (0.8);
\fill[blue!45!black] (305.75,23.79) circle (0.8);
\fill[blue!45!black] (306.00,23.79) circle (0.8);
\fill[blue!45!black] (306.25,23.79) circle (0.8);
\fill[blue!45!black] (306.50,23.79) circle (0.8);
\fill[blue!45!black] (306.75,23.79) circle (0.8);
\fill[blue!45!black] (307.00,23.18) circle (0.8);
\fill[blue!45!black] (307.25,23.18) circle (0.8);
\fill[blue!45!black] (307.50,22.59) circle (0.8);
\fill[blue!45!black] (308.25,20.95) circle (0.8);
\fill[blue!45!black] (308.50,20.95) circle (0.8);
\fill[blue!45!black] (308.75,21.50) circle (0.8);
\fill[blue!45!black] (309.00,22.05) circle (0.8);
\fill[blue!45!black] (309.25,22.05) circle (0.8);
\fill[blue!45!black] (309.50,22.05) circle (0.8);
\fill[blue!45!black] (309.75,22.05) circle (0.8);
\fill[blue!45!black] (310.00,22.05) circle (0.8);
\fill[blue!45!black] (310.25,22.05) circle (0.8);
\fill[blue!45!black] (310.50,22.59) circle (0.8);
\fill[blue!45!black] (310.75,22.59) circle (0.8);
\fill[blue!45!black] (311.00,22.59) circle (0.8);
\fill[blue!45!black] (311.25,23.79) circle (0.8);
\fill[blue!45!black] (311.50,23.79) circle (0.8);
\fill[blue!45!black] (312.25,55.03) circle (0.8);
\fill[blue!45!black] (312.50,55.03) circle (0.8);
\fill[blue!45!black] (315.25,19.44) circle (0.8);
\fill[blue!45!black] (315.50,19.44) circle (0.8);
\fill[blue!45!black] (315.75,19.44) circle (0.8);
\fill[blue!45!black] (316.00,18.96) circle (0.8);
\fill[blue!45!black] (316.25,18.96) circle (0.8);
\fill[blue!45!black] (316.50,18.96) circle (0.8);
\fill[blue!45!black] (316.75,18.48) circle (0.8);
\fill[blue!45!black] (317.00,18.96) circle (0.8);
\fill[blue!45!black] (317.25,18.96) circle (0.8);
\fill[blue!45!black] (317.50,18.96) circle (0.8);
\fill[blue!45!black] (317.75,18.48) circle (0.8);
\fill[blue!45!black] (318.00,18.48) circle (0.8);
\fill[blue!45!black] (318.25,18.48) circle (0.8);
\fill[blue!45!black] (318.50,18.48) circle (0.8);
\fill[blue!45!black] (318.75,18.48) circle (0.8);
\fill[blue!45!black] (319.00,18.96) circle (0.8);
\fill[blue!45!black] (319.25,18.96) circle (0.8);
\fill[blue!45!black] (319.50,18.96) circle (0.8);
\fill[blue!45!black] (319.75,18.96) circle (0.8);
\fill[blue!45!black] (320.00,18.96) circle (0.8);
\fill[blue!45!black] (320.25,18.96) circle (0.8);
\fill[blue!45!black] (320.50,18.96) circle (0.8);
\fill[blue!45!black] (320.75,18.96) circle (0.8);
\fill[blue!45!black] (321.00,18.96) circle (0.8);
\fill[blue!45!black] (321.25,18.96) circle (0.8);
\fill[blue!45!black] (322.00,20.95) circle (0.8);
\fill[blue!45!black] (322.25,22.05) circle (0.8);
\fill[blue!45!black] (322.50,22.05) circle (0.8);
\fill[blue!45!black] (322.75,22.59) circle (0.8);
\fill[blue!45!black] (323.00,22.59) circle (0.8);
\fill[blue!45!black] (323.25,22.59) circle (0.8);
\fill[blue!45!black] (323.50,23.18) circle (0.8);
\fill[blue!45!black] (323.75,23.18) circle (0.8);
\fill[blue!45!black] (324.00,23.18) circle (0.8);
\fill[blue!45!black] (324.25,23.18) circle (0.8);
\fill[blue!45!black] (324.50,23.18) circle (0.8);
\fill[blue!45!black] (324.75,24.41) circle (0.8);
\fill[blue!45!black] (325.00,24.41) circle (0.8);
\fill[blue!45!black] (325.25,24.41) circle (0.8);
\fill[blue!45!black] (325.50,24.41) circle (0.8);
\fill[blue!45!black] (325.75,24.41) circle (0.8);
\fill[blue!45!black] (326.00,24.41) circle (0.8);
\fill[blue!45!black] (326.25,24.41) circle (0.8);
\fill[blue!45!black] (326.50,24.41) circle (0.8);
\fill[blue!45!black] (326.75,24.41) circle (0.8);
\fill[blue!45!black] (327.00,24.41) circle (0.8);
\fill[blue!45!black] (327.25,24.41) circle (0.8);
\fill[blue!45!black] (327.50,24.41) circle (0.8);
\fill[blue!45!black] (329.50,5.90) circle (0.8);
\fill[blue!45!black] (329.75,6.10) circle (0.8);
\fill[blue!45!black] (330.00,6.10) circle (0.8);
\fill[blue!45!black] (330.25,2.16) circle (0.8);
\fill[blue!45!black] (330.50,2.02) circle (0.8);
\fill[blue!45!black] (330.75,2.02) circle (0.8);
\fill[blue!45!black] (331.00,2.02) circle (0.8);
\fill[blue!45!black] (332.00,30.14) circle (0.8);
\fill[blue!45!black] (332.25,30.14) circle (0.8);
\fill[blue!45!black] (332.50,30.99) circle (0.8);
\fill[blue!45!black] (332.75,30.14) circle (0.8);
\fill[blue!45!black] (333.00,30.14) circle (0.8);
\fill[blue!45!black] (333.25,30.99) circle (0.8);
\fill[blue!45!black] (333.50,30.99) circle (0.8);
\fill[blue!45!black] (333.75,30.99) circle (0.8);
\fill[blue!45!black] (334.00,30.99) circle (0.8);
\fill[blue!45!black] (334.25,30.99) circle (0.8);
\fill[blue!45!black] (334.50,30.99) circle (0.8);
\fill[blue!45!black] (334.75,30.99) circle (0.8);
\fill[blue!45!black] (335.00,30.99) circle (0.8);
\fill[blue!45!black] (335.25,30.99) circle (0.8);
\fill[blue!45!black] (335.50,31.85) circle (0.8);
\fill[blue!45!black] (335.75,31.85) circle (0.8);
\fill[blue!45!black] (336.00,31.85) circle (0.8);
\fill[blue!45!black] (336.25,31.85) circle (0.8);
\fill[blue!45!black] (336.50,32.74) circle (0.8);
\draw[gray!70!black,dashed,line width=0.5pt] (188.0,50.1)--(338.0,50.1);
\node[rotate=90] at (-31,60.0) {Frequency (Hz)};
\end{tikzpicture}